\documentclass[aip,jmp,reprint,onecolumn,amsmath,amssymb,author-numerical]{revtex4-2}
\usepackage{graphicx}
\usepackage{adjustbox}
\usepackage{amssymb}    
\usepackage{epstopdf}
\usepackage{comment}
\usepackage{xcolor}
\usepackage[hidelinks]{hyperref}
\usepackage{bbm}
\usepackage{mathrsfs}

\newcommand{\bx}{{\boldsymbol{x}}}
\newcommand{\bkappa}{{\boldsymbol{\kappa}}}
\newcommand{\bg}{{\boldsymbol{g}}}
\newcommand{\bq}{{\boldsymbol{q}}}
\newcommand{\bn}{{\boldsymbol{n}}}
\newcommand{\by}{{\boldsymbol{y}}}
\newcommand{\bI}{{\boldsymbol{I}}}
\newcommand{\bu}{{\boldsymbol{u}}}

\newcommand{\bA}{{\boldsymbol{A}}}

\newcommand{\bF}{{\boldsymbol{F}}}

\newcommand{\balpha}{{\boldsymbol{\alpha}}}
\newcommand{\bbeta}{{\boldsymbol{\beta}}}

\newcommand{\bxi}{{\boldsymbol{\xi}}}

\newcommand{\bzeta}{{\boldsymbol{\zeta}}}

\newcommand{\bR}{{\boldsymbol{R}}}
\newcommand{\bX}{{\boldsymbol{X}}}
\newcommand{\bY}{{\boldsymbol{Y}}}

\newcommand{\bM}{{\boldsymbol{M}}}
\newcommand{\bL}{{\boldsymbol{L}}}
\newcommand{\bK}{{\boldsymbol{K}}}
\newcommand{\bepsilon}{{\boldsymbol{\varepsilon}}}

\newcommand{\bsigma}{{\boldsymbol{\sigma}}}
\newcommand{\ba}{{\boldsymbol{a}}}
\newcommand{\bb}{{\boldsymbol{b}}}

\newcommand{\bv}{{\boldsymbol{v}}}

\newcommand{\br}{{\boldsymbol{r}}}

\newcommand{\be}{\boldsymbol{e}}

\newcommand{\bV}{\boldsymbol{V}}

\newcommand{\R}{\mathbb{R}}
\newcommand{\C}{\mathbb{C}}
\newcommand{\Z}{\mathbb{Z}}
\newcommand{\N}{\mathbb{N}}

\newcommand{\p}{\partial}

\newcommand{\bl}{\begin{law}}
\newcommand{\el}{\end{law}}
\newcommand{\bthm}{\begin{thm}}
\newcommand{\ethm}{\end{thm}}

\newfont{\bbb}{msbm10 scaled\magstep1}
\newtheorem{theo}{Theorem}[section]

\newtheorem{lemma}{Lemma}[section]
\newtheorem{prop}{Proposition}[section]

\newtheorem{rem}{Remark}[section]
\newtheorem{assumpt}{Assumptions}[section]
\newtheorem{cor}{Corollary}[section]
\newtheorem{definition}{Definition}[section]

\let \leq \leqslant
\let \geq \geqslant

{ \par \medskip \par
  \noindent \textit{\textbf{Demonstration\/}} : }{\null \hfill $\Box$ \par }

\makeatletter
\newcommand{\doublewidetilde}[1]{{%
  \mathpalette\double@widetilde{#1}%
}}
\newcommand{\double@widetilde}[2]{%
  \sbox\z@{$\m@th#1\widetilde{#2}$}%
  \ht\z@=.9\ht\z@
  \widetilde{\box\z@}%
}

\makeatother
\numberwithin{equation}{section}

\begin{document}
\pagestyle{plain}

\title{Microlocal Derivation of Low-Energy Effective Models for Tight-Binding Operators on Locally Deformed Lattices}
\author{Fran\c{c}ois Fillion-Gourdeau}
\email{francois.fillion@inrs.ca}
\affiliation{Infinite Potential Laboratories, Waterloo, Ontario, Canada, N2L 0A9}
\author{Emmanuel Lorin}
\email{elorin@math.carleton.ca}
\affiliation{School of Mathematics and Statistics, Carleton University, Ottawa, Canada, K1S 5B6}
\affiliation{Centre de Recherches Math\'ematiques, Universit\'e de Montr\'eal, Montr\'eal, Canada, H3T 1J4}
\author{Steve MacLean}
\email{steve.maclean@inrs.ca}
\affiliation{Universit\'e du Qu\'ebec, INRS-\'Energie, Mat\'eriaux et T\'el\'ecommunications, Varennes, Qu\'ebec, Canada, J3X 1S2}
\author{Mohamed A. Mohamed}
\email{mmohamed@uottawa.ca}
\affiliation{School of Mathematics and Statistics, Carleton University, Ottawa, Canada, K1S 5B6}

\begin{abstract}
We derive low-energy effective models for tight-binding operators describing two-dimensional hexagonal materials subject to local in-plane and out-of-plane deformations. Our approach relies on microlocal analysis, providing a systematic framework for passing from discrete, spatially varying tight-binding Hamiltonians to  differential operators without assuming global periodicity. Within this framework, we rigorously recover established Dirac-type models and derive new effective operators for locally deformed graphene and silicene surfaces. The resulting formulation clarifies how lattice geometry, spatially varying hopping amplitudes, and surface embedding contribute to the emergent low-energy dynamics.
\end{abstract}

\maketitle
\thispagestyle{plain}

\section{Introduction}

Graphene and other two-dimensional materials are physical systems in which lattice geometry and electronic properties are intimately intertwined. The electron dynamics in these materials is well described by tight-binding models \cite{hop3,geim2007rise,sili3,bena2009remarks}, where the geometry of the underlying lattice enters through hopping amplitudes between neighbouring atomic sites \cite{CMGoringe_1997}. In the low-energy regime, however, these discrete models often give rise to effective continuum descriptions. In particular, near special points in the Brillouin zone, the electronic excitations behave as massless Dirac fermions for certain materials like graphene, leading to a direct connection between lattice-scale quantum mechanics and relativistic wave equations \cite{hop1,graphene3,KATSNELSON20073,novoselov2005two}.

The passage from a tight-binding Hamiltonian to an effective Dirac operator is by now well understood for periodic, undeformed or uniformly deformed lattices. In that setting, Bloch-Floquet theory is the natural framework for identifying the relevant low-energy modes and deriving the associated continuum approximation, see for instance \cite{fefferman2014wave}. However, this becomes more subtle when the lattice is locally deformed. A deformation modifies the relative positions of lattice sites and therefore, the hopping amplitudes become space-dependent. The resulting Hamiltonian is usually no longer periodic, and the standard Bloch approach must be replaced by mathematical tools capable of tracking slow spatial variations near some chosen quasi-momenta.

In this work, this problem is addressed using microlocal analysis and differential geometry arguments. The proposed microlocal strategy takes its origin in \cite{bal}, and was then extended in \cite{bal2,jphysA2026,Garrigue2026,LiWeinstein2026PseudoMagnetism}. The main objective is to derive the effective low-energy dynamics generated by a locally deformed lattice from a discrete tight-binding model. In this framework, the relevant electronic states are localized both in physical space and in momentum space near the Dirac points. Microlocal analysis techniques provide a natural language for describing this localization and for systematically extracting the leading-order continuum operator governing the wavefunction.

Local deformations affect the effective dynamics in several ways. They shift the location of the Dirac points, modify the local Fermi velocity, and generate effective gauge or scalar potentials \cite{graphene2,graphene4,graphene5,BotelloMendez2018TightBindingGraphene,naumis,strainstronics1,naumis3}. These terms encode the influence of the underlying lattice geometry on the emergent continuum theory. Understanding these corrections directly from the tight-binding model is essential for connecting microscopic lattice mechanics with observable electronic effects.

In this article, we provide a rigorous derivation of the low-energy limits of tight-binding operators defined on 2-D hexagonal lattices subjected to local in-plane and out-of-plane deformations. We first rigorously reformulate these operators as combinations of shift operators with deformation-dependent hopping amplitudes. We then analyze the resulting operators using a microlocal strategy based on the approach introduced in \cite{jphysA2026,bal,bal2} for in-plane deformations, which is in particular, extended here to more general setting of locally deformed lattices with transverse displacements.

Out-of-plane deformations introduce additional features which are absent in the purely in-plane case. In graphene, for example, in-plane strain is usually described through modifications of the overlap between $\pi$-orbitals, whereas out-of-plane deformations also involve contributions from $\sigma$-orbital overlaps \cite{PhysRevB.74.155426,PhysRevB.83.075406}. This leads to a richer dependence of the hopping parameters on the local geometry of the lattice. The present approach makes it possible to treat these effects directly at the level of the tight-binding operator, without relying on a Bloch-theoretic framework adapted to globally periodic lattices.

The methodology developed here is applied to graphene and silicene. In both cases, it allows us to recover known Dirac-type effective operators and to derive new low-energy models associated with local deformations. Although these two materials serve as the main examples, the strategy is not restricted to them and can be adapted to other systems described by tight-binding Hamiltonians. The low energy limits will be performed using the theories of pseudodifferential operators (PDOs) as well as Fourier integral operators (FIOs). A systematic way to extract the effective Dirac dynamics near the relevant points in momentum space is proposed to identify the geometric terms induced by the deformation.

\subsection{Fourier integral and pseudodifferential operators}\label{subsec:pdo-fio}
The proposed methodology largely relies on pseudodifferential operators (PDO) and Fourier Integral Operators (FIO). In dimension $d$ (hereafter $d=2,3$), the class of symbol $S^m_{\rho,\delta}$ of order $m$ defined on the phase space $\mathbb{R}^d_{\bx} \times \mathbb{R}^d_{\bxi}$ is denoted \cite{hor1,hor2}
\begin{eqnarray*}
S^m_{\rho,\delta}
= \Bigl\{\, s(\bx,\bxi) \in C^\infty(\mathbb{R}^d_{\bx} \times \mathbb{R}^d_{\bxi};\C^{p\times p}) : 
\sup_{\bx,\bxi}\,
\langle\bxi\rangle^{-m + \rho|\bbeta| - \delta|\balpha|}
\;\bigl\| \partial_{\bx}^\balpha \partial_{\bxi}^\bbeta s(\bx,\bxi) \bigr\|
< \infty, \, \forall \balpha,\bbeta \Bigr\} \, ,
\end{eqnarray*}
where $\langle\bxi\rangle=(1+|\bxi|)$, $\rho,\delta$ are parameters controlling smoothness and growth while $\balpha$, $\bbeta$ are standard multi-indices. In this definition, $\|\cdot \|$ denotes a matrix norm on $\C^{p\times p}$ with $p\geq 1$. We also denote $S_{1,0}^{\infty}=\cup_{m \in \R}S^{m}_{1,0}$. For $s \in S_{\rho,\delta}^m$, we denote by $\operatorname{Op}(s)$ the corresponding pseudodifferential operator, defined by
\begin{eqnarray*}
\operatorname{Op}(s)f(\bx) 
= \cfrac{1}{(2\pi)^d} \int_{\mathbb{R}^d} e^{{\tt i} \bx \cdot \bxi}\, s(\bx,\bxi)\, \widehat{f}(\bxi)\, d\bxi  \, ,
\end{eqnarray*}
for $f$ in Schwartz space denoted by  $\mathcal{S}(\R^d;\C^2)$. Recall that a Fourier integral operator can be written in
the form
\begin{eqnarray*}
T(s)f(\bx)
=
\cfrac{1}{(2\pi)^d}
\int_{\mathbb{R}^d}
e^{{\tt i}\Phi(\bx,\bxi)}
s(\bx,\bxi)
\widehat f(\bxi)\,d\bxi ,
\end{eqnarray*}
where $\Phi$ is a non-degenerate phase function and $s$ is an amplitude belonging in a $\bxi$-dependent class of symbol. Equivalently, using the inverse Fourier representation of $\widehat f$, one may write
\begin{eqnarray*}
T(s)f(\bx)=\cfrac{1}{(2\pi)^d}\int_{\mathbb{R}^d}\int_{\mathbb{R}^d}e^{{\tt i}(\Phi(\bx,\bxi)-\by\cdot\bxi)}s(\bx,\bxi)f(\by)\,d\by\,d\bxi \, .
\end{eqnarray*}
In this representation, the amplitude $s$ plays a role analogous to the symbol of a pseudodifferential operator. In the second part of the paper, we will in particular deal with shift FIO $\tau_{\ba(\bx)}$, defined as $\tau_{\ba(\bx)}f(\bx) = f(\bx+ \ba(\bx))$, for some given function $\ba$. The corresponding the kernel is formally given by
\begin{eqnarray*}
K(\bx,\by)=\cfrac{1}{(2\pi)^d}\int_{\mathbb{R}^d}e^{\left({\tt i}(\bx+\ba(\bx)-\by)\cdot\bxi\right)}\,d\bxi \, ,
\end{eqnarray*}
and the phase is 
\begin{eqnarray*}
\Phi(\bx,\bxi)=(\bx+\ba(\bx))\cdot\bxi \, .
\end{eqnarray*}
We refer to  \cite{treves1,treves2,hor1,hor2,nir,gerard} for additional details on FIO and PDO.

\subsection{Organization}
This paper is organized as follows. Section \ref{sec:tight_binding_approximation} is dedicated to the general construction of a translation-operator based tight-binding model on a smooth deformed surface and the formal low energy limit. In Section \ref{sec:graphene}, we specifically present the microlocal derivation of the low energy limit of approximate tight-binding models for local out-of-plane deformed graphene surfaces, including the contribution of the $\pi-$ and $\sigma-$orbitals in Subsections \ref{sec:pi} and \ref{sec:sigma}.  In Section \ref{sec:silicene}, we apply the strategy to strained silicene. We conclude in Section \ref{sec:conclusion}.

\section{Tight-binding models for two-dimensional materials}
\label{sec:tight_binding_approximation}

We begin by recalling the tight-binding approximation in a form suitable for
locally deformed two-dimensional materials. The purpose of this section is to
fix the notation used throughout the paper and to emphasize the link between
the continuum Schr\"odinger problem, its Galerkin projection onto localized
atomic orbitals, and the discrete tight-binding system.

Throughout the paper, bold upper-case letters denote vectors in the ambient three-dimensional space, $\bX,\bY,\bR \in \mathbb{R}^3$,  whereas bold lower-case letters denote vectors in the two-dimensional reference, or undeformed, plane, $\bx,\by,\br\in\mathbb R^2$, also corresponding to the material coordinates. The embedding of a planar vector into $\mathbb R^3$ is denoted by $\widetilde{\bx}:=(\bx,0)$.

\subsection{Tigth-binding as a Galerkin approximation}
\label{subsec:tight_binding_galerkin}
We first express the tight-binding model as a Galerkin expansion. Let
\begin{equation*}
H_{\mathrm S}=-\frac{\hbar^2}{2m}\Delta+V(\bX), \qquad \bX=(X,Y,Z)\in\mathbb R^3,
\end{equation*}
be a self-adjoint single-particle Schr\"odinger operator on $\mathcal H=L^2(\mathbb R^3)$. For each orbital type $\alpha$ and site indexed by $n \in \Z^2$, let
\begin{equation*}
\phi_{\alpha,n}(\bX)=\phi_\alpha(\bX-\bR_{\alpha,n}),\qquad \bR_{\alpha,n}\in\mathbb R^3 \, ,
\end{equation*}
be a localized orbital in the domain of $H_{\mathrm S}$. Here $\alpha$ may also encode a sublattice or another internal degree of freedom. Hereafter, we mainly neglect deformation-induced rotations of the atomic orbitals and assume that the deformation affects the hopping amplitudes only through changes in the bond lengths. We next, set
\begin{equation*}
\mathcal V_{\mathrm{TB}}:=\overline{\operatorname{span}\{\phi_{\alpha,n}\}_{\alpha,n}}^{L^2}\subset\mathcal H.
\end{equation*}
Suppose that the expansion $\psi_{\mathrm{TB}}=\sum_{\alpha,n}c_{\alpha,n}\phi_{\alpha,n}$ and the sums below are well defined (in particular, they are finite for a finite collection of orbitals). The coefficients $c_{\alpha,n}\in\mathbb C$ represent the probability amplitudes associated with the localized
atomic orbitals $\phi_{\alpha,n}$. Then the Galerkin equations for $H_{\mathrm S}\psi=E\psi$,
\begin{equation*}
\big\langle\phi_{\beta,m},
H_{\mathrm S}\psi_{\mathrm{TB}}-E\psi_{\mathrm{TB}}\big\rangle=0, \qquad\text{for all }(\beta,m),
\end{equation*}
are equivalent to
\begin{equation}
\label{eq:tb_galerkin_generalized}
\sum_{\alpha,n}H_{\beta m,\alpha n}c_{\alpha,n}=E\sum_{\alpha,n}S_{\beta m,\alpha n}c_{\alpha,n},
\end{equation}
where
\begin{equation*}
S_{\beta m,\alpha n}:=\langle\phi_{\beta,m},\phi_{\alpha,n}\rangle,\qquad H_{\beta m,\alpha n}:=\langle\phi_{\beta,m},H_{\mathrm S}\phi_{\alpha,n}\rangle.
\end{equation*}
Thus the projected problem is equivalent to the following generalized eigenvalue problem $Hc=ESc$. Hence, by linearity, we have the following result.
\begin{prop}[Tight-binding as a Galerkin projection]
\label{prop:tb_galerkin}
Assuming that the orbitals $\{\phi_{\alpha,n}\}_{\alpha,n}$ are orthonormal, that is $S_{\beta m,\alpha n}=\delta_{\alpha\beta}\delta_{mn}$, then the eigenvalue problem $Hc=ESc$  reduces to
\begin{equation}
\label{eq:tb_orthonormal}
Ec_{\beta,m}=\sum_{\alpha,n}H_{\beta m,\alpha n}c_{\alpha,n} \, .
\end{equation}
The same conclusion holds, if i) replacing the orbitals with an orthonormal basis of the same Galerkin space, and ii) evaluating $H$ in that basis.
\end{prop}

\subsection{Honeycomb lattice and deformation}
\label{subsec:honeycomb_deformation}

We now focus on honeycomb lattices and describe their deformation using the labels inherited from the reference lattice. Let $a_{\textrm{cc}}>0$ be the interatomic distance or bond length, and let
\begin{eqnarray*}
\bv_1=\cfrac{a_{\textrm{cc}}}{2}(3,-\sqrt 3),\qquad\bv_2=\cfrac{a_{\textrm{cc}}}{2}(3,\sqrt 3) \, .
\end{eqnarray*}
Define the two triangular Bravais sublattices
\begin{eqnarray*}
X_A=\left\{\br_{A,n}=n_1\bv_1+n_2\bv_2:n=(n_1,n_2)\in\mathbb Z^2\right\} \, ,
\end{eqnarray*}
and
\begin{eqnarray*}
X_B=\left\{\br_{B,n}=\br_{A,n}+\ba:n=(n_1,n_2)\in\mathbb Z^2\right\} \, ,
\end{eqnarray*}
where $n$ labels the unit cell and, following the convention \cite{bena2009remarks,graphene3}, $\ba=\ba_1$, with
\begin{eqnarray*}
\ba_1=a_{\textrm{cc}}(1,0), \qquad \ba_2=\cfrac{a_{\textrm{cc}}}{2}(-1,\sqrt 3), \qquad \ba_3=-\cfrac{a_{\textrm{cc}}}{2}(1,\sqrt 3) \, .
\end{eqnarray*}
Then $X_A\cup X_B$ is the reference honeycomb lattice, which is not itself a Bravais lattice, and $\ba_1,\ba_2,\ba_3$ are its three nearest-neighbour vectors from an $A$ site to the neighbouring $B$ sites. The reciprocal vectors, defined by $\bv_m\cdot\bb_n=2\pi\delta_{mn}$, are
\begin{eqnarray*}
\bb_1=\cfrac{2\pi}{3a_{\textrm{cc}}}(1,-\sqrt 3),\qquad \bb_2 = \cfrac{2\pi}{3a_{\textrm{cc}}}(1,\sqrt 3) \, .
\end{eqnarray*}
We also set $\bb_3=-\bb_1-\bb_2$. Let $\bu:\mathbb R^2\longrightarrow\mathbb R^2$, $\bu=(u_x,u_y)$, and $h:\mathbb R^2\longrightarrow\mathbb R$ be smooth in-plane and out-of-plane displacement fields, respectively. We then rewrite the honeycomb lattice and deformation as follows. Recall that $\bx$ refers to the material coordinates on which the deformation field $\mathcal{F}$ is applied.
\begin{prop}[Honeycomb lattice and deformation]
\label{prop:honeycomb_deformation}
Let $\mathcal F:\mathbb R^2\longrightarrow\mathbb R^3$ be a $C^1$ embedding defined by 
\begin{eqnarray*}
\mathcal F(\bx)=(\bx+\bu(\bx),h(\bx))\, .
\end{eqnarray*}
Then the deformed atomic positions and sublattices are given (and still denoted) by
\begin{eqnarray*}
\bR_{\alpha,n}=\mathcal F(\br_{\alpha,n}),\qquad \alpha=A,B \, ,
\end{eqnarray*}
and
\begin{eqnarray*}
X_A^{\mathcal F} = \left\{ \mathcal F(\br_{A,n}): n\in\Z^2 \right\} \, , \qquad X_B^{\mathcal F} = \left\{ \mathcal F(\br_{B,n}) : n\in\Z^2 \right\} \, ,
\end{eqnarray*}
with full deformed lattice
\begin{eqnarray*}
X_G^{\mathcal F}=X_A^{\mathcal F}\cup X_B^{\mathcal F} \, .
\end{eqnarray*}
For $\bu=0$ and $h=0$, these positions reduce to $\bR_{\alpha,n}=\widetilde{\br}_{\alpha,n}$, where $\widetilde{\br}_{\alpha,n}$ denotes the zero-extension of $\br_{\alpha,n}$ in $\mathbb R^3$.
\end{prop}
The proof is straightforward and is then omitted.

\medskip

The reference Bravais lattice is used as a convenient way of indexing the atoms. The physical tight-binding Hamiltonian is constructed from the deformed positions $\bR_{\alpha,n}\in \R^3$, not from the undeformed periodic positions.

\subsection{Nearest-neighbour approximation}
\label{subsec:tb_matrix_elements}

We now impose the nearest-neighbour truncation on the Galerkin Hamiltonian
matrix. For clarity, we first separate the diagonal and off-diagonal matrix
elements associated with the two sublattices.
The diagonal, or on-site, matrix elements are
\begin{eqnarray*}
H_{A n,A n}
=
\left\langle
\phi_{A,n},
H_{\mathrm S}\phi_{A,n}
\right\rangle
=:
\varepsilon^A_n, \,\,\, H_{B m,B m}=\left\langle\phi_{B,m},H_{\mathrm S}\phi_{B,m}\right\rangle=:\varepsilon^B_m.
\end{eqnarray*}
The quantities $\varepsilon^A_n$ and $\varepsilon^B_m$ are the on-site energies on the two sublattices. In many cases such as graphene, they are neglected or absorbed into a reference energy, but at this stage we keep them for generality. The off-diagonal inter-sublattice matrix elements are
\begin{eqnarray*}
H_{A n,B m}=\left\langle\phi_{A,n},H_{\mathrm S}\phi_{B,m}\right\rangle=:t_{nm},
\end{eqnarray*}
and, by Hermiticity,
\begin{eqnarray*}
H_{B m,A n}=\left\langle\phi_{B,m},H_{\mathrm S}\phi_{A,n}\right\rangle=\overline{t_{nm}}.
\end{eqnarray*}
Here $t_{nm}$ is the hopping amplitude from the $B$-site $m$ to the
$A$-site $n$, with the convention fixed by the equation for the
$A$-sublattice amplitudes. In the nearest-neighbour approximation, we retain only the on-site terms and the inter-sublattice matrix elements associated with bonded nearest-neighbour
sites. All other matrix elements are neglected:
\begin{eqnarray*}
H_{A n,B m}=0, \quad\text{if }m\notin\mathcal N_A(n),\,\,\, H_{B m,A n}=0, \quad\text{if }n\notin\mathcal N_B(m) \, ,
\end{eqnarray*}
and 
\begin{eqnarray*}
H_{A n,A n'}=0 \quad\text{for }n'\neq n, \qquad H_{B m,B m'}=0 \quad\text{for }m'\neq m.
\end{eqnarray*}
The sets $\mathcal N_A(n)\subset I_B$ and $\mathcal N_B(m)\subset I_A$ denote the bonded neighbours of the sites $A,n$ and $B,m$, respectively. For the infinite honeycomb lattice, the index sets are $I_A=I_B=\mathbb Z^2$. Denoting by $e_1=(1,0)$ and $e_2=(0,1)$ the canonical unit-cell index vectors, we have
\begin{equation*}
\mathcal N_A(n)=\{n,n-e_1,n-e_2\}, \qquad \mathcal N_B(m)=\{m,m+e_1,m+e_2\} \, .
\end{equation*}  
In the following, with a slight abuse of notation, we continue to denote by $H$ the Hamiltonian matrix obtained after the nearest-neighbour truncation. With these definitions, the orthonormal Galerkin system \eqref{eq:tb_orthonormal} simply reduces to
\begin{align}
	Ec_{A,n}
	&=
	\varepsilon^A_n c_{A,n}
	+
	\sum_{m\in\mathcal N_A(n)}
	t_{nm}c_{B,m},
	\qquad n\in I_A,
	\label{eq:nn_galerkin_A}
	\\
	Ec_{B,m}
	&=
	\varepsilon^B_m c_{B,m}
	+
	\sum_{n\in\mathcal N_B(m)}
	\overline{t_{nm}}c_{A,n},
	\qquad m\in I_B.
	\label{eq:nn_galerkin_B}
\end{align}
Notice that hereafter, we assume that the deformation preserves the honeycomb connectivity, so that each site remains connected to the three bonds inherited from the reference configuration. Additional details can be found in Appendix \ref{app:galerkin_to_spatial_bond_operators}.
\subsection{From Galerkin tight-binding system to translation operators}
In this section, we rewrite the nearest-neighbour Galerkin system in terms of  bond-indexed shift operators. For each bond label $i=1,2,3$, let $\rho_i^A:I_A\to I_B$ and $\rho_i^B:I_B\to I_A$ denote the corresponding neighbour maps. We next define the associated discrete bond-shift operators
\begin{eqnarray*}
T_i^{A\to B}:\ell^2(X_B^{\mathcal F})\longrightarrow\ell^2(X_A^{\mathcal F}),\qquad\left(T_i^{A\to B}c_B\right)_n:=c_{B,\rho_i^A(n)},
\end{eqnarray*}
and
\begin{eqnarray*}
T_i^{B\to A}:\ell^2(X_A^{\mathcal F})\longrightarrow\ell^2(X_B^{\mathcal F}),\qquad\left(T_i^{B\to A}c_A\right)_m:=c_{A,\rho_i^B(m)},
\end{eqnarray*}
where $c_\alpha=(c_{\alpha,n})_{n\in I_\alpha}$, with $\alpha=A,B$, denotes the sequence of tight-binding amplitudes on sublattice $\alpha$. The superscripts $A\to B$ and $B\to A$ refer to the directions of the underlying bond maps rather than to those of the associated shift operators. The introduction of these bond-shift operators allows us to separate the lattice connectivity from the deformation-dependent hopping amplitudes, thereby facilitating {\it the passage from the discrete tight-binding system to its continuum representation}. After reconstruction of the lattice amplitudes as continuum fields on the deformed surface $\Gamma$, these discrete shifts are represented, up to
reconstruction errors, by pullback operators defined as follows
\begin{eqnarray*}
u_{A},u_{B}, t^{A}_{i}, t^{B}_{i}\; : \; \Gamma \longrightarrow \mathbb{C} \, ,
\end{eqnarray*}
with
\begin{eqnarray}\label{uABtAB}
\tau_i^{A\to B}u_B(\bX)=u_B\!\left(\Phi_i^{A\to B}(\bX)\right), \,\,\, \tau_i^{B\to A}u_A(\bX)=u_A\!\left(\Phi_i^{B\to A}(\bX)\right) \, ,
\end{eqnarray}
where $\Phi_i^{A\to B},\Phi_i^{B\to A}$ (defined in Appendix \ref{app:galerkin_to_spatial_bond_operators}) are the bond maps between the displaced lattice points, and where $u_{\alpha}$ with $\alpha=A,B$ are fields on the deformed surface $\Gamma$, and defined hereafter. Thus the spatial operators $\tau_i^{A\to B}$ and $\tau_i^{B\to A}$ are continuum representatives of the discrete bond shifts, modulo reconstruction errors, see Appendix \ref{app:reconstruction_assumptions}. These operators may be interpreted as translations only in a generalized sense. For a deformed surface, they are more precisely position-dependent pullback operators associated with the local bond maps. While the neighbour maps $\rho_i^B$ and $\rho_i^B$ describe the lattice connectivity in terms of atomic indices, the spatial bond maps $\Phi_i^{A \to B}$ and $\Phi_i^{B \to A}$ describe the geometry of this connectivity by mapping the physical position of each atom to that of its corresponding neighbouring atom on the deformed surface.

Applying the reconstruction to the bond-shift form of the nearest-neighbour Galerkin system gives the spatial tight-binding system in ambiant space
\begin{align} 
Eu_A(\bX)&=\varepsilon_A(\bX)u_A(\bX)+\sum_{i=1}^3t_i^A(\bX)\tau_i^{A\to B}u_B(\bX),
\label{eq:spatial_tb_A}
\\
Eu_B(\bX)&=\varepsilon_B(\bX)u_B(\bX)+\sum_{i=1}^3t_i^B(\bX)\tau_i^{B\to A}u_A(\bX),
\label{eq:spatial_tb_B}
\end{align}
modulo reconstruction errors. The detailed derivation and the reconstruction estimates are given in Appendix \ref{app:galerkin_to_spatial_bond_operators}. Equivalently, System (\ref{eq:spatial_tb_A})-(\ref{eq:spatial_tb_B}) reads
\begin{eqnarray*}
E
\begin{pmatrix}
u_A\\
u_B
\end{pmatrix}
=H_\Gamma
\begin{pmatrix}
u_A\\
u_B
\end{pmatrix},
\end{eqnarray*}
where
\begin{eqnarray}\label{Hgamma}
H_\Gamma=
\begin{pmatrix}
\varepsilon_A(\bX)
&
\displaystyle
\sum_{i=1}^3t_i^A(\bX)\tau_i^{A\to B}
\\
\sum_{i=1}^3t_i^B(\bX)\tau_i^{B\to A} & \varepsilon_B(\bX)
\end{pmatrix} \, .
\end{eqnarray}
This is the spatial representation of the nearest-neighbour Galerkin
tight-binding operator. In the undeformed periodic case, the maps $\Phi_i$
reduce to translations by constant nearest-neighbour vectors. In the
deformed non-periodic case, they become position-dependent pullbacks
determined by the local bond geometry.

The above construction thus provides a nonlocal continuum representation $H_{\Gamma}$ of the discrete tight-binding Hamiltonian on the deformed surface $\Gamma$, up to controlled reconstruction errors. Hereafter, we express this Hamiltonian in material coordinates, in which the spatial bond pullback operators reduce to constant translations, thereby facilitating the subsequent derivation of an effective differential Hamiltonian.
\\
We now express the Hamiltonian in {\it material coordinates} $\bx\in\Omega\subset\mathbb R^2$, related to the ambient-space coordinates $\bX\in\Gamma\subset\mathbb R^3$ through the deformation map $\bX=\mathcal F(\bx)$. We assume that $\mathcal F:\Omega\longrightarrow\Gamma$ is a smooth embedding, with inverse $\mathcal F^{-1}:\Gamma\longrightarrow\Omega$. {\it By abuse of notation}, we define the following fields in material coordinates by
\begin{eqnarray}\label{hopping}
u_\alpha(\bx) = u_\alpha\bigl(\mathcal F(\bx)\bigr), \qquad \varepsilon_\alpha(\bx) = \varepsilon_\alpha\bigl(\mathcal F(\bx)\bigr), \qquad t_i^{\alpha}(\bx) =t_i^\alpha\bigl(\mathcal F(\bx)\bigr) \, ,
\end{eqnarray}
for $\alpha\in\{A,B\}$, see \eqref{uABtAB}. That is we use the same symbols for the fields defined on $\Gamma$ and their pullbacks to $\Omega$ , distinguishing them by their arguments $\bX\in\Gamma$ or $\bx\in\Omega$. The bond maps in material coordinates are obtained by conjugating the ambient-space bond maps with the deformation map,
\begin{eqnarray*}
\varphi_i^{A\to B}=\mathcal F^{-1}\circ\Phi_i^{A\to B}\circ\mathcal F, \qquad \varphi_i^{B\to A}=\mathcal F^{-1}\circ\Phi_i^{B\to A}\circ\mathcal F \, .
\end{eqnarray*}
Hence, if the material coordinates are chosen to label the sites of the undeformed reference lattice, an $A$-site at $\bx$ and its $i$-th neighbouring $B$-site have reference coordinates $\bx+\ba_i$. Their deformed positions are therefore simply $\mathcal F(\bx)\; \text{and} \;\mathcal F(\bx+\ba_i)$, respectively. We use continuum bond maps consistent with these reference translations, so that, wherever the shifted points belong to $\Omega$, we have
\begin{eqnarray*}
\Phi_i^{A\to B}\bigl(\mathcal F(\bx)\bigr) =\mathcal F(\bx+\ba_i),
\qquad \Phi_i^{B\to A}\bigl(\mathcal F(\bx)\bigr) = \mathcal F(\bx-\ba_i) \, .
\end{eqnarray*}
It follows that
\begin{eqnarray*}
\varphi_i^{A\to B}(\bx) = \mathcal F^{-1}\left(\Phi_i^{A\to B}\bigl(\mathcal F(\bx)\bigr) \right) = \bx+\ba_i \, .
\end{eqnarray*}
Similarly, we have
\begin{eqnarray*}
\varphi_i^{B\to A}(\bx)= \bx-\ba_i \, .
\end{eqnarray*}
Thus, although the physical bonds defined as
\begin{eqnarray*}
\boldsymbol{D}_{i}(\bx)=\mathcal F(\bx+\ba_i)-\mathcal F(\bx)
\end{eqnarray*}
are vectors in ambient space ($\boldsymbol{D}_{i}\in\mathbb R^3$), the corresponding shift in material coordinates is the constant reference-lattice translation $\ba_i$.
\begin{prop}[Tight-binding Hamiltonian in material coordinates]
\label{prop:tb_material_coordinates}
Under the above assumptions, the bond pullback operators in material
coordinates take the form
\begin{eqnarray*}
\tau_i^{A\to B}u_B(\bx)=u_B(\bx+\ba_i), \qquad \tau_i^{B\to A}u_A(\bx)=u_A(\bx-\ba_i).
\end{eqnarray*}
Consequently, the spatial tight-binding system \eqref{eq:spatial_tb_A}--\eqref{eq:spatial_tb_B} becomes, modulo the reconstruction errors pulled back to $\Omega$,
\begin{align*}
Eu_A(\bx)&=\varepsilon_A(\bx)u_A(\bx)+\sum_{i=1}^3t_i^A(\bx)\,u_B(\bx+\ba_i),\\
Eu_B(\bx)&=\varepsilon_B(\bx)u_B(\bx)+\sum_{i=1}^3t_i^B(\bx)\,u_A(\bx-\ba_i).
\end{align*}
Equivalently, modulo the same errors,
\begin{eqnarray}\label{Homega}
E
\begin{pmatrix}
u_A\\
u_B
\end{pmatrix}
=H_{\textrm{TB}}
\begin{pmatrix}
u_A\\
u_B
\end{pmatrix},
\qquad
H_{\textrm{TB}}=
\begin{pmatrix}
\varepsilon_A(\bx)&\displaystyle\sum_{i=1}^3t_i^A(\bx)\tau_{\ba_i} \\[0.8em]
\displaystyle \sum_{i=1}^3t_i^B(\bx)\tau_{-\ba_i}
&\varepsilon_B(\bx)
\end{pmatrix},
\end{eqnarray}
where $\tau_{\pm\ba_i}u(\bx)=u(\bx\pm\ba_i)$ and where the hopping functions are defined in \eqref{hopping}. Denoting by $\mathcal P_{\mathcal F}$ the pullback operator associated with the deformation map, defined componentwise by
\begin{equation*}
\mathcal P_{\mathcal F}u=u\circ\mathcal F \, ,
\end{equation*}
the Hamiltonians $H_\Gamma$ and $H_{\textrm{TB}}$ satisfy the exact operator identity
\begin{equation*}
H_{\textrm{TB}}=\mathcal P_{\mathcal F}H_\Gamma\mathcal P_{\mathcal F}^{-1} \,  .
\end{equation*}
\end{prop}
In this representation, the translation operators are constant, while the deformation enters through the position-dependent hopping amplitudes, on-site energies, and the physical bond vectors determined by $\mathcal F$. The main drawback of this representation is that all the information related to the deformation is encoded in the unknown hopping coefficients $t_i^{\alpha}$.  

\medskip

\begin{figure}[htbp]
    \centering
    \includegraphics[width=\textwidth]{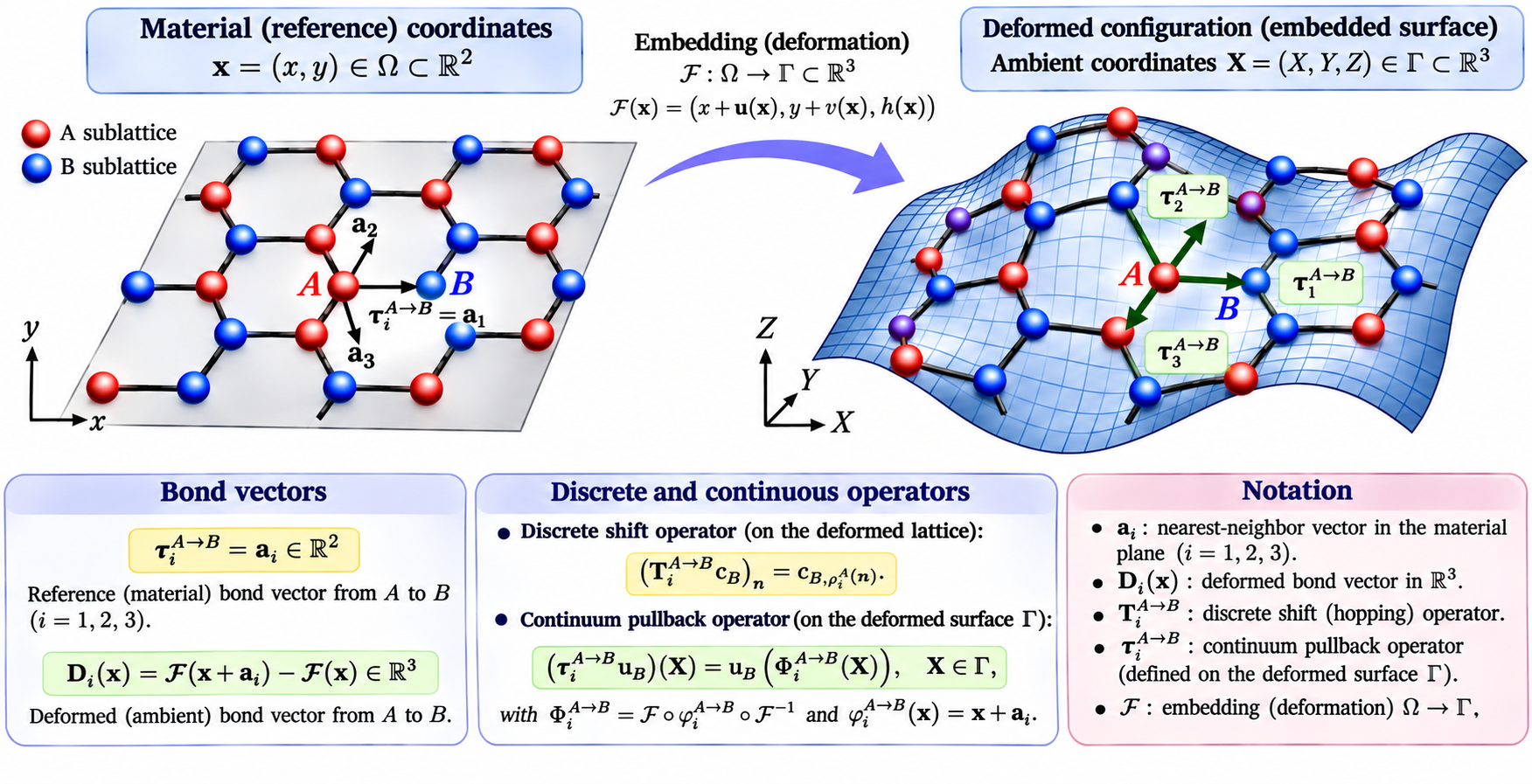}
    \caption{(N.B.: figure was generated with the help of AI.) Reference and deformed configurations. Embedding $\mathcal{F}$ maps material coordinates $\bx=(x,y)\in\Omega\subset\mathbb{R}^2$ to ambient coordinates $\bX=(X,Y,Z)\in\Gamma\subset\mathbb{R}^3$. Nearest-neighbor vectors $\ba_i$ and corresponding deformed bond vectors $\boldsymbol{D}_i(\bx)$, together with discrete bond-shift operators $T_i^{A\to B}$ and continuum counterparts $\tau_i^{A\to B}$: pullback operators associated with position-dependent bond maps on deformed surface $\Gamma$.}
    \label{fig:material_ambient_coordinates}
\end{figure}

\noindent{\bf Proof.} By the definitions of the pulled-back fields and bond maps,
\begin{eqnarray*}
\bigl(\tau_i^{A\to B}u_B\bigr)\bigl(\mathcal F(\bx)\bigr)= u_B\!\left(\Phi_i^{A\to B}\bigl(\mathcal F(\bx)\bigr)\right) =u_B\!\left(\mathcal F(\bx+\ba_i)\right) = u_B(\bx+\ba_i),
\end{eqnarray*}
where the last equality uses the material-coordinate notation. The same argument gives the reverse shift $u_A(\bx-\ba_i)$. Evaluating \eqref{eq:spatial_tb_A}--\eqref{eq:spatial_tb_B} at $\bX=\mathcal F(\bx)$ yields the stated system and its matrix form. $\Box$
\\
\\
The change from spatial to material coordinates does not introduce additional approximation error. More precisely, if the reconstructed spatial tight-binding system satisfies
\begin{equation*}
(EI-H_\Gamma)u=\mathcal R_\Gamma,
\end{equation*}
then its material-coordinate representation satisfies
\begin{equation*}
(EI-H_{\textrm{TB}})\mathcal P_{\mathcal F}u=\mathcal P_{\mathcal F}\mathcal R_\Gamma.
\end{equation*}
Moreover, we get
\begin{equation*}
\|\mathcal P_{\mathcal F}\mathcal R_\Gamma\|_{L^2(\Omega,\sqrt{\det g}\,d\bx)}=\|\mathcal R_\Gamma\|_{L^2(\Gamma,dS)}.
\end{equation*}
Thus, the reconstruction error is preserved in the corresponding weighted norm in material coordinates. Figure~\ref{fig:material_ambient_coordinates} illustrates the relationship between the material and ambient representations of the deformed honeycomb lattice, as well as the distinction between the discrete bond-shift operators and their continuum counterparts.

\subsection{Low-energy limits in material material coordinates}
In this subsection, we derive the low-energy limit of the tight-binding Hamiltonian in material coordinates.
\subsubsection{Matrix-valued Fourier symbol in material coordinates}
\label{subsec:material_symbol}
We now express the tight-binding Hamiltonian in material coordinates as a matrix-valued pseudodifferential operator. For the Fourier representation, we consider the full reference plane $\mathbb R^2$. Using the Fourier transform convention
\begin{equation*}
\widehat{u}(\bxi)=\int_{\mathbb R^2}e^{-{\tt i}\bx\cdot\bxi}u(\bx)\,d\bx,
\end{equation*}
the translation operators $\tau_{\pm\ba_i}$ in material coordinate, satisfy
\begin{equation*}
\widehat{\tau_{\pm\ba_i}u}(\bxi)=e^{\pm{\tt i}\ba_i\cdot\bxi}\widehat{u}(\bxi).
\end{equation*}
Hence, using the left Kohn--Nirenberg quantization, we obtain the following matrix-valued symbol of $H_{\textrm{TB}}$:
\begin{eqnarray*}
h_{\textrm{TB}}(\boldsymbol{x},\bxi)=
\begin{pmatrix}
	\varepsilon_A(\boldsymbol{x}) &\displaystyle\sum_{i=1}^{3} t_i^A(\boldsymbol{x}) e^{{\tt i}\ba_i\cdot\bxi}\\[0.8em]
	\displaystyle\sum_{i=1}^{3}t_i^B(\boldsymbol{x}) e^{-{\tt i}\ba_i\cdot\bxi}&\varepsilon_B(\boldsymbol{x}) \, ,
\end{pmatrix}.
\end{eqnarray*}
such that for $u=(u_A,u_B)^T \in \mathcal{S}(\R^2;\C^2)$
\begin{eqnarray*}
\left(H_{\textrm{TB}}\boldsymbol{u}\right)(\boldsymbol{x})=\cfrac{1}{(2\pi)^2}\int_{\mathbb{R}^2}e^{{\tt i}\boldsymbol{x}\cdot\bxi}h_{\textrm{TB}}(\boldsymbol{x},\bxi)\widehat{\boldsymbol{u}}(\bxi)\, d\bxi \, .
\end{eqnarray*}
For bounded hopping amplitudes and on-site energies, this operator extends to a bounded operator on $L^2(\R^2;\C^2)$. Hence, the momentum dependence of the symbol is generated by the constant reference-lattice translations $\ba_i$, whereas the deformation enters through the position dependence of the hopping amplitudes and on-site energies. Since the reference nearest-neighbour vectors $\ba_i$ are explicitly known, the determination of the symbol reduces to specifying the hopping amplitudes and on-site energies. 
\subsubsection{Finding the Dirac points}\label{FDD}
We decompose the diagonal part of the Hamiltonian symbol into a scalar
potential and a sublattice mass term by defining
\begin{eqnarray*}
V(\boldsymbol{x})=\cfrac{\varepsilon_A(\boldsymbol{x})+\varepsilon_B(\boldsymbol{x})}{2},\qquad m(\boldsymbol{x})=\cfrac{\varepsilon_A(\boldsymbol{x})-\varepsilon_B(\boldsymbol{x}) }{2}.
\end{eqnarray*}
The matrix-valued symbol can then be written as
\begin{eqnarray*}
h_{\textrm{TB}}(\boldsymbol{x},\bxi)=V(\boldsymbol{x})I+
\begin{pmatrix}
m(\boldsymbol{x})&h_{AB}(\boldsymbol{x},\bxi)\\[0.4em]
h_{BA}(\boldsymbol{x},\bxi)&-m(\boldsymbol{x})
\end{pmatrix},
\end{eqnarray*}
where
\begin{eqnarray*}
h_{AB}(\boldsymbol{x},\bxi) = \sum_{i=1}^{3}t_i^A(\boldsymbol{x}) e^{{\tt i}\ba_i\cdot\bxi},\qquad h_{BA}(\boldsymbol{x},\bxi)=\sum_{i=1}^{3}t_i^B(\boldsymbol{x}) e^{-{\tt i}\ba_i\cdot\bxi} \, .
\end{eqnarray*}
For the local dispersion analysis developed below, we assume that the hopping amplitudes vary slowly on the lattice scale. At leading order, we therefore approximate the symbol by a pointwise Hermitian matrix, that is $t_i^B(\boldsymbol{x}) \approx \overline{t_i^A}(\boldsymbol{x})$ so that $h_{BA}(\bx,\xi) = \overline{h_{AB}}(\bx,\bxi)$. \\
For each material position $\boldsymbol{x}$, we define the local valley momenta $\boldsymbol{K}_{\nu}(\boldsymbol{x})$, with $\nu=\pm$, when such valleys exist, according to the condition
\begin{eqnarray*}
h_{AB}\left(\boldsymbol{x},\boldsymbol{K}_{\nu}(\boldsymbol{x})\right)=0\, .
\end{eqnarray*}
For a Hermitian symbol, this also implies
\begin{eqnarray*}
h_{BA}\left(\boldsymbol{x},\boldsymbol{K}_{\nu}(\boldsymbol{x})\right)=0 \, .
\end{eqnarray*}
The low-energy momentum is introduced by writing
\begin{eqnarray*}
\bxi=\boldsymbol{K}_{\nu}(\boldsymbol{x})+ \boldsymbol{q} \, ,
\end{eqnarray*}
where $\boldsymbol{q}$ denotes the momentum measured relative to the local valley center and satisfies $|\boldsymbol{q}|\ll a_{\textrm{cc}}^{-1}$. The low-energy expansion is therefore performed on $h_{AB}\left(\boldsymbol{x}, \boldsymbol{K}_{\nu}(\boldsymbol{x})+\boldsymbol{q}\right)$, for small $\boldsymbol{q}$. The local dispersion relation is obtained from the eigenvalues of the matrix-valued symbol.

\begin{prop}[Local valley dispersion and mass gap]
\label{prop:local_dirac_points}
Under the above assumptions, the following properties hold:
\begin{itemize}
\item If $m(\bx)=0$, the two bands touch conically at the local valley momentum $\boldsymbol K_\nu(\bx)$ and at the energy $V(\bx)$.
\item If $m(\bx)\neq 0$, the degeneracy is lifted and a local mass gap opens, given by
\begin{equation*}
\Delta(\bx)=2|m(\bx)| \, .
\end{equation*}
\end{itemize}
\end{prop}
\noindent{\bf Proof.} 
By the pointwise Hermiticity of the symbol, we have $h_{BA}=\overline{h_{AB}}$ and $V,m\in\mathbb R$. The characteristic equation reads
\begin{equation*}
(V(\bx)-E)^2-m(\bx)^2-|h_{AB}(\bx,\bxi)|^2=0 \, ,
\end{equation*}
yielding the two eigenvalues 
\begin{equation*}
E_{\pm}(\bx,\bxi)=V(\bx)\pm\sqrt{m(\bx)^2+|h_{AB}(\bx,\bxi)|^2} \, .
\end{equation*}
At a local valley center $\boldsymbol K_\nu(\bx)$, we therefore have
\begin{equation*}
E_{\pm}(\bx,\boldsymbol K_\nu(\bx)) =V(\bx)\pm|m(\bx)| \, .
\end{equation*}
Consequently, when $m(\bx)\neq 0$, the local mass gap is given by $\Delta(\bx)=2|m(\bx)|$. \\
When $m(\bx)=0$, a Taylor expansion around the local
valley center gives
\begin{equation*}
E_{\pm}(\bx,\boldsymbol K_\nu(\bx)+\boldsymbol q)=V(\bx)\pm \left|\nabla_{\bxi}h_{AB} (\bx,\boldsymbol K_\nu(\bx))\cdot\boldsymbol q\right| +\mathcal O(|\boldsymbol q|^2) \, .
\end{equation*}
By the nondegeneracy condition
\begin{equation*}
\det\left[D_{\bxi}
\begin{pmatrix}
\operatorname{Re}h_{AB}\\
\operatorname{Im}h_{AB}
\end{pmatrix}
\right]_{\bxi=\boldsymbol K_\nu(\bx)} \neq 0,
\end{equation*}
the linearized map from $\mathbb R^2$ to $\mathbb C\simeq\mathbb R^2$ is invertible. Hence, the two bands touch conically at the energy $V(\bx)$. $\Box$
\subsubsection{Low-energy limit}
We now linearize the pointwise Hermitian approximation of the tight-binding symbol in momentum around the local valley center $\boldsymbol{K}_{\nu}(\boldsymbol{x})$. Recall that
\begin{eqnarray*}
h_{\textrm{TB}}(\boldsymbol{x},\bxi) = V(\boldsymbol{x})I+
\begin{pmatrix}
m(\boldsymbol{x})&h_{AB}(\boldsymbol{x},\bxi)\\[0.4em]
h_{BA}(\boldsymbol{x},\bxi)&-m(\boldsymbol{x})
\end{pmatrix},
\end{eqnarray*}
where
\begin{eqnarray*}
h_{AB}(\boldsymbol{x},\bxi) =\sum_{i=1}^{3}t_i^A(\boldsymbol{x}) e^{{\tt i}\ba_i\cdot\bxi}, \qquad h_{BA}(\boldsymbol{x},\bxi) =\sum_{i=1}^{3}t_i^B(\boldsymbol{x}) e^{-{\tt i}\ba_i\cdot\bxi} \, .
\end{eqnarray*}
For each $\boldsymbol{x}$, assume that a local valley center $\boldsymbol{K}_{\nu}(\boldsymbol{x})$ exists and satisfies
\begin{eqnarray*}
h_{AB}\left(\boldsymbol{x},\boldsymbol{K}_{\nu}(\boldsymbol{x})\right)=0, \qquad h_{BA}\left(\boldsymbol{x},\boldsymbol{K}_{\nu}(\boldsymbol{x})\right)=0 \, .
\end{eqnarray*}
We introduce the momentum measured relative to the local valley center by
\begin{eqnarray*}
\boldsymbol{q}=\bxi-\boldsymbol{K}_{\nu}(\boldsymbol{x}) \, ,
\end{eqnarray*}
or equivalently,
\begin{eqnarray*}
\bxi=\boldsymbol{K}_{\nu}(\boldsymbol{x})+\boldsymbol{q} \, .
\end{eqnarray*}
Throughout the following analysis, we assume that the local valley centers exist and are nondegenerate. The low-energy regime corresponds to small values of $\boldsymbol{q}$. For each fixed material position $\boldsymbol{x}$, the symbol is Taylor expanded with respect to the momentum variable:
\begin{eqnarray*}
h_{\textrm{TB}}(\boldsymbol{x},\boldsymbol{K}_{\nu}(\boldsymbol{x})+\boldsymbol{q}) &=&h_{\textrm{TB}}(\boldsymbol{x},\boldsymbol{K}_{\nu}(\boldsymbol{x})) +\sum_{j=1}^{2} \cfrac{\partial h_{\textrm{TB}}}{\partial \xi_j}(\boldsymbol{x},\boldsymbol{K}_{\nu}(\boldsymbol{x})\big)q_j +O(a^2_{\textrm{cc}}|\boldsymbol{q}|^2).
\end{eqnarray*}
 By definition of the local valley center, the off-diagonal entries vanish at zeroth order. Therefore,
\begin{eqnarray*}
h_{\textrm{TB}}\left(\boldsymbol{x},\boldsymbol{K}_{\nu}(\boldsymbol{x})\right)=V(\boldsymbol{x})I+m(\boldsymbol{x})\sigma_3 \, .
\end{eqnarray*}
The momentum dependence at first order is entirely contained in the
off-diagonal entries. We have
\begin{eqnarray*}
\cfrac{\partial h_{AB}}{\partial \xi_j}(\boldsymbol{x},\bxi) ={\tt i}\sum_{i=1}^{3}t_i^A(\boldsymbol{x})\delta_i^j e^{{\tt i}\ba_i\cdot\bxi}, \qquad \cfrac{\partial h_{BA}}{\partial \xi_j}(\boldsymbol{x},\bxi) =-{\tt i}\sum_{i=1}^{3}t_i^B(\boldsymbol{x})\delta_i^j e^{-{\tt i}\ba_i\cdot\bxi},
\end{eqnarray*}
where $\delta_i^j$ denotes the $j$-th component of
$\ba_i$. We define the local velocity coefficients
\begin{eqnarray*}
v_{\nu,j}^{A}(\boldsymbol{x})=\cfrac{\partial h_{AB}}{\partial \xi_j}(\boldsymbol{x},\boldsymbol{K}_{\nu}(\boldsymbol{x})), \qquad v_{\nu,j}^{B}(\boldsymbol{x})=\cfrac{\partial h_{BA}}{\partial \xi_j}(\boldsymbol{x},\boldsymbol{K}_{\nu}(\boldsymbol{x})) \, .
\end{eqnarray*}
Explicitly,
\begin{eqnarray*}
v_{\nu,j}^{A}(\boldsymbol{x})={\tt i}\sum_{i=1}^{3}t_i^A(\boldsymbol{x})\delta_i^j e^{{\tt i}\ba_i\cdot\boldsymbol{K}_{\nu}(\boldsymbol{x})}, \qquad v_{\nu,j}^{B}(\boldsymbol{x})=-{\tt i}\sum_{i=1}^{3}t_i^B(\boldsymbol{x})\delta_i^je^{-{\tt i}\ba_i\cdot\boldsymbol{K}_{\nu}(\boldsymbol{x})}\, .
\end{eqnarray*}
The first-order expansion of the off-diagonal symbols is consequently
\begin{eqnarray*}
h_{AB}\left(\boldsymbol{x},\boldsymbol{K}_{\nu}(\boldsymbol{x})+\boldsymbol{q}\right)=\sum_{j=1}^{2}v_{\nu,j}^{A}(\boldsymbol{x})q_j+O\left(|\boldsymbol{q}|^2\right) \, ,
\end{eqnarray*}
and
\begin{eqnarray*}
h_{BA}\left(\boldsymbol{x},\boldsymbol{K}_{\nu}(\boldsymbol{x})+\boldsymbol{q}\right)=\sum_{j=1}^{2}v_{\nu,j}^{B}(\boldsymbol{x})q_j+O\left(|\boldsymbol{q}|^2\right) \, .
\end{eqnarray*}
Hence
\begin{eqnarray*}
h_{\textrm{TB}}\left(\boldsymbol{x},\boldsymbol{K}_{\nu}(\boldsymbol{x})+\boldsymbol{q}\right)=h_{\nu}^{\mathrm{lin}}(\boldsymbol{x},\boldsymbol{q})+O\left(|\boldsymbol{q}|^2\right).
\end{eqnarray*}
If $H_{\textrm{TB}}$ is Hermitian then $h_{BA}=\overline{h_{AB}}$, and differentiating this identity with respect to $\xi_j$ gives
\begin{eqnarray*}
v_{\nu,j}^{B}(\boldsymbol{x})=\overline{v_{\nu,j}^{A}}(\boldsymbol{x}) \, .
\end{eqnarray*}
Hence $h_{\nu}^{\mathrm{lin}}$ is Hermitian.  We then have proven the following proposition.
\begin{prop}[Linearized low-energy symbol]
\label{prop:linearized_low_energy_symbol}
Under the above assumptions, the linearized low-energy symbol around the valley $\nu$, is the following operator symbol:
\begin{eqnarray*}
h_{\nu}^{\mathrm{lin}}(\boldsymbol{x},\boldsymbol{q})=V(\boldsymbol{x})I+m(\boldsymbol{x})\sigma_3+\sum_{j=1}^{2}
\begin{pmatrix}
0&v_{\nu,j}^{A}(\boldsymbol{x})\\[0.4em]
v_{\nu,j}^{B}(\boldsymbol{x})&0
\end{pmatrix}q_j \, .
\end{eqnarray*}
Under the pointwise Hermiticity assumption on the tight-binding symbol, the linearized symbol $h_\nu^{\mathrm{lin}}$ is also pointwise Hermitian.
\end{prop}
Notice that under hermiticity conditions, $h_{\nu}^{\mathrm{lin}}$ is the symbol of a Dirac-like operator.

\medskip

The coefficients $v_{\nu,j}^{\alpha}(\boldsymbol{x})$ with $\alpha=A,B$, determine the local slope and anisotropy of the dispersion relation around the valley center. They will become the position-dependent velocity coefficients of the effective first-order continuum operator.

\subsubsection{Choice of quantization convention}
\label{subsec:quantization_convention}
The appropriate quantization convention is determined by the ordering of the coefficients and translation operators in the original tight-binding Hamiltonian. In material coordinates,
\begin{eqnarray*}
t_i^A(\boldsymbol{x})u_B(\boldsymbol{x}+\ba_i)=\cfrac{1}{(2\pi)^2}\int_{\mathbb{R}^2}e^{{\tt i}\boldsymbol{x}\cdot\bxi}t_i^A(\boldsymbol{x})e^{{\tt i}\ba_i\cdot\bxi} \widehat{u}_B(\bxi)\,d\bxi.
\end{eqnarray*}
This is precisely the left Kohn--Nirenberg quantization
\begin{eqnarray*}
\left(\operatorname{Op}_{\mathrm{KN}}(a)u\right)(\boldsymbol{x})=\cfrac{1}{(2\pi)^2}\int_{\mathbb{R}^2}e^{{\tt i}\boldsymbol{x}\cdot\bxi}a(\boldsymbol{x},\bxi)\widehat{u}(\bxi)\,d\bxi \, .
\end{eqnarray*}
Thus, the symbol derived directly from the reconstructed tight-binding operator is naturally a left Kohn--Nirenberg symbol. After linearization around the local valley center $\boldsymbol{K}_{\nu}(\boldsymbol{x})$, and expressing the preceding linearized symbol in terms of $\bxi$ rather than $\boldsymbol{q}$, we write
\begin{eqnarray*}
h_{\nu}^{\mathrm{lin}}(\boldsymbol{x},\bxi)=V(\boldsymbol{x})I+m(\boldsymbol{x})\sigma_3+\sum_{j=1}^{2}A_{\nu}^{j}(\boldsymbol{x})\left(\xi_j-K_{\nu,j}(\boldsymbol{x})\right) \, ,
\end{eqnarray*}
where
\begin{eqnarray*}
A_{\nu}^{j}(\boldsymbol{x})=
\begin{pmatrix}
0&v_{\nu,j}^{A}(\boldsymbol{x})\\[0.4em]
v_{\nu,j}^{B}(\boldsymbol{x})&0
\end{pmatrix} \, .
\end{eqnarray*}
We can state the following proposition.
\begin{prop}[Left quantization of the linearized symbol]\label{prop:kn_effective_operator}
Under the above assumptions, left Kohn--Nirenberg quantization of $h_{\nu}^{\mathrm{lin}}(\boldsymbol{x},\bxi)$ gives
\begin{eqnarray*}
H_{\nu,\mathrm{KN}}^{\mathrm{eff}}=V(\boldsymbol{x})I+m(\boldsymbol{x})\sigma_3+\sum_{j=1}^{2}A_{\nu}^{j}(\boldsymbol{x})\left(-{\tt i}\partial_{x_j}-K_{\nu,j}(\boldsymbol{x})\right) \, .
\end{eqnarray*}
\end{prop}
Although the principal matrices $A_\nu^j$ are Hermitian under the pointwise Hermiticity assumption on the linearized symbol, the left-quantized effective Hamiltonian is not usually formally symmetric, as $\big(-{\tt i}A_\nu^j\partial_{x_j}\big)^* = -{\tt i}A_\nu^j\partial_{x_j} -{\tt i}\partial_{x_j}A_\nu^j$. A formally symmetric realization therefore generally requires additional zeroth-order contributions.

Hereafter, under hermiticity conditions, the Dirac-like operators, such as the one derived in the above proposition will simply denoted by $H_{\textrm{D}}$.

\medskip

Hence the position-dependent coefficients remain to the left of the derivatives, exactly as dictated by the original microscopic operator ordering. With respect to the flat material-coordinate measure $d\boldsymbol{x}$ on $\mathbb R^2$, the bond adjoint satisfies
\begin{eqnarray*}
\left(t_i(\boldsymbol{x})\tau_{\ba_i}\right)^* = \tau_{-\ba_i}\overline{t_i}(\boldsymbol{x}) = \overline{t_i}(\boldsymbol{x}-\ba_i) \tau_{-\ba_i} \, .
\end{eqnarray*}
Consequently, the exact bond-level adjoint condition is
\begin{eqnarray*}
t_i^B(\boldsymbol{x})=\overline{t_i^A}(\boldsymbol{x}-\ba_i) \, .
\end{eqnarray*}
Together with real on-site energies, this gives formal symmetry of the tight-binding operator. For bounded hopping amplitudes and on-site energies, it gives a bounded self-adjoint operator on $L^2(\mathbb R^2;\mathbb C^2)$.

\medskip 

 The exact tight-binding operator may be self-adjoint even though its left symbol is not pointwise Hermitian.  Consequently, it does not necessarily require the left symbol to satisfy
\begin{eqnarray*}
h_{BA}(\boldsymbol{x},\bxi)=\overline{h_{AB}}(\boldsymbol{x},\bxi) \, ,
\end{eqnarray*}
at the same material point. This pointwise Hermiticity relation is recovered at leading order when the hopping amplitudes vary slowly on the lattice scale. In particular, the simultaneous valley-zero conditions used above are an additional assumption for the exact left symbol; they do not follow from exact operator self-adjointness alone. For this reason, the natural procedure is to derive and linearize the symbol using left Kohn--Nirenberg quantization, which follows directly from the microscopic operator ordering. The resulting effective operator may then be rewritten using symmetric ordering, provided that the corresponding subprincipal correction is retained. A formally symmetric Dirac operator additionally requires the appropriate Hermiticity conditions on the resulting coefficients.

\subsubsection{Comparison with a Dirac Hamiltonian in curved space}
\label{subsec:comparison_curved_dirac}

We now compare the effective Hamiltonian obtained from the tight-binding model with the standard form of a Dirac Hamiltonian on a curved two-dimensional surface, see \cite{pre}. Throughout this subsection, we work in units in which $\hbar=1$. We retain the left-ordered form inherited from the microscopic operator. The left-quantized effective Hamiltonian associated with valley $\nu$ is
\begin{eqnarray*}
H_{\nu}^{\mathrm{eff}}=V(\boldsymbol x)I+m(\boldsymbol x)\sigma_3+\sum_{j=1}^{2}A_\nu^j(\boldsymbol x) \big(-{\tt i}\partial_{x_j} -K_{\nu,j}(\boldsymbol x)\big) \, ,
\end{eqnarray*}
where
\begin{eqnarray*}
A_\nu^j(\boldsymbol x)=
\begin{pmatrix}
0 & v_{\nu,j}^{A}(\boldsymbol x)\\[0.4em]
v_{\nu,j}^{B}(\boldsymbol x) & 0
\end{pmatrix} \, .
\end{eqnarray*}
For a static two-dimensional metric $g_{ij}(\boldsymbol x)$, a Dirac Hamiltonian may be written locally as
\begin{eqnarray*}
H_{\textrm{curve}}=V_g(\boldsymbol x)I+m_g(\boldsymbol x)\sigma_3 -{\tt i}v_F\sum_{a=1}^{2}\sum_{j=1}^{2}\sigma^a e_a^{\;j}(\boldsymbol x) \big(\partial_{x_j}+\Omega_j(\boldsymbol x) -{\tt i}\mathcal A_j(\boldsymbol x)\big) \, ,
\end{eqnarray*}
where $v_F>0$ is a reference Fermi velocity, $e_a^{\;j}$ denotes an inverse zweibein, $\Omega_j$ is the spin connection, and $\mathcal A_j$ is an additional Abelian gauge field. The inverse metric is related to the zweibein by
\begin{eqnarray*}
g^{ij}(\boldsymbol x)=\sum_{a=1}^{2}e_a^{\;i}(\boldsymbol x)e_a^{\;j}(\boldsymbol x) \, .
\end{eqnarray*}
Expanding the curved-space Hamiltonian gives
\begin{eqnarray*}
H_{\textrm{curve}}=V_g(\boldsymbol x)I+m_g(\boldsymbol x)\sigma_3 -{\tt i}v_F\sigma^a e_a^{\;j}\partial_{x_j} -{\tt i}v_F\sigma^a e_a^{\;j}\Omega_j -v_F\sigma^a e_a^{\;j}\mathcal A_j \, ,
\end{eqnarray*}
where summation over repeated indices is understood. The principal first-order term of the effective tight-binding Hamiltonian is
\begin{eqnarray*}
-{\tt i}A_\nu^j(\boldsymbol x)\partial_{x_j} \, ,
\end{eqnarray*}
whereas the principal first-order term of the curved-space Dirac Hamiltonian is
\begin{eqnarray*}
-{\tt i}v_F\sigma^a e_a^{\;j}(\boldsymbol x) \partial_{x_j} \, .
\end{eqnarray*}
This suggests the identification
\begin{eqnarray*}
A_\nu^j(\boldsymbol x) =v_F\sum_{a=1}^{2}\sigma^a e_{\nu,a}^{\;\;j}(\boldsymbol x) \, .
\end{eqnarray*}
Since $A_\nu^j$ is off-diagonal, it may be decomposed
in the basis $\sigma_1,\sigma_2$:
\begin{eqnarray*}
A_\nu^j=a_{\nu,1}^{\;j}\sigma_1 +a_{\nu,2}^{\;j}\sigma_2 \, .
\end{eqnarray*}
Accordingly, an effective inverse zweibein may be defined by
\begin{eqnarray*}
e_{\nu,a}^{\;\;j}=\cfrac{1}{v_F}a_{\nu,a}^{\;j} \, ,
\end{eqnarray*}
provided that these coefficients are real and the frame is invertible. If the Hermiticity relation $v_{\nu,j}^{B}=\overline{v_{\nu,j}^{A}}$ holds, and if
\begin{eqnarray*}
v_{\nu,j}^{A}=\alpha_{\nu,j}-{\tt i}\beta_{\nu,j}, \qquad v_{\nu,j}^{B}=\alpha_{\nu,j}+{\tt i}\beta_{\nu,j} \, ,
\end{eqnarray*}
with $\alpha_{\nu,j},\beta_{\nu,j}\in\mathbb R$, then we get
\begin{eqnarray*}
A_\nu^j=\alpha_{\nu,j}\sigma_1+\beta_{\nu,j}\sigma_2 \, ,
\end{eqnarray*}
and hence
\begin{eqnarray*}
e_{\nu,1}^{\;\;j}=\cfrac{\alpha_{\nu,j}}{v_F}, \qquad e_{\nu,2}^{\;\;j}=\cfrac{\beta_{\nu,j}}{v_F} \, .
\end{eqnarray*}
The invertibility of the effective zweibein follows from the nondegeneracy assumption on the local valley centers used in Prop. \ref{prop:local_dirac_points}. The corresponding effective inverse metric is
\begin{eqnarray*}
g_{\nu,\mathrm{eff}}^{ij}=\sum_{a=1}^{2}e_{\nu,a}^{\;\;i}e_{\nu,a}^{\;\;j} \, .
\end{eqnarray*}
Equivalently, it can be extracted directly from the principal matrices through the Clifford relation
\begin{eqnarray}\label{clifford}
\cfrac{1}{2}\left\{A_\nu^i,A_\nu^j\right\}=v_F^2g_{\nu,\mathrm{eff}}^{ij}I \, .
\end{eqnarray}
Indeed, using
\begin{eqnarray*}
\left\{\sigma^a,\sigma^b\right\}=2\delta^{ab}I \, ,
\end{eqnarray*}
one obtains
\begin{eqnarray*}
\cfrac{1}{2}\left\{A_\nu^i,A_\nu^j\right\}=v_F^2e_{\nu,a}^{\;\;i}e_{\nu,a}^{\;\;j}I \, .
\end{eqnarray*}
The effective metric obtained in this way is not automatically identical to the metric induced by the embedding map,
\begin{eqnarray*}
g_{ij}^{\mathrm{geom}}(\boldsymbol x)=\partial_{x_i}\mathcal F(\boldsymbol x)\cdot\partial_{x_j}\mathcal F(\boldsymbol x) \, .
\end{eqnarray*}
More precisely, $g_{\nu,\mathrm{eff}}^{ij}$ need not coincide with the inverse of $g_{ij}^{\mathrm{geom}}$. Such an identification requires additional assumptions on the dependence of the hopping amplitudes on the deformed bond geometry. In general, $g_{\nu,\mathrm{eff}}^{ij}$ contains both geometric and microscopic information. Thus, the effective metric characterizes the geometry of low-energy electronic propagation rather than necessarily the intrinsic geometry of the physical surface. The position-dependent valley center produces the zeroth-order term
\begin{eqnarray*}
-\sum_{j=1}^{2}A_\nu^jK_{\nu,j} \, .
\end{eqnarray*}
Using the effective-frame identification, this term becomes
\begin{eqnarray*}
-v_F\sigma^a e_{\nu,a}^{\;\;j}K_{\nu,j} \, ,
\end{eqnarray*}
which has the same algebraic form as the gauge-field contribution in the curved-space Dirac Hamiltonian,
\begin{eqnarray*}
-v_F\sigma^a e_a^{\;j}\mathcal A_j \, .
\end{eqnarray*}
To separate the large reference valley momentum from its slowly varying displacement, one writes
\begin{eqnarray*}
\boldsymbol K_\nu(\boldsymbol x)=\boldsymbol K_\nu^{(0)}+\delta\boldsymbol K_\nu(\boldsymbol x) \, .
\end{eqnarray*}
After removing the constant carrier momentum $\boldsymbol K_\nu^{(0)}$ by the transformation
\begin{eqnarray*}
u(\boldsymbol x)=e^{{\tt i}\boldsymbol K_\nu^{(0)}\cdot\boldsymbol x}w(\boldsymbol x)\, ,
\end{eqnarray*}
the remaining momentum-shift term is
\begin{eqnarray*}
-\sum_{j=1}^{2}A_\nu^j\delta K_{\nu,j} \, ,
\end{eqnarray*}
and the slowly varying shift $\delta\boldsymbol K_\nu$ may be interpreted as an effective valley-dependent gauge field. The directly quantized linearized Hamiltonian contains no explicit spin-connection term. The curved-space Dirac Hamiltonian, however, contains
\begin{eqnarray*}
-{\tt i}v_F\sigma^a e_a^{\;j}\Omega_j \, .
\end{eqnarray*}
This contribution is of zeroth differential order and is not determined by the principal momentum linearization alone. Additional zeroth-order contributions may arise from subprincipal terms, from the position dependence of the local pseudospin basis, or from the choice of Hilbert-space measure. The identification of the effective zweibein and metric therefore establishes the principal Dirac structure of the low-energy Hamiltonian, but does not by itself establish equivalence with the geometric Dirac operator associated with that metric.

\begin{prop}[Effective Dirac structure and electronic metric]
\label{prop:effective_curved_dirac}
Assume that $v_{\nu,j}^{B}=\overline{v_{\nu,j}^{A}}$ and that the local valley centers are nondegenerate. After removing the constant carrier momentum $\boldsymbol K_\nu^{(0)}$, the Dirac-like Hamiltonian derived in Proposition~\ref{prop:kn_effective_operator} takes the form
\begin{eqnarray*}
H_{\nu}^{\mathrm{eff}}=VI+m\sigma_3-{\tt i}v_F\sigma^a e_{\nu,a}^{\;\;j}\partial_{x_j} -v_F\sigma^a e_{\nu,a}^{\;\;j}\delta K_{\nu,j} \, .
\end{eqnarray*}
Operator $H_{\nu}^{\mathrm{eff}}$ has the same principal Dirac structure and momentum-shift term as
\begin{eqnarray*}
H_{\nu,\textrm{curve}}=VI+m\sigma_3-{\tt i}v_F\sigma^a e_{\nu,a}^{\;\;j} \left(\partial_{x_j}+\Omega_{\nu,j} -{\tt i}\mathcal A_{\nu,j}\right) \, ,
\end{eqnarray*}
with the identifications
\begin{eqnarray*}
A_\nu^j=v_F\sigma^a e_{\nu,a}^{\;\;j}, \qquad \mathcal A_{\nu,j}=\delta K_{\nu,j} \, ,
\end{eqnarray*}
up to the undetermined spin-connection and other zeroth-order contributions.
\end{prop}

\medskip

\noindent{\bf Proof.}
Under the Hermiticity condition $v_{\nu,j}^{B}=\overline{v_{\nu,j}^{A}}$, the real matrix $(e_{\nu,a}^{\;\;j})_{a,j=1}^{2}$ is invertible by the nondegeneracy of the local valley centers. Indeed,
\begin{eqnarray*}
\det(e_{\nu,a}^{\;\;j})=-\cfrac{1}{v_F^2}\det\left[D_{\bxi}
\begin{pmatrix}
\operatorname{Re}h_{AB}\\
\operatorname{Im}h_{AB}
\end{pmatrix}
\right]_{\bxi=\boldsymbol K_\nu(\boldsymbol x)} \neq 0 \, .
\end{eqnarray*}
Consequently, its Gram matrix
\begin{eqnarray*}
g_{\nu,\mathrm{eff}}^{ij}=\sum_{a=1}^{2}e_{\nu,a}^{\;\;i}e_{\nu,a}^{\;\;j}
\end{eqnarray*}
is positive definite, and \eqref{clifford} holds. Let $U_\nu$ denote multiplication by $e^{{\tt i}\boldsymbol K_\nu^{(0)}\cdot\boldsymbol x}$. The conjugation $U_\nu^{-1}H_\nu^{\mathrm{eff}}U_\nu$ replaces $-{\tt i}\partial_{x_j}-K_{\nu,j}$ by $-{\tt i}\partial_{x_j}-\delta K_{\nu,j}$. Substituting $A_\nu^j=v_F\sigma^a e_{\nu,a}^{\;\;j}$ then gives the displayed effective Hamiltonian. Finally, expanding $H_{\nu,\textrm{curve}}$ shows that its principal first-order and gauge-field terms agree with those of the effective Hamiltonian, while the explicit spin-connection term is of zeroth differential order. $\Box$

\section{Explicit microlocal derivation of low energy limit models}\label{sec:graphene}
The analysis developed in the previous section provides a formal derivation of the low-energy effective model, but it does not necessarily lead to fully explicit expressions for all the coefficients entering  in the resulting Dirac operator. In this section, the objective is the explicit construction of Dirac-like operators from a given in- and out-of plan displacement field $\mathcal{F}$. In contrast with the previous analysis, which was formulated in intrinsic material coordinates, the derivation below is carried out directly in ambient Cartesian coordinates which allows for a straightforward expression of the deformation tensors. In addition, for the sake of simplicity, we again consider hereafter from the nearest-neighbour tight-binding Hamiltonian introduced above, after setting the on-site energies to zero.  We then consider a local deformation described by the map
\begin{eqnarray}\label{F}
\mathcal{F}(\bx)=\left(\bx+\bu(\bx),h(\bx)\right), \qquad \bx\in\mathbb R^2 \, .
\end{eqnarray}
Throughout this section, $\bx=(x,y)$ denotes the material coordinates in the reference configuration, whereas $\bX=(X,Y,Z)=\mathcal{F}(\bx)$ denotes the ambient Cartesian coordinates in the deformed configuration. In particular, we have $(X,Y)=\bx+\bu(\bx)$. We assume that $\mathcal{F}$ is a smooth embedding and denote by
\begin{eqnarray*}
\Gamma=\mathcal{F}(\mathbb R^2)\subset\mathbb R^3
\end{eqnarray*}
the deformed graphene surface. We assume that $\bx \rightarrow \bx + \bu(\bx)$ is locally invertible. The physical vector joining an $A$-site at $\bX=\mathcal{F}(\bx)$ to its $i$th neighbouring $B$-site is denoted by
\begin{eqnarray*}
\widetilde{\ba}_i(\bx)=\mathcal{F}(\bx+\ba_i)-\mathcal{F}(\bx) \, .
\end{eqnarray*}
Accordingly, the bond map introduced in the previous section takes the form
\begin{eqnarray*}
\Phi_i^{A\to B}(\bX)=\bX+\widetilde{\ba}_i(\bx) \, .
\end{eqnarray*}
Thus, the corresponding pullback operator may be represented as the position-dependent shift
\begin{eqnarray*}
\tau_{\widetilde{\ba}_i(\bx)}f(\bX)=f\left(\bX+\widetilde{\ba}_i(\bx)\right) \, .
\end{eqnarray*}
Under the slowly varying deformation assumption, we approximate the reverse bond vector by $-\widetilde{\ba}_i(\bx)$ and the forward and reverse hopping amplitudes by the same real local coefficient $t_i^\pi(\bX)$. Accordingly, starting from \eqref{Hgamma}, we consider the following locally approximated nearest-neighbour tight-binding Hamiltonian:
\begin{equation}
\label{TBnon}
H_{\textrm{TB}}=\sum_{i=1}^3t_i^\pi(\bX)\left(\tau_{\widetilde{\ba}_i(\bx)}\sigma_++\tau_{-\widetilde{\ba}_i(\bx)}\sigma_- \right) \, ,
\end{equation}
where
\begin{eqnarray*}
  \left.
  \begin{array}{l}
  \sigma_{+}=\cfrac{1}{2}(\sigma_x+ {\tt i}\sigma_y)=\left( \begin{array}{cc}
                      0 &  1\\
                      0 &  0 
                  \end{array}\right), \, \sigma_{-}=\cfrac{1}{2}(\sigma_x- {\tt i}\sigma_y)=\left( \begin{array}{cc}
                      0 &  0\\
                      1  &  0 
  \end{array}\right)\, .
  \end{array}
  \right.
\end{eqnarray*}
Here $t_i^\pi(\bX)$ denotes the position-dependent nearest-neighbour hopping amplitude associated with the $i$th bond, retaining only the contribution from the $\pi$-orbital overlap. Hence, \eqref{TBnon} is locally approximate representative of the ambiant space of the operator introduced in Prop. \ref{Homega}. The operators appearing in \eqref{TBnon} are generalized translation operators of the form \eqref{TBnon}, associated with the local physical bond vectors.
Unlike the case of constant bond vectors, the position-dependent shift operators appearing in \eqref{TBnon} may be interpreted as Fourier integral operators, provided that the corresponding ambient shift maps are local diffeomorphisms; see Subsection~\ref{subsec:pdo-fio}. This observation provides the starting point for the microlocal approximation developed below.

\medskip

We will first consider in Subsection \ref{sec:pi} (resp. Subsection \ref{sec:sigma}), the case of tight-binding models which only includes the contribution of $\pi$-orbital (resp. $\sigma$-orbitals) overlaps.  Unlike the previous section, in the following we derive explicit expressions of the Dirac operators as a function of the displacement field.

\subsection{General principle}
The general strategy for deriving low-energy limits from quantum lattice operators associated with locally deformed two-dimensional materials, such as graphene, silicene, and bilayer graphene, is based on shift operators arising from tight-binding models. After reconstruction in continuum variables, the tight-binding Hamiltonian is represented as an operator
\begin{eqnarray*}
H_{\textrm{TB}}:L^2(\mathbb R^d;\mathbb C^p)\longrightarrow L^2(\mathbb R^d;\mathbb C^p) \, ,
\end{eqnarray*}
with $p\in 2\mathbb N$. Here $d=2$ for a formulation in material coordinates and $d=3$ for an ambient Cartesian formulation. In the latter case, the operator is constructed using ambient extensions of the surface fields. In the situations considered below, $H_{\textrm{TB}}$ is typically an order-$0$ Fourier integral operator of fiber dimension $p$, with for instance $p=2$ for monolayer graphene and $p=4$ for bilayer graphene or silicene. The proposed strategy for determining the corresponding low-energy effective operator consists of the following steps:
\begin{enumerate}
	\item Approximation of the tight-binding Fourier integral operator $H_{\textrm{TB}}$ by a pseudodifferential operator $H^{(\textrm{a})}_{\textrm{TB}}$.
	\item Computation of the dispersion relation associated with $H^{(\textrm{a})}_{\textrm{TB}}$ and determination of its Dirac point(s).
	\item Expansion of the matrix-valued symbol $\sigma[H^{(\textrm{a})}_{\textrm{TB}}]$ around the Dirac point(s).
	\item Reconstruction of the corresponding first-order Dirac-like effective
	operators.
\end{enumerate}
This methodology allows us to recover standard effective models obtained from tight-binding descriptions, see for instance \cite{naumis}, while also providing a systematic framework for deriving more general low-energy operators in the presence of local deformations.

\subsection{Mathematical setting}\label{subsec:setting}
We now specify the geometrical quantities entering the locally deformed tight-binding model. For any point of pristine graphene, its deformed position though the deformation map \eqref{F}, is
\begin{eqnarray*}
\bX = \mathcal{F}(\bx)= \left(x+u_x(\bx),y+u_y(\bx),h(\bx)\right) \, .
\end{eqnarray*}
Consider two nearby points $\bX_i=\widetilde{\bx}_i=(\bx_i,0)$ ($i=1,2$) of the reference lattice, and their corresponding images
\begin{eqnarray*}
\bX_1=\mathcal{F}(\bx_1), \qquad \bX_2=\mathcal{F}(\bx_2)\, .
\end{eqnarray*}
A Taylor expansion of the deformation map gives
\begin{eqnarray*}
\bX_2-\bX_1=D\mathcal{F}(\bx_1)(\bx_2-\bx_1) +O(|\bx_2-\bx_1|^2) \, ,
\end{eqnarray*}
where
\begin{eqnarray*}
D\mathcal{F}(\bx)=
\begin{pmatrix}
1+\partial_xu_x(\bx)&\partial_yu_x(\bx)
\\
\partial_xu_y(\bx)&1+\partial_yu_y(\bx)
\\
\partial_xh(\bx)&\partial_yh(\bx)
\end{pmatrix} \, .
\end{eqnarray*}
Next, we define the usual in-plane symmetric strain tensor
\begin{eqnarray*}
\bepsilon(\bx)=\cfrac{1}{2}\left(\nabla\bu(\bx)+\nabla\bu(\bx)^{T} \right) \, ,
\end{eqnarray*}
that is,
\begin{eqnarray*}
\varepsilon_{xx}(\bx)=\partial_xu_x(\bx),\qquad\varepsilon_{yy}(\bx)=\partial_yu_y(\bx),\qquad\varepsilon_{xy}(\bx)=\varepsilon_{yx}(\bx)=\cfrac{1}{2}\left(\partial_yu_x(\bx)+\partial_xu_y(\bx)\right) \, .
\end{eqnarray*}
We also denote by
\begin{eqnarray*}
\boldsymbol\omega(\bx)=\cfrac{1}{2}\left(\nabla\bu(\bx)-\nabla\bu(\bx)^T\right)
\end{eqnarray*}
the infinitesimal rotation tensor. In the following, we assume that the infinitesimal rotation tensor $\boldsymbol\omega$ is sufficiently small to be neglected at the retained approximation order. Although this contribution does not affect the bond lengths at first order, it generally affects the orientation of the deformed bond vectors. Accordingly, we introduce the following matrix describing the deformation of the bonds in ambiant pambient-space extension of the strain tensor
\begin{eqnarray*}
\widetilde{\bepsilon}(\bx)=
\begin{pmatrix}
\varepsilon_{xx}(\bx) &\varepsilon_{xy}(\bx) &0\\
\varepsilon_{yx}(\bx)&\varepsilon_{yy}(\bx)&0\\
\partial_xh(\bx)&\partial_yh(\bx)&0
\end{pmatrix} \, .
\end{eqnarray*}

Let $\ba_i\in\mathbb R^2$, $i=1,2,3$, denote the three nearest-neighbour vectors of the reference honeycomb lattice, and let
\begin{eqnarray*}
\widetilde{\ba}_i=(\ba_i,0)\in\mathbb R^3
\end{eqnarray*}
denote their embeddings into the ambient space. The exact deformed bond joining the $A$-site at $\mathcal{F}(\bx)$ to its $i$th neighbouring $B$-site is
\begin{eqnarray*}
\widetilde{\ba}_i(\bx)=\mathcal{F}(\bx+\ba_i)-\mathcal{F}(\bx) \, .
\end{eqnarray*}
Neglecting the infinitesimal rotational contribution, we approximate the local deformation of the bond vector by the symmetric strain tensor, namely
\begin{eqnarray*}
\widetilde{\ba}_i(\bx)=\big(\bI_3+\widetilde{\bepsilon}(\bx)\big)\widetilde{\ba}_i+O\big(a_{\textrm{cc}}\|\boldsymbol\omega\|_\infty+a_{\textrm{cc}}^2\big) \, ,
\end{eqnarray*}
or equivalently,
\begin{eqnarray*}
\widetilde{\ba}_i(\bx)=\big((\bI_2+\bepsilon(\bx))\ba_i,\nabla h(\bx)\cdot\ba_i\big)+O\big(a_{\textrm{cc}}\|\boldsymbol\omega\|_\infty+a_{\textrm{cc}}^2\big) \, .
\end{eqnarray*}

The bond length can be expanded in terms of the symmetric strain tensor.
Indeed,
\begin{eqnarray*}
\left|\widetilde{\ba}_i(\bx)\right|^2=|\ba_i|^2+2\ba_i^T\bepsilon(\bx)\ba_i+\big(\nabla h(\bx)\cdot\ba_i\big)^2+O\big(a_{\textrm{cc}}^2\|\bepsilon\|_{\infty}^2\big)+O(a_{\textrm{cc}}^3).
\end{eqnarray*}
Hence the local hopping amplitudes may be expressed in terms of the deformed bond lengths, while the shift operators themselves depend on the full deformed bond vectors.

\begin{rem}
The deformation fields below are assumed to depend only on  $\bx\in\mathbb R^2$. This is the natural setting for a two-dimensional graphene sheet embedded in $\mathbb R^3$. Allowing $\bu$ and $h$ to depend additionally on an ambient variable $z$ would require a three-dimensional extension of the deformation field and of its gradient, but would not change the general structure of the microlocal construction. 
\end{rem}
The tight-binding Hamiltonian considered in this section is the operator \eqref{TBnon}, acting at the discrete level on $\ell^2\left(X_A^{\mathcal{F}}\right) \oplus \ell^2\left(X_B^{\mathcal{F}}\right)$, and represented, after reconstruction, as an operator on continuum fields. For an in-plane deformation, the nearest-neighbour hopping parameter is commonly modeled, see for instance \cite{naumis}, by
\begin{eqnarray*}
t_i^\pi(\bx)=t_0^\pi\exp\Big(-\beta^\pi\Big(\cfrac{|\widetilde{\ba}_i(\bx)|}{a_{\textrm{cc}}}-1\Big)\Big),\qquad\bx\in\mathbb R^2 \, ,
\end{eqnarray*}
where $t_0^\pi$ is the hopping parameter associated with $\pi$-orbital overlap in pristine graphene, $a_{\textrm{cc}}$ is the equilibrium carbon--carbon distance, and $\beta^\pi$ is the corresponding Gr\"uneisen parameter. In the present section, we neglect the contribution of $\sigma$-orbital overlaps and retain only the $\pi$-orbital contribution. To allow for an effective dependence on the out-of-plane coordinate, we use the model
\begin{eqnarray*}
t_i^\pi(\bX)=t_0^\pi\exp\Big(-\beta^\pi(Z)\Big(\cfrac{|\widetilde{\ba}_i(\bx)|}{a_{\textrm{cc}}}-1\Big)\Big) \, ,
\end{eqnarray*}
with $\beta^\pi(0)=\beta_{\textrm{cc}}^\pi$, where $\beta_{\textrm{cc}}^\pi$ denotes the standard Gr\"uneisen parameter for pristine graphene. The dependence of $\beta^\pi$ on the ambient vertical coordinate is introduced here as an additional phenomenological modeling assumption. Using the first-order approximation of the deformed bond gives
\begin{eqnarray*}
t_i^\pi(\bX)=t_0^\pi\exp\left[-\beta^\pi(Z)\left(
\cfrac{\left|(\bI_3+\widetilde{\bepsilon}(\bx))\widetilde{\ba}_i\right|}{a_{\textrm{cc}}}-1\right)\right]+ \text{higher-order terms}.
\end{eqnarray*}
We introduce the deformation amplitude
\begin{eqnarray*}
\widetilde{\varepsilon}=\|\widetilde{\bepsilon}\|_{\infty}=\sup_{\bx\in\mathbb R^2} \left|\widetilde{\bepsilon}(\bx)\right|.
\end{eqnarray*}
The following assumptions specify the weak and slowly varying deformation
regime considered below.

\begin{assumpt}\label{AA2}
In the framework defined above, we assume:
\begin{itemize}
	\item the displacement fields are smooth and compactly supported,
	\begin{eqnarray*}
	\bu\in C_0^\infty(\mathbb R^2;\mathbb R^2), \qquad h\in C_0^\infty(\mathbb R^2;\mathbb R);
	\end{eqnarray*}
\item the graphene lattice is subjected to a weak in-plane and out-of-plane deformation, in the sense that $\varepsilon=\|\bepsilon\|_{\infty}\ll 1$ and $\|\nabla h\|_{\infty}=O(\varepsilon^{1/2})$, so that $\widetilde{\varepsilon}=O(\varepsilon^{1/2})$, and consequently $\widetilde{\varepsilon}^2=O(\varepsilon)$;
	\item the deformation varies slowly on the lattice scale. More precisely, we assume $a_{\textrm{cc}}\|\nabla\widetilde{\bepsilon}\|_{\infty}=O(\widetilde{\varepsilon}^{\,2})$.
\end{itemize}
\end{assumpt}

\subsection{Approximation of the tight-binding operator}\label{sec:prop-non}

The tight-binding operator $H_{\textrm{TB}}$ defined in \eqref{TBnon} is constructed from position-dependent shift operators associated with the locally deformed nearest-neighbour vectors. In the present ambient-space formulation, the relevant bond vectors are
\begin{eqnarray*}
\widetilde{\ba}_i(\bx)=\left(\bI_3+\widetilde{\bepsilon}(\bx)\right)\widetilde{\ba}_i,\qquad i=1,2,3 \, ,
\end{eqnarray*}
where the infinitesimal rotational contribution has been neglected, as explained above. The corresponding shift maps are written as
\begin{eqnarray*}
\Phi_i^{\pm}(\bX)=\bX\pm\widetilde{\ba}_i(\bx) \, .
\end{eqnarray*}
In $d$ spatial dimensions, the tight-binding operator may be represented as a Fourier integral operator with kernel
\begin{eqnarray*}
K(\bX,\bY)&=&\cfrac{1}{(2\pi)^3}\sum_{i=1}^3t_i^\pi(\bX)\Big(\int_{\mathbb R^3}\exp\left({\tt i}(\bY-\Phi_i^{+}(\bX))\cdot\bzeta\right)d\bzeta\,\sigma_+\\
&&+\int_{\mathbb R^3}\exp\left({\tt i}(\bY-\Phi_i^{-}(\bX))\cdot\bzeta\right) d\bzeta\,\sigma_-\Big) \, .
\end{eqnarray*}
Here, the phase functions encode the position-dependent bond maps. When the bond vectors are independent of position, the operator reduces to a translation-invariant pseudodifferential operator. For local deformations, however, the position dependence of $\widetilde{\ba}_i(\bx)$ makes $H_{\textrm{TB}}$ naturally a Fourier integral operator. As proposed in \cite{bal,bal2,jphysA2026,Garrigue2026,LiWeinstein2026PseudoMagnetism}, we approximate this operator by a classical pseudodifferential operator. To this end, we write
\begin{eqnarray*}
\widetilde{\ba}_i(\bx)=\widetilde{\ba}_i+\widetilde{\bepsilon}(\bx)\widetilde{\ba}_i \, .
\end{eqnarray*}
Hence,
\begin{eqnarray*}
e^{{\tt i}\widetilde{\ba}_i(\bx)\cdot\bzeta}=e^{{\tt i}\widetilde{\ba}_i\cdot\bzeta}e^{{\tt i}\widetilde{\bepsilon}(\bx)\widetilde{\ba}_i\cdot\bzeta} \, .
\end{eqnarray*}
For an arbitrary integer $N\geq0$, we approximate the second factor by its truncated Taylor expansion
\begin{eqnarray*}
e^{{\tt i}\widetilde{\bepsilon}(\bx)\widetilde{\ba}_i(\bx)\cdot\bzeta}=\sum_{k=0}^{N}\cfrac{1}{k!}\left({\tt i}\,\widetilde{\bepsilon}(\bx)\widetilde{\ba}_i\cdot\bzeta\right)^k+R_{N+1}(\bx,\bzeta) \, .
\end{eqnarray*}
For real covariables, the Taylor remainder satisfies
\begin{eqnarray*}
|R_{N+1}(\bx,\bzeta)|\leq\cfrac{(a_{\textrm{cc}}\widetilde{\varepsilon}|\bzeta|)^{N+1}}{(N+1)!} \, .
\end{eqnarray*}

Accordingly, for smooth hopping amplitudes $t_i^\pi$, we introduce an approximate tight-binding operator $H_{\textrm{TB}}^{(\textrm{a})}$ with symbol
\begin{align*}
\sigma\big[H_{\textrm{TB}}^{(\textrm{a})}\big](\bX,\bzeta)=\sum_{i=1}^3t_i^\pi(\bX)\Big(&e^{{\tt i}\widetilde{\ba}_i\cdot\bzeta}\sum_{k=0}^{N}\cfrac{1}{k!}\left({\tt i}\,\widetilde{\bepsilon}(\bx)\widetilde{\ba}_i\cdot\bzeta\right)^k\,\sigma_+ \\
+ & e^{-{\tt i}\widetilde{\ba}_i\cdot\bzeta}\sum_{k=0}^{N}\cfrac{1}{k!}\left(-{\tt i}\,\widetilde{\bepsilon}(\bx)\widetilde{\ba}_i\cdot\bzeta\right)^k\,\sigma_-\Big).
\end{align*}
This approximation is understood microlocally in a phase-space region where
\begin{eqnarray*}
\left|\widetilde{\bepsilon}(\bx)\widetilde{\ba}_i\cdot\bzeta\right|\ll 1,\qquad i=1,2,3 \, .
\end{eqnarray*}
The pseudodifferential representation is understood after introducing a smooth momentum cutoff supported in the microlocal neighborhood under consideration. For simplicity, this cutoff is omitted in the subsequent expressions. In particular, the approximation is intended to be used in a neighborhood of the relevant Dirac point(s), rather than uniformly for arbitrary $\bzeta$.  Under Assumptions \ref{AA2}, and in a momentum region where $|\bzeta|=O(a_{\textrm{cc}}^{-1})$, the Taylor remainder satisfies
\begin{eqnarray*}
R_{N+1}(\bx,\bzeta)=O(\varepsilon^{(N+1)/2}) \, .
\end{eqnarray*}
In particular, retaining $N\geq 2$ ensures that the remainder is of higher order than the retained $O(\varepsilon)$ deformation contributions. By abuse of notation, and keeping in mind that the position-dependent exponentials below are understood through the preceding truncated expansion, we shall simply write
\begin{equation}
\label{tmp_theo2}
\sigma\big[H_{\textrm{TB}}^{(\textrm{a})}\big](\bX,\bzeta)=\sum_{i=1}^3t_i^\pi(\bX)\left(e^{{\tt i}\widetilde{\ba}_i(\bx)\cdot\bzeta}\sigma_++e^{-{\tt i}\widetilde{\ba}_i(\bx)\cdot\bzeta}\sigma_-\right) \, ,
\end{equation}
and corresponding operator
\begin{equation}
\label{TBapprox1}
H_{\textrm{TB}}^{(\textrm{a})}=\operatorname{Op}\Big(\sum_{i=1}^3t_i^\pi(\bX)\left(e^{{\tt i}\widetilde{\ba}_i(\bx)\cdot\bzeta}\sigma_++e^{-{\tt i}\widetilde{\ba}_i(\bx)\cdot\bzeta}\sigma_-\right)\Big)\, .
\end{equation}
The compact expressions \eqref{tmp_theo2}--\eqref{TBapprox1} will be used below to determine the approximate dispersion relation and the corresponding Dirac point(s). In practice, both the symbol and the location of the Dirac points are evaluated consistently at the chosen order in the deformation.   We refer to \cite{treves1,treves2,hor1,hor2,nir,gerard} for additional details on FIO and PDO.
\\
\\
In the following proposition, we justify the general strategy used to derive low-energy limits from quantum lattice operators modeling locally deformed two-dimensional materials, such as graphene, silicene, and bilayer graphene, and constructed from position-dependent shift operators. We also provide a formal estimate of the error between the low-energy model associated with the original Fourier integral operator and the one obtained from its pseudodifferential approximation. We denote by $H$ an order-$0$ Fourier integral operator acting on
\begin{eqnarray*}
L^2(\mathbb R^d;\mathbb C^p), \qquad p\in2\mathbb N\, ,
\end{eqnarray*}
where, for instance, $p=2$ for monolayer graphene and $p=4$ for bilayer graphene or silicene. We denote by $\Phi[H](\bx,\bxi)\in\mathbb C^{p\times p}$, the matrix-valued oscillatory amplitude associated with the local momentum dependence of $H$. In the case of the tight-binding operators considered above, $\Phi[H]$ contains the position-dependent exponential factors generated by the local shift maps. Although $\Phi[H]$ does not in general belong to a classical pseudodifferential symbol class, it is the quantity whose zeros and local momentum expansion determine the low-energy structure. We denote by $\|\cdot\|_\infty$ the sup-norm with respect to $\bx$. \\
\\
In the ambient-space formulation considered above, the material momentum associated with $\boldsymbol{\zeta}\in\mathbb{R}^3$ is given by
\begin{eqnarray*}
\boldsymbol{\xi}= D\mathcal{F}(\mathbf{x})^T\boldsymbol{\zeta}= (I_2+\nabla\mathbf{u}(\mathbf{x}))^T
\begin{pmatrix}\zeta_X\\ \zeta_Y\end{pmatrix}
  +\nabla h(\mathbf{x})\zeta_Z\, .
\end{eqnarray*}
Accordingly, within the local rotation-free bond approximation, we have
\begin{eqnarray*}
\widetilde{\mathbf{a}}_i(\mathbf{x})\cdot\boldsymbol{\zeta} \simeq \mathbf{a}_i\cdot\boldsymbol{\xi}\, .
\end{eqnarray*}
In this setting, isolation and nondegeneracy of the Dirac points are understood with respect to the material momentum, or equivalently on a two-dimensional transversal in ambient momentum space.

\begin{prop}
Assume that $\Phi[H]$ has an isolated, uniformly nondegenerate zero-energy Dirac point $\bK(\bx)$ and admits a local, uniform $C^2$ pseudodifferential approximation preserving the algebraic structure of the Dirac crossing. Then, for any $\epsilon>0$, by choosing a sufficiently high approximation order and restricting the momentum to a sufficiently small neighborhood of $\bK(\bx)$, the corresponding low-energy differential operator  $H_{\textrm{Limit}}^{\textrm{(a)}}$ satisfies
\begin{eqnarray*}
\left\|\Phi\big[H_{\textrm{Limit}}\big](\cdot,\bq)-\sigma\big[H_{\textrm{Limit}}^{\textrm{(a)}}\big] (\cdot,\bq)\right\|_\infty\leq\epsilon \, ,
\end{eqnarray*}
for $|\bq|$ sufficiently small, where $\bq$ denotes the momentum measured relative to the corresponding Dirac point.
\end{prop}

\noindent{\bf Proof.}
The construction of the low-energy limit is decomposed into several steps.

\medskip

\noindent{\it Step 1.}
We first approximate the matrix-valued oscillatory amplitude $\Phi[H]$ associated with the FIO $H$ by the symbol of a pseudodifferential operator $H^{\textrm{(a)}}$. For an arbitrary approximation order $N$, we write
\begin{equation}
\label{step1}
\sigma\big[H^{\textrm{(a)}}\big](\bx,\bxi)=\Phi[H](\bx,\bxi)+R_1(\bx,\bxi) \, ,
\end{equation}
where $R_1\in C^\infty\big(\mathbb R^d_{\bx} \times\mathbb R^d_{\bxi};\mathbb C^{p\times p}\big)$ denotes the remainder associated with the pseudodifferential approximation. In the tight-binding setting considered above, $R_1$ is generated by the truncation of the position-dependent exponential factors associated with the local bond vectors.

\medskip

\noindent{\it Step 2.}
The local dispersion relation associated with $H^{\textrm{(a)}}$ is determined by the eigenvalues $E_j^{\textrm{(a)}}(\bx,\bxi), \qquad j=1,\ldots,p$, of the matrix $\sigma\big[H^{\textrm{(a)}}\big] (\bx,\bxi)$, i.e.
\begin{eqnarray*}
\det\Big(\sigma\big[H^{\textrm{(a)}}\big](\bx,\bxi)-EI\Big)=0 \, .
\end{eqnarray*}
We denote by $\bK^{\textrm{(a)}}(\bx)$ the approximate Dirac point obtained from the corresponding
band-crossing condition. A sufficiently accurate approximation of $\Phi[H]$ produces a nearby approximate Dirac point and
\begin{equation}
\label{eq:Kerror}
\left|\bK(\bx)-\bK^{\textrm{(a)}}(\bx)\right| \leq C\left\|R_1\right\|_{\infty} \, ,
\end{equation}
locally in phase space, for some constant $C>0$ independent of the approximation order. When the Dirac points are not unique, their representatives are selected consistently.

\medskip

\noindent{\it Step 3.}
We introduce the momentum relative to the approximate Dirac point,
\begin{eqnarray*}
\bxi=\bK^{\textrm{(a)}}(\bx)+\bq \, .
\end{eqnarray*}
For $|\bq|$ sufficiently small, a Taylor expansion of the approximate symbol gives
\begin{eqnarray*}
\sigma\big[H^{\textrm{(a)}}\big] \big(\bx,\bK^{\textrm{(a)}}(\bx)+\bq\big)
&=&\sigma\big[H^{\textrm{(a)}}\big] \big(\bx,\bK^{\textrm{(a)}}(\bx)\big)
\\
&&+\nabla_{\bxi}\sigma\big[H^{\textrm{(a)}}\big] \big(\bx,\bK^{\textrm{(a)}}(\bx)\big)\bq
+R_3(\bx,\bq),
\end{eqnarray*}
where
\begin{eqnarray*}
\|R_3(\cdot,\bq)\|_\infty=O(|\bq|^2) \, .
\end{eqnarray*}
At an exact zero-energy Dirac crossing for which the full matrix symbol vanishes, the zeroth-order term is zero. More generally, we write
\begin{eqnarray*}
\sigma\big[H^{\textrm{(a)}}\big] \big(\bx,\bK^{\textrm{(a)}}(\bx)\big) =R_2(\bx) \, ,
\end{eqnarray*}
where $R_2(\bx)\in\mathbb C^{p\times p}$. The symbol of the approximate low-energy operator is therefore defined by
\begin{eqnarray*}
\sigma\big[H_{\textrm{Limit}}^{\textrm{(a)}}\big](\bx,\bq) &=&R_2(\bx) +\nabla_{\bxi}\sigma\big[H^{\textrm{(a)}}\big] \big(\bx,\bK^{\textrm{(a)}}(\bx)\big)\bq \, .
\end{eqnarray*}
Using \eqref{step1}, we obtain
\begin{eqnarray*}
\left.
\begin{array}{lcl}
\sigma\big[H_{\textrm{Limit}}^{\textrm{(a)}}\big](\bx,\bq)&=&R_2(\bx)+\nabla_{\bxi}\Phi[H]\big(\bx,\bK^{\textrm{(a)}}(\bx)\big)\bq
\\
&&+\nabla_{\bxi}R_1\big(\bx,\bK^{\textrm{(a)}}(\bx)\big)\bq \, .
\end{array}
\right.
\end{eqnarray*}
On the other hand, the exact low-energy amplitude obtained by expanding $\Phi[H]$ about the exact Dirac point is
\begin{eqnarray*}
\Phi\big[H_{\textrm{Limit}}\big](\bx,\bq)&=&\nabla_{\bxi}\Phi[H]\big(\bx,\bK(\bx)\big)\bq+R_4(\bx,\bq) \, ,
\end{eqnarray*}
with $\|R_4(\cdot,\bq)\|_\infty=O(|\bq|^2)$. By Taylor expansion with respect to the Dirac-point location, in integral form, we obtain
\begin{eqnarray*}
\left.
\begin{array}{lcl}
\nabla_{\bxi}\Phi[H]\big(\bx,\bK(\bx)\big)\bq&=&\nabla_{\bxi}\Phi[H]\big(\bx,\bK^{\textrm{(a)}}(\bx)\big)\bq
\\
&&+\big(\bK(\bx)-\bK^{\textrm{(a)}}(\bx)\big)^TM^{\textrm{(a)}}(\bx)\bq \, ,
\end{array}
\right.
\end{eqnarray*}
where
\begin{eqnarray*}
M^{\textrm{(a)}}(\bx)=\int_0^1\nabla_{\bxi}^2\Phi[H]\Big(\bx,\bK^{\textrm{(a)}}(\bx)+s\big(\bK(\bx)-\bK^{\textrm{(a)}}(\bx)\big)\Big)ds \, .
\end{eqnarray*}
Consequently,
\begin{eqnarray*}
\left.
\begin{array}{lcl}
\Phi\big[H_{\textrm{Limit}}\big](\bx,\bq)-\sigma\big[H_{\textrm{Limit}}^{\textrm{(a)}}\big](\bx,\bq)&=&-\nabla_{\bxi}R_1\big(\bx,\bK^{\textrm{(a)}}(\bx)\big)\bq
\\
&&-R_2(\bx)+R_4(\bx,\bq)
\\
&&+\big(\bK(\bx)-\bK^{\textrm{(a)}}(\bx)\big)^T M^{\textrm{(a)}}(\bx)\bq \, .
\end{array}
\right.
\end{eqnarray*}
Using \eqref{eq:Kerror}, this yields
\begin{eqnarray*}
\left.
\begin{array}{lcl}
\left\|\Phi\big[H_{\textrm{Limit}}\big](\cdot,\bq)-\sigma\big[H_{\textrm{Limit}}^{\textrm{(a)}}\big](\cdot,\bq)\right\|_\infty&\leq&\left\|\nabla_{\bxi}R_1 \big(\cdot,\bK^{\textrm{(a)}}(\cdot)\big) \right\|_\infty|\bq|+\|R_2\|_\infty
\\
&&+C\|R_1\|_\infty \left\|\nabla_{\bxi}^2\Phi[H]\right\|_\infty|\bq| +O(|\bq|^2) \, .
\end{array}
\right.
\end{eqnarray*}
Here, the norms involving the momentum variable are taken uniformly over the microlocal neighborhood under consideration. Moreover, since $\Phi[H](\bx,\bK(\bx))=0$, we have
\begin{eqnarray*}
\|R_2\|_\infty &\leq&\|R_1\|_\infty +\|\nabla_{\bxi}\Phi[H]\|_\infty \|\bK^{\textrm{(a)}}-\bK\|_\infty
\\
&\leq&C'\|R_1\|_\infty \, .
\end{eqnarray*}
Thus, as the order of the pseudodifferential approximation is increased, $R_1$, $\nabla_{\bxi}R_1$ and $R_2$ can be made arbitrarily small in the microlocal region under consideration. Taking subsequently $|\bq|$ sufficiently small gives, for any $\epsilon>0$,
\begin{eqnarray*}
\left\|\Phi\big[H_{\textrm{Limit}}\big](\cdot,\bq) -\sigma\big[H_{\textrm{Limit}}^{\textrm{(a)}}\big] (\cdot,\bq)\right\|_\infty \leq\epsilon \, .
\end{eqnarray*}

\medskip

\noindent{\it Step 4.}
The linearized symbol $\sigma\big[H_{\textrm{Limit}}^{\textrm{(a)}}\big] (\bx,\cdot)$ is affine in the momentum variable $\bq$. Its left quantization, with
\begin{eqnarray*}
q_j\longmapsto -{\tt i}\partial_{x_j}-K_j^{\textrm{(a)}}(\bx),
\end{eqnarray*}
therefore yields a first-order Dirac-like differential operator $H_{\textrm{Limit}}^{\textrm{(a)}}$. This concludes the proof. $\Box$

\medskip

In summary, the proposed strategy consists in first approximating the Fourier integral tight-binding operator $H_{\textrm{TB}}$ by a pseudodifferential operator $H_{\textrm{TB}}^{(\textrm{a})}$, then determining the corresponding local dispersion relation and Dirac point(s), and finally linearizing the matrix-valued symbol around these points to obtain the low-energy Dirac-like operator. 

\subsection{Derivation of low energy limit model without $\sigma$-orbital contribution}\label{sec:pi}
The key element in the derivation of the low-energy limit of the tight-binding model is the construction of the symbol of a pseudodifferential operator approximating the position-dependent shift operator $\tau_{\widetilde{\ba}_i(\bx)}$. As shown in \cite{jphysA2026} for in-plane deformations, such a shift operator may be approximated microlocally by a pseudodifferential operator. We summarize and extend this construction below. Hereafter, recall that $\bX$ (resp. $\bx$) denotes the Cartesian variable in $\mathbb R^3$ (resp. the material coordinate in $\mathbb R^2$). We also denote by
\begin{eqnarray*}
\bzeta\in T_{\bX}^*\mathbb R^3\qquad\left(\textrm{resp. }\bxi\in T_{\bx}^*\mathbb R^2 \right)
\end{eqnarray*}
the covariable associated with $\bX$ (resp. $\bx$). The use of ambient Cartesian coordinates allows the deformed bond vectors $\widetilde{\ba}_i(\bx)$ to be treated directly as vectors in $\mathbb R^3$. The corresponding microlocal construction therefore first produces an ambient representation of the symbol in the variables $(\bX,\bzeta)$. However, the electronic degrees of freedom remain confined to the deformed two-dimensional surface
\begin{eqnarray*}
\Gamma = \mathcal{F}(\mathbb R^2) \subset \mathbb R^3.
\end{eqnarray*}

Consequently, the physically relevant low-energy operator is obtained from the ambient formulation by retaining the tangential momentum dependence. The relation between the ambient and material formulations will be discussed in Subsection \ref{subsec:3Dto2D}.  Thus, the ambient three-dimensional formulation is used as a convenient representation of the geometry and of the deformed bond vectors, while the resulting low-energy electronic dynamics remains intrinsically two-dimensional.

\subsubsection{Dirac points}\label{subsec:DP}
As usual, we search for the zeros of the dispersion relation, referred in the literature as the Dirac points.  In the following, we denote by $\bK_0=4\pi/(3\sqrt{3}a_{\textrm{cc}})(0,1)$ a standard Dirac point for graphene and by $\widetilde{\bK}_0=(\bK_0,0)$, and corresponding to the $\nu=+1$ valley (see Subsection \ref{FDD}). The searched ambiant representative are denoted by $\widetilde{\bK}_D \in \R^3$, see \cite{jphysA2026}. In order to determine the low energy, the starting point consists in approximating $t^{\pi}_i$. We get the following (standard) result.
\begin{lemma}\label{lemma4}
 Under Assumptions \ref{AA2} and within the local rotation-free bond approximation, the hopping parameters can be rewritten as follows. 
\begin{eqnarray*}
  t^{\pi}_i(\boldsymbol{X})&=&t^{\pi}_0\Big(1-\cfrac{\beta^{\pi}(Z)}{a_{\textrm{cc}}^2}\Big(\boldsymbol{a}_i\cdot(\boldsymbol{\varepsilon}(\bx) \boldsymbol{a}_i)+ \cfrac{1}{2}|\nabla h(\bx)\cdot\ba_i|^2 \Big)\Big) +O(\varepsilon^2) \, .
          \end{eqnarray*}%
\end{lemma}
\noindent{\bf Proof.}
The proof is based on Taylor's expansions starting from
\begin{eqnarray*}
  \left.
  \begin{array}{lcl}
  \widetilde{\ba}_i(\bx) & = & (\bI_3 + \widetilde{\bepsilon}(\bx))\widetilde{\ba}_i \\
  & = & \big((\bI_2 + \bepsilon(\bx))\ba_i,\nabla h(\bx)\cdot \ba_i\big) \, .
\end{array}
\right.
  \end{eqnarray*}
For perturbative deformations, we also get
\begin{eqnarray*}
  \left.
  \begin{array}{lcl}
    t^{\pi}_{i}(\bX)& = & t^{\pi}_0\Big(1-\beta^{\pi}(Z) \big(|(\bI_3 + \widetilde{\bepsilon}(\bx))\widetilde{\ba}_i|a^{-1}_{\textrm{cc}}-1\big) + O(\varepsilon^2)\Big) \, .
  		\end{array}
		\right.
\end{eqnarray*}
Next using that $|\ba_i|=a_{\textrm{cc}}$, we get
\begin{eqnarray*}
  \left.
  \begin{array}{lcl}
    |(\bI_3 + \widetilde{\bepsilon}(\bx))\widetilde{\ba}_i|a^{-1}_{\textrm{cc}}-1 & = &  a^{-2}_{\textrm{cc}} \Big(\ba_i \cdot(\bepsilon(\bx)\ba_i) + \cfrac{1}{2}|\nabla h(\bx)\cdot \ba_i|^2 + O(\varepsilon^2)\Big) \, .
  		\end{array}
		\right.
\end{eqnarray*}
As a consequence, we get the following expression
\begin{eqnarray*}
  \left.
  \begin{array}{lcl}
    t^{\pi}_{i}(\bX)& = & t^{\pi}_0\Big(1-\cfrac{\beta^{\pi}(Z)}{a^2_{\textrm{cc}}}\Big(\ba_i \cdot(\bepsilon(\bx)\ba_i)  + \cfrac{1}{2}|\nabla h(\bx)\cdot \ba_i|^2\Big)\Big)  +  O(\varepsilon^2)\, .
  		\end{array}
		\right.
\end{eqnarray*}
This concludes the proof. $\Box$
\\
\\
Based on the discussion presented in Subsection \ref{sec:prop-non}, in the following, we denote by abuse of notation
  \begin{eqnarray}\label{TBapprox}%
       H^{\textrm{(a)}}_{\textrm{TB}} = \textrm{Op}\Big(\sum_{i=1}^3t^{\pi}_i(\boldsymbol{X})(e^{{\tt i}\widetilde{\boldsymbol{a}}_i(\boldsymbol{x})\cdot\boldsymbol{\zeta}}\sigma_{+}+e^{-{\tt i}\widetilde{\boldsymbol{a}}_i(\boldsymbol{x})\cdot\boldsymbol{\zeta}}\sigma_{-})\Big) \, .
  \end{eqnarray}%
The symbol of the approximate tight-binding operator \eqref{TBapprox} reads as follows
      \begin{eqnarray}\label{tmp_theo}
        \sigma[H^{\textrm{(a)}}_{\textrm{TB}}](\boldsymbol{X},\bzeta)=\sum_{i=1}^3t^{\pi}_i(\boldsymbol{X})(e^{{\tt i}\widetilde{\boldsymbol{a}}_i(\bx)\cdot\boldsymbol{\zeta}}\sigma_{+}+e^{-{\tt i}\widetilde{\boldsymbol{a}}_i(\bx)\cdot\boldsymbol{\zeta}}\sigma_{-}) \, .
      \end{eqnarray}%
      We denote by $\widetilde{\boldsymbol{K}}_{\textrm{D}}(\bX)$ an ambiant representative of a local Dirac point such that $g(\boldsymbol{X},\widetilde{\bK}_{\textrm{D}}(\bX))=O(\varepsilon^2)$. From the dispersion relation, we next determine the Dirac point(s).
\begin{prop} The approximate dispersion relation for the microlocally equivalent tight-binding obtained from \eqref{TBnon}
\begin{eqnarray*}
E^{\textrm{(a)}}_{\pm}\,:\,(\bX,\boldsymbol{\zeta}) \in X_{G'}\times D_{G'}\mapsto \pm\big|\det{\sigma[H^{\textrm{(a)}}_{\textrm{TB}}](\bX,\zeta)}\big|^{1/2} \in \R 
\end{eqnarray*}
is such that
 \begin{equation} \label{53}
   \left.
   \begin{array}{lcl}
  E^{\textrm{(a)}}_{\pm}(\bX,\boldsymbol{\zeta})  & = & \pm\bigg|\sum_{i=1}^3t^{\pi}_i(\bX)e^{{\tt i}\boldsymbol{\zeta}\cdot(\boldsymbol{I}_3+\widetilde{\bepsilon}(\bx))\widetilde{\ba}_i}\bigg| \, .
   \end{array}
   \right.
 \end{equation}%
Under Assumptions \ref{AA2}, an ambient representative of the corresponding Dirac point, up to the retained order in the deformation, is given by
  \begin{eqnarray*}
    \widetilde{\boldsymbol{K}}_{\textrm{D}}(\bX)&=&(\boldsymbol{I}_3+\widetilde{\boldsymbol{\varepsilon}}(\bx))^{-1}\widetilde{\bK}_0+\widetilde{\bA}(\bX) \, ,
  \end{eqnarray*}
  where
\begin{eqnarray*}
\widetilde{\bA}(\bX)&=&\cfrac{\beta^{\pi}(Z)}{a_{\textrm{cc}}}\Big(-\varepsilon_{xy}(\bx)-\cfrac{1}{2}\partial_xh(\bx)\partial_yh(\bx),
\\
&&\qquad \cfrac{1}{2}(\varepsilon_{yy}(\bx)-\varepsilon_{xx}(\bx))+\cfrac{1}{4}\big(\partial_yh(\bx)^2-\partial_xh(\bx)^2\big),0\Big)
\\
&&+\cfrac{4\pi}{3\sqrt{3}a_{\textrm{cc}}}\Big(\partial_xh(\bx)\partial_yh(\bx),\partial_yh(\bx)^2,0\Big) \, .
\end{eqnarray*}
and
\begin{eqnarray*}
  \left.
  \begin{array}{lcl}
    (\boldsymbol{I}_3+\widetilde{\boldsymbol{\varepsilon}}(\bx))^{-1}\widetilde{\bK}_0 & = & \cfrac{4\pi}{3\sqrt{3}a_{\textrm{cc}}}\big(-\varepsilon_{xy}(\bx),1-\varepsilon_{yy}(\bx),-\partial_yh(\bx)\big) + O(a^{-1}_{\textrm{cc}}\varepsilon^{3/2}) \, .
  \end{array}
  \right.
    \end{eqnarray*}
In particular, the above representative satisfies
\begin{eqnarray*}
\sigma[H^{\textrm{(a)}}_{\textrm{TB}}](\bX,\widetilde{\bK}_{\textrm{D}}(\bX))=O(\varepsilon^2) \, .
\end{eqnarray*}
\end{prop}
\noindent{\bf Proof}. By definition the (approximate) dispersion relation reads
\begin{eqnarray*}
  E^{\textrm{(a)}}_{\pm}(\boldsymbol{X},\boldsymbol{\zeta}) = \pm\big|\det{\sigma[H^{\textrm{(a)}}_{\textrm{TB}}]} (\bX,\boldsymbol{\zeta})\big|^{1/2} \, .
\end{eqnarray*}
Next, $\sigma[H^{\textrm{(a)}}_{\textrm{TB}}]$ can be rewritten as follows
\begin{eqnarray*}
  \left.
  \begin{array}{lcl}
    \sigma[{H}^{\textrm{(a)}}_{\textrm{TB}}](\boldsymbol{X},\boldsymbol{\zeta})
    &=&g_x(\boldsymbol{X},\boldsymbol{\zeta})\sigma_x
    +g_y(\boldsymbol{X},\boldsymbol{\zeta})\sigma_y \\
    &=&\Big(\begin{array}{cc}
    0 & g_x(\boldsymbol{X},\boldsymbol{\zeta})
    -{\tt i}g_y(\boldsymbol{X},\boldsymbol{\zeta})\\
    g_x(\boldsymbol{X},\boldsymbol{\zeta})
    +{\tt i}g_y(\boldsymbol{X},\boldsymbol{\zeta}) & 0
    \end{array}\Big) \, .
  \end{array}
  \right.
\end{eqnarray*}
The eigenvalues of $\sigma[{H}^{\textrm{(a)}}_{\textrm{TB}}]$ are such that
\begin{eqnarray*}
  \lambda_{\pm}(\boldsymbol{X},\boldsymbol{\zeta})=\pm\sqrt{g_x^2(\boldsymbol{X},\boldsymbol{\zeta})+g_y^2(\boldsymbol{X},\boldsymbol{\zeta})} \, .
\end{eqnarray*}
Hence $\lambda_{\pm}(\boldsymbol{X},\widetilde{\bK}_{\textrm{D}}(\boldsymbol{X}))=O(\varepsilon^2)$ iff $g_x(\boldsymbol{X},\widetilde{\bK}_{\textrm{D}}(\boldsymbol{X}))=O(\varepsilon^2)$ and $g_y(\boldsymbol{X},\widetilde{\bK}_{\textrm{D}}(\boldsymbol{X}))=O(\varepsilon^2)$, which is equivalent to searching for $\widetilde{\bK}_{\textrm{D}}(\boldsymbol{X})$ such that
\begin{eqnarray*}
\sum_{i=1}^3t^{\pi}_i(\boldsymbol{X})e^{{\tt i}\widetilde{\boldsymbol{a}}_i(\boldsymbol{x})\cdot\widetilde{\boldsymbol{K}}_{\textrm{D}}(\boldsymbol{X})}=O(\varepsilon^2) \, .
\end{eqnarray*}
As before, we search for $\widetilde{\bK}_{\textrm{D}}(\bX)$ in the form
\begin{eqnarray*}
\widetilde{\bK}_{\textrm{D}}(\bX)=(\bI_3+\widetilde{\bepsilon}(\bx))^{-1}\widetilde{\bK}_0+\widetilde{\bA}(\bX) \, .
\end{eqnarray*}
We construct explicitly $\widetilde{\bA}(\bX)\in\R^3$ in the following. At first order in strain, we get
\begin{equation}\label{star}
  \left.
  \begin{array}{lcl}
    \displaystyle\sum_{i=1}^3t^{\pi}_i(\boldsymbol{X}) e^{{\tt i}\widetilde{\boldsymbol{K}}_{\textrm{D}}(\bX)    \cdot\widetilde{\boldsymbol{a}}_i(\bx)}&=&t^{\pi}_0\displaystyle\sum_{i=1}^3\Big(1-\cfrac{\beta^{\pi}(Z)}{a_{\textrm{cc}}^2}\boldsymbol{a}_i\cdot\big(\bepsilon(\bx)\boldsymbol{a}_i\big)-\cfrac{\beta^{\pi}(Z)}{2a_{\textrm{cc}}^2}|\nabla h(\bx)\cdot\ba_i|^2\Big)\\
    &&\times e^{{\tt i}\widetilde{\boldsymbol{K}}_{\textrm{D}}(\bX)\cdot\widetilde{\boldsymbol{a}}_i(\bx)}+O(\varepsilon^2) \, .
  \end{array}
  \right.
\end{equation}%
We notice that
\begin{eqnarray*}
(\bI_3+\widetilde{\bepsilon}(\bx))^{-1}\widetilde{\bK}_0=\Big((\bI_2+\bepsilon(\bx))^{-1}\bK_0,-\nabla h(\bx)\cdot (\bI_2+\bepsilon(\bx))^{-1}\bK_0\Big) \, .
\end{eqnarray*}
Hence, using the symmetry of $\bI_2+\bepsilon(\bx)$ and searching for $\widetilde{\bA}(\bX)$ with zero third Cartesian component and $|\widetilde{\bA}(\bX)|=O(\varepsilon/a_{\textrm{cc}})$,
we get
\begin{eqnarray*}
\widetilde{\bK}_{\textrm{D}}(\bX)\cdot\widetilde{\ba}_i(\bx)&=&\ba_i\cdot\bK_0+\widetilde{\ba}_i\cdot\widetilde{\bA}(\bX)\\
&&-\big(\nabla h(\bx)\cdot (\bI_2+\bepsilon(\bx))^{-1}\bK_0\big)\big(\nabla h(\bx)\cdot\ba_i\big)
+O(\varepsilon^2)\\
&=&\ba_i\cdot\bK_0+\widetilde{\ba}_i\cdot\widetilde{\bA}(\bX)\\
&&-\big(\nabla h(\bx)\cdot\bK_0\big)\big(\nabla h(\bx)\cdot\ba_i\big)+O(\varepsilon^2) \, .
\end{eqnarray*}
We introduce the hopping-induced contribution to the effective gauge potential,
\begin{eqnarray*}
\widetilde{\bA}_{\textrm{hop}}(\bX)=\widetilde{\bA}(\bX)-\Big((\nabla h(\bx)\cdot\bK_0)\nabla h(\bx),0\Big) \, ,
\end{eqnarray*}
which isolates the contribution arising from the deformation-induced modification of the hopping coefficients from the geometric correction associated with the chosen ambient representation. We then get
\begin{eqnarray*}
\widetilde{\bK}_{\textrm{D}}(\bX)\cdot\widetilde{\ba}_i(\bx)=\ba_i\cdot\bK_0+\widetilde{\ba}_i\cdot\widetilde{\bA}_{\textrm{hop}}(\bX)+O(\varepsilon^2) \, .
\end{eqnarray*}

Hence, imposing the Dirac-point condition, \eqref{star} becomes
\begin{equation*}
t^{\pi}_0\sum_{i=1}^3\Big(1-\cfrac{\beta^{\pi}(Z)}{a_{\textrm{cc}}^2}\boldsymbol{a}_i\cdot\big(\bepsilon(\bx)\boldsymbol{a}_i\big)-\cfrac{\beta^{\pi}(Z)}{2a_{\textrm{cc}}^2}|\nabla h(\bx)\cdot\ba_i|^2\Big)e^{{\tt i}\boldsymbol{K}_0\cdot\boldsymbol{a}_i}(1+{\tt i}\widetilde{\boldsymbol{A}}_{\textrm{hop}}(\bX)\cdot\widetilde{\boldsymbol{a}}_i)=O(\varepsilon^2) \, .
\end{equation*}
Considering the first order in strain, as
$\sum_{i=1}^3e^{{\tt i}\bK_0\cdot\ba_i}=0$, we get
\begin{equation}\label{DiracPoint}
t^{\pi}_0\sum_{i=1}^3\Big(-\cfrac{\beta^{\pi}(Z)}{a_{\textrm{cc}}^2}\boldsymbol{a}_i\cdot\bepsilon(\bx)\boldsymbol{a}_i-\cfrac{\beta^{\pi}(Z)}{2a_{\textrm{cc}}^2}|\nabla h(\bx)\cdot\ba_i|^2+{\tt i}\widetilde{\boldsymbol{A}}_{\textrm{hop}}(\bX)\cdot\widetilde{\boldsymbol{a}}_i\Big)e^{{\tt i}\boldsymbol{K}_0\cdot\boldsymbol{a}_i}=O(\varepsilon^2) \, .
\end{equation}
In particular, based on the explicit expression of $\ba_i$, we get for $\bx\in\R^2$
\begin{eqnarray*}
  \left.
  \begin{array}{lcl}
    |\nabla h(\bx)\cdot\ba_1|^2e^{{\tt i}\ba_1\cdot\bK_0}    &=&a^2_{\textrm{cc}}\partial_xh(\bx)^2,\\
    |\nabla h(\bx)\cdot\ba_2|^2e^{{\tt i}\ba_2\cdot\bK_0}    &=&\cfrac{a^2_{\textrm{cc}}}{4}    \big(\partial_xh(\bx)^2    -2\sqrt{3}\partial_xh(\bx)\partial_yh(\bx)
    +3\partial_yh(\bx)^2\big)e^{2\pi{\tt i}/3},\\
    |\nabla h(\bx)\cdot\ba_3|^2e^{{\tt i}\ba_3\cdot\bK_0}    &=&\cfrac{a^2_{\textrm{cc}}}{4}    \big(\partial_xh(\bx)^2    +2\sqrt{3}\partial_xh(\bx)\partial_yh(\bx)    +3\partial_yh(\bx)^2\big)e^{-2\pi{\tt i}/3} \, .
  \end{array}
  \right.
\end{eqnarray*}
Then
\begin{eqnarray*}
  \left.
  \begin{array}{lcl}
    -\cfrac{\beta^{\pi}(Z)}{2a_{\textrm{cc}}^2}\displaystyle\sum_{i=1}^3|\nabla h(\bx)\cdot\ba_i|^2 e^{{\tt i}\ba_i\cdot\bK_0} &=&\cfrac{3\beta^{\pi}(Z)}{8}\big(\partial_yh(\bx)^2-\partial_xh(\bx)^2\big)\\
    &&+{\tt i}\cfrac{3\beta^{\pi}(Z)}{4}\partial_xh(\bx)\partial_yh(\bx) \, .
  \end{array}
  \right.
\end{eqnarray*}
Hence, cancelling the terms of order $\varepsilon$ in \eqref{DiracPoint}, we get
\begin{eqnarray*}
\begin{adjustbox}{max width=0.97\linewidth} $\displaystyle
  \left.
  \begin{array}{lcl}
  -\cfrac{3}{2}\widetilde{A}_{\textrm{hop},y}(\boldsymbol{X})a_{\textrm{cc}}+\cfrac{3}{2}{\tt i}\widetilde{A}_{\textrm{hop},x}(\boldsymbol{X})a_{\textrm{cc}}&=&-\cfrac{3\beta^{\pi}(Z)}{4}\big(\varepsilon_{yy}(\bx)-\varepsilon_{xx}(\bx)\big)-\cfrac{3\beta^{\pi}(Z)}{8}
    \big(\partial_yh(\bx)^2-\partial_xh(\bx)^2\big)\\
    &&-{\tt i}\cfrac{3\beta^{\pi}(Z)}{2}\varepsilon_{xy}(\bx)-{\tt i}\cfrac{3\beta^{\pi}(Z)}{4}\partial_xh(\bx)\partial_yh(\bx) \, .
  \end{array}
  \right.
$\end{adjustbox}
\end{eqnarray*}
This is equivalent to
\begin{eqnarray*}
\left.
\begin{array}{lcl}
\widetilde{A}_{\textrm{hop},x}(\boldsymbol{X})&=&-\cfrac{\beta^{\pi}(Z)}{a_{\textrm{cc}}}\Big(\varepsilon_{xy}(\bx)+\cfrac{1}{2}\partial_xh(\bx)\partial_yh(\bx)\Big),\\
\widetilde{A}_{\textrm{hop},y}(\boldsymbol{X})&=&\cfrac{\beta^{\pi}(Z)}{a_{\textrm{cc}}}\Big(\cfrac{1}{2}(\varepsilon_{yy}(\bx)-\varepsilon_{xx}(\bx))+\cfrac{1}{4}\big(\partial_yh(\bx)^2-\partial_xh(\bx)^2\big)\Big) \, .
\end{array}
\right.
\end{eqnarray*}
Thus
\begin{eqnarray*}
\widetilde{\bA}_{\textrm{hop}}(\bX)&=&\cfrac{\beta^{\pi}(Z)}{a_{\textrm{cc}}}\Big(-\varepsilon_{xy}(\bx)-\cfrac{1}{2}\partial_xh(\bx)\partial_yh(\bx),\\
&&\qquad\cfrac{1}{2}(\varepsilon_{yy}(\bx)-\varepsilon_{xx}(\bx))+\cfrac{1}{4}\big(\partial_yh(\bx)^2-\partial_xh(\bx)^2\big),0\Big) \, .
\end{eqnarray*}
By definition of $\widetilde{\bA}_{\textrm{hop}}$, we consequently get
\begin{eqnarray*}
\widetilde{\bA}(\bX)&=&\widetilde{\bA}_{\textrm{hop}}(\bX)+\Big((\nabla h(\bx)\cdot\bK_0)\nabla h(\bx),0\Big)\\
&=&\widetilde{\bA}_{\textrm{hop}}(\bX) +\cfrac{4\pi}{3\sqrt{3}a_{\textrm{cc}}} \Big(\partial_xh(\bx)\partial_yh(\bx), \partial_yh(\bx)^2,0\Big) \, ,
\end{eqnarray*}
which yields the announced expression of $\widetilde{\bA}(\bX)$. Finally, using the block structure of $\bI_3+\widetilde{\bepsilon}(\bx)$, we get
\begin{eqnarray*}
(\bI_3+\widetilde{\bepsilon}(\bx))^{-1}\widetilde{\bK}_0&=&(\bI_3-\widetilde{\bepsilon}(\bx))\widetilde{\bK}_0+O(a^{-1}_{\textrm{cc}}\varepsilon^{3/2})\\
&=&\cfrac{4\pi}{3\sqrt{3}a_{\textrm{cc}}}\Big(-\varepsilon_{xy}(\bx),1-\varepsilon_{yy}(\bx),-\partial_yh(\bx)\Big)\\
&&+O(a^{-1}_{\textrm{cc}}\varepsilon^{3/2}) \, .
\end{eqnarray*}
The above construction ensures that
\begin{eqnarray*}
\sigma[H^{\textrm{(a)}}_{\textrm{TB}}](\bX,\widetilde{\bK}_{\textrm{D}}(\bX))=O(\varepsilon^2) \, .
\end{eqnarray*}
This concludes the proof. $\Box$

\subsubsection{Low energy limit}
In order to derive the low energy limit of the tight-binding model, we expand the symbol $\sigma[H^{(\textrm{a})}_{\textrm{TB}}](\bX,\bzeta)$ about $\bzeta=\widetilde{K}_{\textrm{D}}(\bX)$. The following theorem provides the low energy limit of $H^{(\textrm{a})}_{\textrm{TB}}$. As the proof involves some heavy calculations (and with common calculations with \cite{jphysA2026}), it is presented in Appendix \ref{appC}. In the following, we denote by $\nabla_{\bx}=(\partial_x,\partial_y)^T$ the gradient with respect to the material coordinates, and by $\nabla_{XY}=(\partial_X,\partial_Y)^T$ the gradient with respect to the in-plane ambient Cartesian coordinates. Here and below, $\mathbf{x}$ denotes the material coordinates
associated with $\mathbf{X}$,

\begin{theo}\label{theo2}
Under Assumptions \ref{AA2}, the first order Dirac-like operator $H_{\textrm{D}}$, obtained by linearizing the symbol of the tight-binding operator defined in \eqref{TBnon} about the local Dirac point and expressing it in terms of the relative momentum $\bzeta-\widetilde{\bK}_{\textrm{D}}(\bX)$, reads
\begin{eqnarray*}
H_{\textrm{D}}(\bX,\nabla_{\bX})&=&\cfrac{3}{2}t^{\pi}_0a_{\textrm{cc}}{\tt i}\Big(\big(\bI_2+(1-\beta^{\pi}(Z))\bepsilon(\bx)+\beta^{\pi}(Z)\bkappa(\bx)\big)\bsigma\otimes\nabla_{XY}
\\
&&\qquad +\big(\bsigma\cdot\nabla_{\bx}h(\bx)\big)\partial_Z\Big) \, .
\end{eqnarray*}
where
\begin{eqnarray*}
\bkappa(\bx)=-\cfrac{1}{2}\nabla_{\bx}h(\bx)\otimes\nabla_{\bx}h(\bx) \, .
\end{eqnarray*}
\end{theo}
The presence of the $\partial_Z$ operator is naturally non-standard for a deformed two-dimensional material. It is a consequence of the fact that we have formulated the tight-binding operator and its microlocal approximation in the ambient Cartesian space $\R^3$, rather than in intrinsic$/$material coordinates on the deformed surface. A complete discussion, as well as the connection with standard two-dimensional low energy limit models, is provided in Subsection \ref{subsec:3Dto2D}. Let us notice that the term
\begin{eqnarray*}
\big(\bsigma\cdot\nabla h(\bx)\big)\partial_Z
\end{eqnarray*}
has the structure of a matrix-valued transport operator in the $Z$-direction. In particular, the derivative $\partial_Z$ commutes with the in-plane differential operators, that is,
\begin{eqnarray*}
[\bsigma\otimes\nabla_{XY},\partial_Z]=0 \, .
\end{eqnarray*}
More generally, $\partial_Z$ commutes with
\begin{eqnarray*}
\big(\boldsymbol{I}+(1-\beta^{\pi}(Z))\bepsilon(\boldsymbol{x})+\beta^{\pi}(Z)\bkappa(\bx)\big)\bsigma\otimes\nabla_{XY} \, ,
\end{eqnarray*}
when $\beta^{\pi}$ is independent of $Z$ and that the material-coordinate-dependent coefficients are extended independently of $Z$.  Finally, the corresponding wavefunction on the physical surface $\Gamma$ is obtained by restricting the ambient representation to $\bX=\mathcal{F}(\bx)$. From a numerical point of view, the Cartesian representation of the operator is particularly convenient, as it allows for the direct use of efficient high-order numerical methods.
\\
\\
\noindent{\bf Proof of Theo. \ref{theo2}.} See Appendix \ref{appC}.\\
\\
The Dirac operators derived in Theo.~\ref{theo2} and Theo.~\ref{theo3} do not contain any order-zero terms, as usually found in the literature \cite{geim2007rise,naumis,strainstronics1,naumis2,naumis3}. In order to make such a term appear, referred to as a pseudovector potential, we can simply expand the symbol of the approximate tight-binding operator about $(\bI+\widetilde{\bepsilon}(\bx))^{-1}\widetilde{\bK}_0=\widetilde{\bK}_{\textrm{D}}(\bX)-\widetilde{\bA}(\bX)$ rather than $\widetilde{\bK}_{\textrm{D}}(\bX)$, where $\widetilde{\bA}(\bX)$ is defined in \eqref{DP2}. Hence, in the proof of Theo.~\ref{theo2}, we simply need to replace $\bzeta$ by $\bzeta-\widetilde{\bA}(\bX)$ in \eqref{kxky}. As $\|\widetilde{\bA}\|=O(a_{\textrm{cc}}^{-1}\varepsilon)$, the corresponding first order Dirac-like operator reads as follows.
\begin{cor}
Under Assumptions \ref{AA2}, a unitarily equivalent first order Dirac-like operator $H_{\textrm{D}}$, derived in the low energy limit regime from the tight-binding operator with non-uniform in- and out-of-plane deformations defined in \eqref{TBnon}, and expanded around $(\bI+\widetilde{\bepsilon}(\bx))^{-1}\widetilde{\bK}_0$, reads
\begin{eqnarray*}
\begin{adjustbox}{max width=0.97\linewidth} $\displaystyle
\left.
\begin{array}{lcl}
H_{\textrm{D}}(\boldsymbol{X},\nabla)&=&\cfrac{3}{2}t^{\pi}_0a_{\textrm{cc}}\Big\{{\tt i}\Big(\big(\boldsymbol{I}+(1-\beta^{\pi}(Z))\bepsilon(\boldsymbol{x})+\beta^{\pi}(Z)\bkappa(\bx)\big)\bsigma\otimes\nabla_{XY}+\big(\bsigma\cdot\nabla h(\bx)\big)\partial_Z\Big) \\
&&\qquad\qquad
+(\bsigma,\boldsymbol{O}_2)\otimes\widetilde{\bA}(\bX)\Big\}\, .
\end{array}
\right.
$\end{adjustbox}
\end{eqnarray*}
Here $\widetilde{\bA}(\bX)$ is defined in \eqref{DP2} and naturally corresponds to a pseudovector potential, while $\bsigma$ still denotes $(\sigma_x,\sigma_y)$.
\end{cor}
\subsection{Derivation of low energy limit model including $\sigma$-orbital contribution}\label{sec:sigma}
In this section, we propose to include the contribution of the $\sigma$-orbital overlaps. In this goal, let us recall some basics of the Slater-Koster theory \cite{SlaterKoster1954}.

\subsubsection{Slater-Koster approximation}
The approximation of the hopping parameter is here based on the Slater-Koster formula \cite{SlaterKoster1954}. Considering 2 nearest neighbors $\bX_1=(\bx_1,0)$, $\bX_2=(\bx_2,0)$ on pristine graphene, which are displaced as follows for $i=1,2$:
\begin{eqnarray*}
\bX'_i = (x_i+u_x(x_i,y_i),y_i+u_y(x_i,y_i),h(x_i,y_i)) \, ,
\end{eqnarray*}
where $\bu(\bx)$ and $h(\bx)$ are respectively smooth in-plane and out-of-plane deformation fields as defined in Section \ref{subsec:setting}. Denoting by $\ba_{ij}=\bx_j-\bx_i$ the corresponding undeformed bond vector, the normed {\it bond} vector $\br_{ij}$ can be approximated at first order by
\begin{eqnarray*}
\br_{ij}=\cfrac{1}{
\sqrt{\big|(\bI_2+\bepsilon(\bx_i))\ba_{ij}\big|^2+\big|\nabla h(\bx_i)\cdot\ba_{ij}\big|^2}}
\big((\bI_2+\bepsilon(\bx_i))\ba_{ij},\nabla h(\bx_i)\cdot\ba_{ij}\big) \, .
\end{eqnarray*}
Denoting by $\bn_i$ the unit vector along the axis of the $p$-orbital at $\bX'_i$, the {\it Slater-Koster formula} providing the $\bX$-dependent hopping parameter reads
\begin{eqnarray*}
t_{ij}=t^{\pi}_{ij}\big(\bn_i\cdot \bn_j - (\bn_i\cdot\br_{ij})(\bn_j\cdot\br_{ij}) \big)+t^{\sigma}_{ij}(\bn_i\cdot\br_{ij})(\bn_j\cdot\br_{ij})\, ,
\end{eqnarray*}
where $t^{\pi}_{ij}$ and $t^{\sigma}_{ij}$ respectively represent the $pp\pi$ and $pp\sigma$ hopping integrals, and $i$, $j$ represent indices of 2 neighbor atoms. Neglecting the rotation of the orbitals, as in the previous sections, we assume that $\bn_i=\bn_j=(0,0,1)$. The expression can then be rewritten in the form
\begin{eqnarray*}
t_{ij}=t^{\pi}_{ij}\cos^2(\theta_{ij})+t^{\sigma}_{ij}\sin^2(\theta_{ij})\, ,
\end{eqnarray*}
where $\theta_{ij}$ is the angle between the bond vector and the ambient $(X,Y)$-plane.

\subsubsection{Hopping parameter}
We consider the $\bx$-dependent in-plane andout-of-plane deformation fields $\mathbf{u}$ and $h$, respectively, satisfying Assumptions \ref{AA2}. The lattice vectors $(\ba_i,0)$, $i=1,2,3$ are transformed into $\widetilde{\ba}_i(\bx)$, defined by
                \begin{eqnarray*}
 \widetilde{\ba}_i(\bx) = (\bI_3 + \widetilde{\bepsilon}(\bx))\widetilde{\ba}_i = ((\bI_2 + \bepsilon(\bx))\ba_i,\nabla h(\bx)\cdot \ba_i) \, .
                \end{eqnarray*}
The corresponding tight-binding model then reads
   \begin{equation}\label{TBnon2}
    H_{\textrm{TB}}=\sum_{i=1}^3t_i(\bX)(\tau_{\widetilde{\ba}_i(\bx)}\sigma_{+}+\tau_{-\widetilde{\ba}_i(\bx)}\sigma_{-}) \, ,
   \end{equation}%
   with $\bx\in \R^2$, and where the hopping parameter is given by $t_i=t_i^{\pi}+t_i^{\sigma}$ and
   \begin{eqnarray*}
     \left.
     \begin{array}{lcl}
       t^{\pi}_{i}(\bX)& := & t^{\pi}_0\exp\big(-\beta^{\pi}(Z)(|\widetilde{\ba}_i(\bx)|a^{-1}_{\textrm{cc}}-1) \big)\Big(1-\cfrac{\big|\nabla h(\bx)\cdot \ba_i\big|^2}{\big|(\bI_3 + \widetilde{\bepsilon}(\bx))\widetilde{\ba}_i\big|^2}\Big), \\
      t^{\sigma}_{i}(\bX)& := &  t^{\sigma}_0\exp\big(-\beta^{\sigma}(Z)(|\widetilde{\ba}_i(\bx)|a^{-1}_{\textrm{cc}}-1) \big)\cfrac{\big|\nabla h(\bx)\cdot \ba_i\big|^2}{\big|(\bI_3 + \widetilde{\bepsilon}(\bx))\widetilde{\ba}_i\big|^2} \, ,
     \end{array}
     \right.
\end{eqnarray*}
   where $t^{\pi}_0 \approx 2.7$e.v. and $t^{\sigma}_0 \approx 7$e.v. (see \cite{hop1,hop2,hop3}), and $\beta^{\pi}$ and $\beta^{\sigma}$ are $Z$-dependent Gr\"uneisen parameters.  Hence, we propose the following approximation of the hopping parameter.
\begin{lemma}\label{lemma5}
Under Assumptions \ref{AA2} and within the local rotation-free bond approximation, the hopping parameters can be rewritten as follows.
\begin{eqnarray*}
t_i(\boldsymbol{X})&=&t^{\pi}_0\Big(1-\cfrac{\beta^{\pi}(Z)}{a^2_{\textrm{cc}}}\Big(\ba_i\cdot(\bepsilon(\bx)\ba_i)+\cfrac{1}{2}|\nabla h(\bx)\cdot\ba_i|^2\Big)\Big) \\
&&+\cfrac{t^{\sigma}_0-t^{\pi}_0}{a^{2}_{\textrm{cc}}}|\nabla h(\bx)\cdot\ba_i|^2+O(\varepsilon^2) \, .
\end{eqnarray*}
\end{lemma}
\noindent{\bf Proof.}
Let us recall that $|\ba_i|=a_{\textrm{cc}}$, and that
\begin{eqnarray*}
\left.
\begin{array}{lcl}
|(\bI_3+\widetilde{\bepsilon}(\bx))\widetilde{\ba}_i|&=&a_{\textrm{cc}}\Big(1+\cfrac{1}{a_{\textrm{cc}}^2}\Big(\ba_i\cdot(\bepsilon(\bx)\ba_i)+\cfrac{1}{2}|\nabla h(\bx)\cdot\ba_i|^2\Big)+O(\varepsilon^2)
\Big) \, .
\end{array}
\right.
\end{eqnarray*}
Hence, using again that $|\ba_i|=a_{\textrm{cc}}$, we get
\begin{eqnarray*}
\left.
\begin{array}{lcl}
\cfrac{\big|\nabla h(\bx)\cdot\ba_i\big|^2}{\big|(\bI_3+\widetilde{\bepsilon}(\bx))\widetilde{\ba}_i\big|^2}&=&a^{-2}_{\textrm{cc}}\big|\nabla h(\bx)\cdot\ba_i\big|^2+O(\varepsilon^2) \, .
\end{array}
\right.
\end{eqnarray*}
The rest of the proof is similar to the one of Lemma \ref{lemma4}. In particular
\begin{eqnarray*}
\begin{adjustbox}{max width=0.97\linewidth} $\displaystyle
\left.
\begin{array}{lcl}
t^{\pi}_{i}(\bX)&=&t^{\pi}_0
\Big(1-\cfrac{\beta^{\pi}(Z)}{a^2_{\textrm{cc}}}\Big(\ba_i\cdot(\bepsilon(\bx)\ba_i)+\cfrac{1}{2}|\nabla h(\bx)\cdot\ba_i|^2\Big)\Big)\big(1-a^{-2}_{\textrm{cc}}|\nabla h(\bx)\cdot\ba_i|^2\big)+O(\varepsilon^2) \, .
\end{array}
\right.
$\end{adjustbox}
\end{eqnarray*}
Thus
\begin{eqnarray}\label{pi}
\left.
\begin{array}{lcl}
t^{\pi}_{i}(\bX)&=&t^{\pi}_0\Big(1-\cfrac{\beta^{\pi}(Z)}{a^2_{\textrm{cc}}}\Big(\ba_i\cdot(\bepsilon(\bx)\ba_i)+\cfrac{1}{2}|\nabla h(\bx)\cdot\ba_i|^2\Big)-\cfrac{1}{a^2_{\textrm{cc}}}|\nabla h(\bx)\cdot\ba_i|^2\Big)+O(\varepsilon^2) \, .
\end{array}
\right.
\end{eqnarray}
Similarly
\begin{eqnarray}\label{sigma}
\left.
\begin{array}{lcl}
t^{\sigma}_{i}(\bX)&=&\cfrac{t^{\sigma}_0}{a^{2}_{\textrm{cc}}}\Big(1-\cfrac{\beta^{\sigma}(Z)}{a^2_{\textrm{cc}}}\Big(\ba_i\cdot(\bepsilon(\bx)\ba_i)+\cfrac{1}{2}|\nabla h(\bx)\cdot\ba_i|^2\Big)\Big)|\nabla h(\bx)\cdot\ba_i|^2+O(\varepsilon^2)
\\
&=&\cfrac{t^{\sigma}_0}{a^{2}_{\textrm{cc}}}|\nabla h(\bx)\cdot\ba_i|^2+O(\varepsilon^2) \, .
\end{array}
\right.
\end{eqnarray}
We conclude the proof by adding \eqref{pi} and \eqref{sigma}. $\Box$
\\
We notice that compared to Lemma \ref{lemma4}, where the $\sigma$-orbital contribution was neglected we get an addition term $a^{-2}_{\textrm{cc}}(t^{\sigma}_0-t_0^{\pi})|\nabla h(\bx)\cdot \ba_i|^2$.
\subsubsection{Dirac points and low energy limit}
The next step consists in searching the Dirac points. The results can easily be deduced from Subsection \ref{subsec:DP}, by modifying the coefficient/function in front of $|\nabla h(\bx)|^2$. Without including the $\sigma$-orbital overlap contribution, this coefficient$/$function was equal to (see Lemma \ref{lemma4})
\begin{eqnarray*}
  c_{\pi}(Z) = -\cfrac{t^{\pi}_0\beta^{\pi}(Z)}{2a^2_{\textrm{cc}}} \, .
\end{eqnarray*}
Including the contribution of the overlap of $\sigma$-orbitals, we get (see Lemma \ref{lemma5}) $c_{\pi;\sigma} = c_{\pi}c_{\sigma}$, where 
\begin{eqnarray}\label{csigma}
c_{\sigma}(Z) = \Big(1 - \cfrac{2(t^{\sigma}_0-t^{\pi}_0)}{\beta^{\pi}(Z)t^{\pi}_0}\Big) \, .
\end{eqnarray}
Hence, we can directly deduce the Dirac points and low energy limit by multiplying the hopping-induced contributions involving $\partial_x h(\bx)^2$, $\partial_y h(\bx)^2$, and $\partial_x h(\bx)\partial_y h(\bx)$ by the function $c^\sigma(Z)$. However notice that the terms $\partial_xh(\bx)$ and $\partial_yh(\bx)$ remain unchanged, as they are not originally derived from $t_i(\bX)$. In particular, the Dirac points read as follows.
\begin{prop}\label{PDP2}
Under Assumptions \ref{AA2}, an ambient representative of the corresponding Dirac point, up to the retained order in the deformation, is given by
\begin{eqnarray*}
\widetilde{\boldsymbol{K}}_{\textrm{D}}(\bX)&=&(\boldsymbol{I}_3+\widetilde{\boldsymbol{\varepsilon}}(\bx))^{-1}\widetilde{\bK}_0+\widetilde{\bA}(\bX) \, ,
\end{eqnarray*}
where
\begin{eqnarray}\label{DP2}
\widetilde{\bA}(\bX)&=&\cfrac{\beta^{\pi}(Z)}{a_{\textrm{cc}}}\Big(-\varepsilon_{xy}(\bx)-\cfrac{c_{\sigma}(Z)}{2}\partial_xh(\bx)\partial_yh(\bx),
\\
&&\qquad\cfrac{1}{2}(\varepsilon_{yy}(\bx)-\varepsilon_{xx}(\bx))+\cfrac{c_{\sigma}(Z)}{4}\big(\partial_yh(\bx)^2-\partial_xh(\bx)^2\big),0\Big)
\nonumber\\
&&+\cfrac{4\pi}{3\sqrt{3}a_{\textrm{cc}}}\Big(\partial_xh(\bx)\partial_yh(\bx),\partial_yh(\bx)^2,0\Big) \, .
\end{eqnarray}
and
\begin{eqnarray*}
\left.
\begin{array}{lcl}
(\boldsymbol{I}+\widetilde{\boldsymbol{\varepsilon}}(\bx))^{-1}\widetilde{\bK}_0&=&\cfrac{4\pi}{3\sqrt{3}a_{\textrm{cc}}}\big(-\varepsilon_{xy}(\bx),1-\varepsilon_{yy}(\bx),-\partial_yh(\bx)\big)+O(a^{-1}_{\textrm{cc}}\varepsilon^{3/2}) \, .
\end{array}
\right.
\end{eqnarray*}
\end{prop}
Using similar arguments, we directly get from Theo. \ref{theo2}.

\begin{theo}\label{theo3}
Under Assumptions \ref{AA2}, the first order Dirac-like operator $H_{\textrm{D}}$, obtained
by linearizing the symbol of the tight-binding operator defined in \eqref{TBnon2} about the local Dirac point and expressing it in terms of the relative momentum $\bzeta-\widetilde{\bK}_{\textrm{D}}(\bX)$, reads, up to the constant unitary transformation defined in \eqref{SU2},
\begin{eqnarray}\label{DO2}
H_{\textrm{D}}(\boldsymbol{X},\nabla_{\bX}) &=&\cfrac{3}{2}t^{\pi}_0a_{\textrm{cc}}{\tt i}
\Big(\big(\bI_2+(1-\beta^{\pi}(Z)) \bepsilon(\boldsymbol{x})
\\
&&\qquad+\Big(\beta^{\pi}(Z)-\cfrac{2(t^{\sigma}_0-t^{\pi}_0)}{t^{\pi}_0}\Big)\bkappa(\bx)\big)\bsigma\otimes\nabla_{XY}\nonumber\\
&&\qquad+\big(\bsigma\cdot\nabla_{\bx}h(\bx)\big)\partial_Z\Big) \, ,
\end{eqnarray}
and
\begin{eqnarray*}
\bkappa(\bx)=-\cfrac{1}{2}
\left(\begin{array}{cc}
\partial_xh(\bx)^2&\partial_xh(\bx)\partial_yh(\bx)
\\
\partial_xh(\bx)\partial_yh(\bx)&\partial_yh(\bx)^2
\end{array}
\right) \, .
\end{eqnarray*}
\end{theo}
The operator \eqref{DO2} can be qualitatively connected to the Dirac operator in curved space derived in \cite{pre} for modeling strained graphene.

\subsection{Relation between ambient Cartesian and intrinsic surface formulations}\label{subsec:3Dto2D}
Notice that we have formulated the tight-binding operator and its microlocal approximation in the ambient Cartesian space $\R^3$. Consequently, denoting by $\Gamma$ the graphene surface
\begin{equation}\label{eq:ambient_surface_gamma}
\Gamma=\{\bX=\mathcal F(\bx)=(\bx+\bu(\bx),h(\bx)),\ \bx\in\R^2\}\subset\R^3,
\end{equation}
the dual variable $\bzeta$ belongs to the ambient cotangent space $T_{\bX}^*\R^3$, whereas its restriction to the tangent plane belongs to the intrinsic cotangent space $T_{\bX}^*\Gamma$.  The resulting Dirac points are therefore expressed in ambient Cartesian reciprocal coordinates and may have a nonzero third Cartesian component. This component does not correspond to an additional electronic propagation direction, but reflects the ambient Cartesian representation of the intrinsic covector.

Hence, the appearance of $\zeta_Z$ terms in the semiclassical expansion, and consequently of $\partial_Z$ terms after quantization, is compatible with the description of a wavefunction $\Psi(\bX)$ confined to the deformed graphene surface, interpreted as an ambient Cartesian representation of a state living on the embedded surface $\Gamma$, rather than as a wavefunction describing a free three-dimensional system. The physical wavefunction is obtained by restriction to the surface $\Gamma$,
\begin{equation*}
\psi_\Gamma(\bx)=\Psi(\mathcal F(\bx))=\Psi(\bx+\bu(\bx),h(\bx)).
\end{equation*}
Indeed, by the chain rule,
\begin{eqnarray*}
\nabla_{\bx}\psi_\Gamma(\bx)&=& D\mathcal{F}(\bx)^T\nabla_{\bx}\Psi(\mathcal{F}(\bx))\\
&=& (I_2+D\mathbf{u}(\bx))^T\nabla_{XY}\Psi(\mathcal{F}(\bx))+\nabla_{\bx}h(\bx)\partial_Z\Psi(\mathcal{F}(\bx))\, .
\end{eqnarray*}

Hence, the $Z$-dependence is not an additional electronic degree of freedom, but results from expressing tangential derivatives of the curved surface in ambient Cartesian coordinates.

In this paragraph, we discuss the connection between the three-dimensional operator symbol $\sigma[H_{\textrm{TB}}]$ in ambient Cartesian coordinates ($\R^3$) and the two-dimensional operator symbol $\sigma[H_{\textrm{TB}}^\Gamma]$ in intrinsic coordinates associated with $\Gamma$ \eqref{eq:ambient_surface_gamma}. The tangent basis of $\Gamma$ induced by the embedding is given by
\begin{align*}
\be_x&=\partial_x\mathcal F=(1+\partial_x u_x,\partial_x u_y,\partial_x h),\\
\be_y&=\partial_y\mathcal F=(\partial_y u_x,1+\partial_y u_y,\partial_y h).
\end{align*}
The induced metric on the surface is therefore $g_{\mu\nu}=\be_\mu\cdot\be_\nu$, that is $\bg=(g_{\mu\nu})_{\mu,\nu}$,
\begin{align*}
\bg(\bx)&=D\mathcal F(\bx)^TD\mathcal F(\bx)\\
&=(\bI_2+D\bu(\bx))^T(\bI_2+D\bu(\bx))+\nabla_{\bx}h(\bx)\otimes\nabla_{\bx}h(\bx).
\end{align*}
The inverse metric $g^{\mu\nu}$ defines the intrinsic scalar product on $T^*\Gamma$. In the ambient Cartesian formulation, the pseudodifferential symbol is defined on the ambient cotangent bundle $(\bX,\bzeta)\in T^*\R^3$. The physical surface dynamics, however, only involves the restriction of this covector to the tangent plane of $\Gamma$. This restriction is obtained by evaluating $\bzeta$ on the tangent basis vectors:
\begin{equation*}
\zeta_\mu^\Gamma=\bzeta\cdot\be_\mu.
\end{equation*}
Hence,
\begin{align*}
\zeta_x^\Gamma&=(1+\partial_xu_x)\zeta_X+\partial_xu_y\zeta_Y+\partial_xh\zeta_Z,\\
\zeta_y^\Gamma&=\partial_yu_x\zeta_X+(1+\partial_yu_y)\zeta_Y+\partial_yh\zeta_Z.
\end{align*}
The intrinsic momentum is therefore the restriction of the ambient covector to the tangent space,
\begin{eqnarray*}
\bxi=\bzeta^{\Gamma}=(\zeta_x^\Gamma,\zeta_y^\Gamma)^T\in T_{\bX}^*\Gamma\, ,
\end{eqnarray*}
Consequently, the ambient and intrinsic variables are related by the following mapping
\begin{equation*}
T^*\R^3|_\Gamma\longrightarrow T^*\Gamma,\qquad \bzeta\longmapsto\bzeta^\Gamma=D\mathcal F(\bx)^T\bzeta.
\end{equation*}
The same relation appears directly in the tight-binding symbol. Within the local tangent approximation, the deformed bond vectors are given by
\begin{equation*}
\widetilde{\ba}_n(\bx)=D\mathcal F(\bx)\ba_n=a_n^x\be_x(\bx)+a_n^y\be_y(\bx).
\end{equation*}
Consequently, $\bzeta\cdot\widetilde{\ba}_n(\bx)=\bzeta^\Gamma\cdot\ba_n$. Within the rotation-free approximation, $D\bu(\bx)$ is replaced by $\bepsilon(\bx)$ in both the deformed bond vectors and the corresponding momentum transformation. Thus, the explicit dependence on the third Cartesian component $\zeta_Z$ is incorporated into the intrinsic momentum in the surface formulation. Similarly, denoting the ambient Dirac point by
\begin{equation*}
\widetilde{\bK}_{\textrm D}(\bX)=(K_X(\bX),K_Y(\bX),K_Z(\bX))\in T_{\bX}^*\R^3,
\end{equation*}
its restriction to the intrinsic cotangent space is denoted by
\begin{align*}
\bK^\Gamma_{\textrm D}(\bx)&=P_\Gamma\widetilde{\bK}_{\textrm D}(\mathcal F(\bx))\\
&=D\mathcal F(\bx)^T\widetilde{\bK}_{\textrm D}(\mathcal F(\bx)),
\end{align*}
where $P_\Gamma$ denotes the restriction map from $T^*(\R^3)|_\Gamma$ to $T^*\Gamma$. Explicitly,
\begin{align*}
K_x^\Gamma(\bx)&=(1+\partial_xu_x)K_X+\partial_xu_yK_Y+\partial_xh K_Z,\\
K_y^\Gamma(\bx)&=\partial_yu_xK_X+(1+\partial_yu_y)K_Y+\partial_yh K_Z.
\end{align*}
Within the rotation-free approximation, the approximate intrinsic Dirac point is defined by
\begin{equation*}
\bK^\Gamma_{\textrm{D,app}}(\bx)=(\bI_2+\bepsilon(\bx))\begin{pmatrix}K_X\\K_Y\end{pmatrix}+\nabla_{\bx}h(\bx)K_Z,
\end{equation*}
where $K_X$, $K_Y$ and $K_Z$ are evaluated at $\bX=\mathcal F(\bx)$. Consequently,
\begin{equation*}
\bK^\Gamma_{\textrm{D,app}}(\bx)=\bK_0+\bA_{\textrm{hop}}(\mathcal F(\bx))+O(a_{\textrm{cc}}^{-1}\varepsilon^2),
\end{equation*}
where $\bA_{\textrm{hop}}$ denotes the first two components of $\widetilde{\bA}_{\textrm{hop}}$. The potentially nonzero third Cartesian component $K_Z$ of the ambient Dirac point does not correspond to an additional electronic propagation direction. It is part of the ambient Cartesian representative of the intrinsic covector. Hence, the intrinsic formulation of the Dirac-like operator no longer involves explicitly the ambient momentum component $\zeta_Z$ or the differential operator $\partial_Z$. In the intrinsic formulation, the induced metric describes the geometry of the embedded surface, whereas the deformation-dependent hopping parameters determine the effective zweibein and gauge fields. A fully covariant description may also require the inclusion of spin-connection terms. Hence, the ambient and intrinsic descriptions are related by
\begin{center}
\begin{tabular}{ll}
\hline
Ambient Cartesian formulation & Intrinsic surface formulation\\\hline
$T^*\R^3|_\Gamma$ & $T^*\Gamma$\\
$(\zeta_X,\zeta_Y,\zeta_Z)$ & $(\zeta_x^\Gamma,\zeta_y^\Gamma)$\\
$\zeta_Z$ and $\partial_Z$ explicit & Geometry in $g_{\mu\nu},e_a^\mu$\\
$\widetilde{\bK}_{\textrm D}\in\R^3$ & $\bK^\Gamma_{\textrm D}=P_\Gamma\widetilde{\bK}_{\textrm D}$\\\hline
\end{tabular}
\end{center}
In conclusion, the choice between the two formulations is therefore a matter of representation: the ambient approach keeps the embedding geometry explicit, while the intrinsic approach absorbs the same information into the geometric coefficients of the surface Dirac operator. Within the same local tangent approximation and using the same hopping parameters, we have
\begin{equation*}
\sigma[H_{\textrm{TB}}^\Gamma](\bx,\bzeta^\Gamma)=\sigma[H_{\textrm{TB}}](\mathcal F(\bx),\bzeta),\qquad \bzeta^\Gamma=D\mathcal F(\bx)^T\bzeta.
\end{equation*}
Within the rotation-free model considered above, the corresponding approximate momentum restriction is given by
\begin{equation*}
\bzeta^\Gamma_{\textrm{app}}=(\bI_2+\bepsilon(\bx))\begin{pmatrix}\zeta_X\\\zeta_Y\end{pmatrix}+\nabla_{\bx}h(\bx)\zeta_Z.
\end{equation*}
The symbol identity then holds with this approximate momentum restriction and the corresponding rotation-free bond vectors.
At the operator level, if an extension operator $E_{\Gamma\to\R^3}$ from functions on $\Gamma$ to ambient functions is fixed, one may write
\begin{equation*}
H_{\textrm{TB}}^\Gamma=P_\Gamma H_{\textrm{TB}}E_{\Gamma\to\R^3},
\end{equation*}
where $P_\Gamma$ denotes here the restriction of the resulting ambient function to the surface $\Gamma$. This representation is independent of the chosen extension when the bond maps preserve the surface. For the corresponding first-order differential operator, extension independence holds when its differential part is tangential to $\Gamma$.

\subsection{Strained silicene}\label{sec:silicene}
We extend the proposed approach to strained silicene, modeled by a tight-binding Hamiltonian (see, e.g., \cite{sili1,sili2,sili3}).

\subsubsection{Hexagonal lattice model}
In silicene, the two sublattices $X_A$ and $X_B$ are vertically displaced with respect to the mid-plane by $\ell\approx 0.023$ nm, so that the vertical distance between them is $2\ell$. The tight-binding model acts on $(\ell^2(X_A)\oplus \ell^2(X_B)) \otimes S$ where $S\cong \mathbb{C}^2$ with corresponding states denoted by $\Psi =\big(\psi_{A\uparrow},\psi_{A\downarrow},\psi_{B\uparrow},\psi_{B\downarrow}\big)$. With the same in-plane nearest-neighbor vectors $\ba_n\in\mathbb R^2$ as for graphene, the undeformed silicene bond vectors read
\begin{eqnarray*}
\widetilde{\ba}_n=(\ba_n,-2\ell)\in\mathbb R^3,\qquad n=1,2,3.
\end{eqnarray*}
Here $a_{\textrm{cc}}$ is the in-plane projection of the equilibrium nearest-neighbor distance and $d_0=\sqrt{a_{\textrm{cc}}^2+4\ell^2}$ is the equilibrium bond length.

Within the local rotation-free approximation introduced above, the deformed bond vectors read
\begin{eqnarray*}
\widetilde{\ba}_n(\bx)&=&(\bI_3+\widetilde{\bepsilon}(\bx))\widetilde{\ba}_n\\
&=&\begin{pmatrix}
(\bI_2+\bepsilon(\bx))\ba_n\\
-2\ell+\nabla_{\bx}h(\bx)\cdot\ba_n
\end{pmatrix}.
\end{eqnarray*}
The corresponding deformed sublattices are parametrized by
\begin{eqnarray*}
\mathcal{F}_{A,B}(\bx)=\big(\bx+\bu(\bx),h(\bx)\pm\ell\big)\, .
\end{eqnarray*}

As before, $\bx$ is recovered locally from $(X,Y)$ by inversion of the in-plane deformation map.

As in the graphene model, we denote the total nearest-neighbor hopping coefficient by $t_n(\bX)=t_n^\pi(\bX)+t_n^\sigma(\bX)$. The locally approximated tight-binding model for strained silicene reads
\begin{equation}\label{TBsilicene}
\begin{aligned}
H_{\rm silicene}(\bX)
={}&\sum_{n=1}^3 t_n(\bX)
\big(\tau_{\widetilde{\ba}_n(\bx)}\sigma_+\otimes\bI_2
+\tau_{-\widetilde{\ba}_n(\bx)}\sigma_-\otimes\bI_2\big)\\
&+{\tt i}\cfrac{\lambda_{\rm SO}}{3\sqrt{3}}
\sum_{m=1}^6\nu_m\tau_{\widetilde{\bb}_m(\bx)}
\sigma_z\otimes\sigma_z .
\end{aligned}
\end{equation}
The hopping coefficients including the angular weights read
\begin{eqnarray*}
t_n^\pi(\bX)&=&t_0^\pi\exp\Big(-\beta^\pi(Z)
\left(\cfrac{|\widetilde{\ba}_n(\bx)|}{d_0}-1\right)\Big)(1-w_n^2(\bx)),\\
t_n^\sigma(\bX)&=&t_0^\sigma\exp\Big(-\beta^\sigma(Z)
\left(\cfrac{|\widetilde{\ba}_n(\bx)|}{d_0}-1\right)\Big)w_n^2(\bx).
\end{eqnarray*}
The Gr\"uneisen parameters are assumed bounded, and the orbital axis and buckling direction are referred to the fixed ambient $Z$-axis. In the locally frozen representation \eqref{TBsilicene}, the variable-shift operator is not necessarily self-adjoint on ambient $L^2$: on the lattice, each nearest-neighbor bond and its reverse share the same real hopping coefficient, and reverse spin-orbit hoppings have opposite signs.

Here
\begin{itemize}
\item $w_n$ is the buckling factor for nearest-neighbor hopping, approximated by
\begin{eqnarray*}
w_n(\bx)=\cfrac{-2\ell+\nabla_{\bx}h(\bx)\cdot\ba_n}{|\widetilde{\ba}_n(\bx)|}.
\end{eqnarray*}
\item In this subsection, $\bb_m\in\mathbb R^2$ denotes an undeformed next-nearest-neighbor bond vector rather than a reciprocal lattice vector, with
\begin{eqnarray*}
\bb_1=\ba_2-\ba_3,\qquad
\bb_2=\ba_3-\ba_1,\qquad
\bb_3=\ba_1-\ba_2,
\end{eqnarray*}
and $\bb_{m+3}=-\bb_m$ for $m=1,2,3$. The deformed vectors read
\begin{eqnarray*}
\widetilde{\bb}_m(\bx)
=(\bI_3+\widetilde{\bepsilon}(\bx))
\begin{pmatrix}\bb_m\\0\end{pmatrix}.
\end{eqnarray*}
\item The spin-orbit chirality coefficients on the $A$ sublattice are $\nu_m=1$ and $\nu_{m+3}=-1$ for $m=1,2,3$. The opposite chirality on the $B$ sublattice accounts for the first factor in $\sigma_z\otimes\sigma_z$; the second acts on spin.
\item $\lambda_{\textrm{SO}}\approx 3.9$ meV represents the intrinsic spin-orbit coupling strength, assumed here to be independent of deformation.
\end{itemize}

Following similar ideas as in Section \ref{sec:graphene}, the approximate operator symbol reads
\begin{equation*}
\begin{aligned}
\sigma[H^{\textrm{(a)}}_{\rm silicene}](\bX,\bzeta)
={}&\sum_{n=1}^3t_n(\bX)
\big(e^{{\tt i}\widetilde{\ba}_n(\bx)\cdot\bzeta}\sigma_+\otimes\bI_2
+e^{-{\tt i}\widetilde{\ba}_n(\bx)\cdot\bzeta}\sigma_-\otimes\bI_2\big)\\
&+{\tt i}\cfrac{\lambda_{\rm SO}}{3\sqrt{3}}
\sum_{m=1}^6\nu_m e^{{\tt i}\widetilde{\bb}_m(\bx)\cdot\bzeta}
\sigma_z\otimes\sigma_z,\qquad \bzeta\in\mathbb R^3.
\end{aligned}
\end{equation*}
\subsubsection{Low energy limit model for strained silicene}

As in Subsection \ref{sec:pi}, we consider the valley associated with $\bK_0$. Since the intrinsic spin-orbit coupling opens a gap, the perturbed Dirac point is understood here as the zero of the nearest-neighbor part of the symbol. Within the rotation-free approximation, the material covariable $\bxi$ is related to $\bzeta$ by
\begin{eqnarray*}
\bxi=\left((\bI_3+\widetilde{\bepsilon}(\bx))^T\bzeta\right)_{1:2}
=(\bI_2+\bepsilon(\bx))\begin{pmatrix}\zeta_X\\\zeta_Y\end{pmatrix}
+\nabla_{\bx}h(\bx)\zeta_Z,
\end{eqnarray*}
where $1:2$ denotes the first two components. From the expressions of the deformed bond vectors, we have for $m,n=1,2,3$
\begin{eqnarray*}
\widetilde{\ba}_n(\bx)\cdot\bzeta&=&\ba_n\cdot\bxi-2\ell\zeta_Z,\\
\widetilde{\bb}_m(\bx)\cdot\bzeta&=&\bb_m\cdot\bxi.
\end{eqnarray*}
Since the buckling phase is independent of the bond index $n$, the upper off-diagonal entry of the nearest-neighbor symbol (before tensoring with the spin identity) reads
\begin{eqnarray*}
\sum_{n=1}^3t_n(\bX)e^{{\tt i}\widetilde{\ba}_n(\bx)\cdot\bzeta}
=e^{-2{\tt i}\ell\zeta_Z}h_{AB}(\bX,\bxi),
\end{eqnarray*}
where
\begin{eqnarray*}
h_{AB}(\bX,\bxi)=\sum_{n=1}^3t_n(\bX)e^{{\tt i}\ba_n\cdot\bxi}.
\end{eqnarray*}
The perturbed Dirac point is thus determined by a zero of $h_{AB}(\bX,\cdot)$ near $\bK_0$. As above, we retain the ambient spatial argument $\bX$ because the hopping coefficients may depend on $Z$.

Unlike graphene, the initial buckling of silicene generates $O(\varepsilon^{1/2})$ contributions to the hopping coefficients, linear in $\nabla_{\bx}h(\bx)$. To express the hopping expansion, we set
\begin{eqnarray*}
  W_0=4\ell^2/d_0^2, \,\,\, D_0=t_0^\sigma-t_0^\pi \, ,
\end{eqnarray*}
and
  \begin{eqnarray*}
T_0&=&(1-W_0)t_0^\pi+W_0t_0^\sigma,\\
B(Z)&=&(1-W_0)t_0^\pi\beta^\pi(Z)+W_0t_0^\sigma\beta^\sigma(Z),\\
C(Z)&=&\cfrac{1}{2}\Big((1-W_0)t_0^\pi\beta^\pi(Z)
(1+\beta^\pi(Z))+W_0t_0^\sigma\beta^\sigma(Z) (1+\beta^\sigma(Z))\Big).
\end{eqnarray*}
Here $T_0$ is the equilibrium hopping coefficient, while $B(Z)$ and $C(Z)$ collect the contributions arising from the expansion of the radial hopping factors. In the following, we will also use th tensor $\bkappa(\bx)$ introduced in Theorem \ref{theo3}.

\begin{prop}\label{PDPsilicene}
Under Assumptions \ref{AA2}, with $T_0\neq 0$ and sufficiently small deformation, $h_{AB}(\bX,\cdot)$ has a unique zero close to $\bK_0$. The corresponding perturbed Dirac point in the material momentum coordinates, parametrized by $\bX$, reads
\begin{eqnarray*}
\bK_{\textrm{D}}(\bX)&=&\bK_0+\cfrac{1}{a_{\textrm{cc}}}
\begin{pmatrix}
-\alpha \partial_yh(\bx)+\mu\varepsilon_{xy}(\bx)+(\gamma+\cfrac{3}{2}\alpha^2)\partial_xh(\bx)\partial_yh(\bx)\\
\alpha \partial_xh(\bx)+\cfrac{\mu}{2}\big(\varepsilon_{xx}(\bx)-\varepsilon_{yy}(\bx)\big)
+\Big(\cfrac\gamma2+\cfrac{3}{4}\alpha^2\Big)(\partial_xh(\bx)^2-\partial_yh(\bx)^2)
\end{pmatrix}\\
& & +O(a_{\textrm{cc}}^{-1}\varepsilon^{3/2}) \, ,
\end{eqnarray*}
where $\alpha=\alpha(Z)$, $\mu=\mu(Z)$ and $\gamma=\gamma(Z)$ are given by
\begin{eqnarray*}
\alpha(Z)&=&-\cfrac{2\ell a_{\textrm{cc}}}{T_0d_0^2}
\Big(2(1-W_0)D_0-B(Z)\Big),\\
\mu(Z)&=&-\cfrac{a_{\textrm{cc}}^2}{T_0d_0^2}
\Big(B(Z)+2W_0D_0\Big),\\
\gamma(Z)&=&\cfrac{a_{\textrm{cc}}^2}{T_0d_0^2}\Big((1-W_0)D_0-\cfrac{B(Z)}2+W_0\Big(C(Z)-4(1-W_0)D_0\\
&&\qquad-2(1-W_0)(t_0^\sigma\beta^\sigma(Z)-t_0^\pi\beta^\pi(Z))\Big)\Big) \, .
\end{eqnarray*}
The ambient representative with zero vertical component reads
\begin{equation*}
\widetilde{\bK}_{\textrm{D}}(\bX)
=(\bI_3+\widetilde{\bepsilon}(\bx))^{-T}
\begin{pmatrix}\bK_{\textrm{D}}(\bX)\\0\end{pmatrix}.
\end{equation*}
\end{prop}
\noindent{\bf Proof}. Setting $u_n(\bx)=\ba_n\cdot(\bepsilon(\bx)\ba_n)$ and $v_n(\bx)=\nabla_{\bx}h(\bx)\cdot\ba_n$, we have
\begin{eqnarray*}
|\widetilde{\ba}_n(\bx)|^2&=&d_0^2+2u_n-4\ell v_n+v_n^2+|\bepsilon(\bx)\ba_n|^2,\\
w_n^2(\bx)&=&\cfrac{4\ell^2-4\ell v_n+v_n^2}{|\widetilde{\ba}_n(\bx)|^2}.
\end{eqnarray*}
 Under Assumptions \ref{AA2}, $u_n,v_n^2=O(\varepsilon)$ and $v_n=O(\varepsilon^{1/2})$ for fixed lattice parameters. Setting $U_n=u_n/d_0^2$, $V_n=-2\ell v_n/d_0^2$ and $W_n=v_n^2/d_0^2$, and omitting the $\bx$-dependence, we obtain
\begin{eqnarray*}
\cfrac{|\widetilde{\ba}_n(\bx)|}{d_0}-1&=&V_n+U_n+\cfrac{1}{2}W_n-\cfrac{1}{2}V_n^2+O(\varepsilon^{3/2}),\\
w_n^2(\bx)&=&W_0+2(1-W_0)V_n+(1-W_0)W_n-2W_0U_n\\
&&-4(1-W_0)V_n^2+O(\varepsilon^{3/2}).
\end{eqnarray*}
Proceeding as in the proof of Lemma \ref{lemma5}, but retaining the terms quadratic in $V_n$, we get, for $\chi\in\{\pi,\sigma\}$,
\begin{eqnarray*}
&&t_0^{\chi}\exp\Big(-\beta^{\chi}(Z)\Big(\cfrac{|\widetilde{\ba}_n(\bx)|}{d_0}-1\Big)\Big)\\
&&\quad=t_0^{\chi}\Big(1-\beta^{\chi}(Z)\Big(V_n+U_n+\cfrac{W_n}{2}\Big)
+\cfrac{\beta^{\chi}(Z)(1+\beta^{\chi}(Z))}{2}V_n^2\Big)+O(\varepsilon^{3/2}).
\end{eqnarray*}
Multiplying by $1-w_n^2(\bx)$ and $w_n^2(\bx)$, respectively, and adding, gives
\begin{eqnarray*}
t_n(\bX)&=&T_0\Big(1+\cfrac{\ba_n\cdot\boldsymbol p(\bX)}{a_{\textrm{cc}}}+\cfrac{\ba_n\cdot(\boldsymbol E(\bX)\ba_n)}{a_{\textrm{cc}}^2}\Big)+O(\varepsilon^{3/2}),
\end{eqnarray*}
where, for the proofs of the proposition and the theorem below, we set
\begin{eqnarray*}
\boldsymbol p(\bX)=\alpha(Z)\nabla_{\bx}h(\bx),\qquad
\boldsymbol E(\bX)=\mu(Z)\bepsilon(\bx)-2\gamma(Z)\bkappa(\bx) \, ,
\end{eqnarray*}
where $\boldsymbol p(\bX)=O(\varepsilon^{1/2})$ and $\boldsymbol E(\bX)=O(\varepsilon)$.

As in Prop. \ref{PDP2}, $\sum_n e^{{\tt i}\ba_n\cdot\bK_0}=0$ and $\sum_n e^{{\tt i}\ba_n\cdot\bK_0}\ba_n=3a_{\textrm{cc}}(1,{\tt i})/2$. The implicit function theorem gives a unique nearby two-dimensional zero. Writing $\bK_{\textrm{D}}(\bX)=\bK_0+\boldsymbol q_1+\boldsymbol q_2+O(a^{-1}_{\textrm{cc}}\varepsilon^{3/2})$ with $\boldsymbol q_j=O(a^{-1}_{\textrm{cc}}\varepsilon^{j/2})$, the two successive orders in $h_{AB}(\bX,\bK_{\textrm{D}}(\bX))=0$ give
\begin{eqnarray*}
0&=&\sum_n e^{{\tt i}\ba_n\cdot\bK_0}\big(\cfrac{\ba_n\cdot\boldsymbol p}{a_{\textrm{cc}}}+{\tt i}\ba_n\cdot\boldsymbol q_1\big),\\
0&=&\sum_n e^{{\tt i}\ba_n\cdot\bK_0}\Big((\cfrac{\ba_n\cdot(\boldsymbol E\ba_n)}{a_{\textrm{cc}}^2}+{\tt i}\ba_n\cdot\boldsymbol q_2+{\tt i}\cfrac{\ba_n\cdot\boldsymbol p}{a_{\textrm{cc}}}(\ba_n\cdot\boldsymbol q_1)-\cfrac{1}{2}(\ba_n\cdot\boldsymbol q_1)^2\Big).
\end{eqnarray*}
Using the same in-plane bond vectors as for graphene yields
\begin{eqnarray}\label{qi}
\boldsymbol q_1&=&\cfrac{1}{a_{\textrm{cc}}}(-p_y,p_x),\\
\boldsymbol q_2&=&\cfrac{1}{a_{\textrm{cc}}}\Big(E_{xy}+\cfrac{3}{2}p_xp_y,\cfrac{E_{xx}-E_{yy}}2+\cfrac{3}{4}(p_x^2-p_y^2)\Big).
\end{eqnarray}
This gives the expression of $\bK_{\textrm{D}}(\bX)$ in the proposition. The relation
\begin{equation*}
\big((\bI_3+\widetilde{\bepsilon}(\bx))^T\widetilde{\bK}_{\textrm{D}}(\bX)\big)_{1:2}
=\bK_{\textrm{D}}(\bX)
\end{equation*}
with the choice of zero vertical component gives the stated ambient representative, which concludes the proof. $\Box$

Hereafter, $\bzeta$ denotes the ambient Fourier increment relative to $\widetilde{\bK}_{\textrm{D}}(\bX)$, with $\bX$ fixed in the Taylor expansion.

To express the low-energy operator, we additionally define
\begin{eqnarray*}
\bM(\bx)=\begin{pmatrix}
\partial_xh(\bx)&-\partial_yh(\bx)\\
-\partial_yh(\bx)&-\partial_xh(\bx)
\end{pmatrix}.
\end{eqnarray*}

\begin{theo}\label{theo4}
Under the hypotheses of Prop. \ref{PDPsilicene}, the first-order Dirac-like differential expression $H_{\textrm{D}}$, obtained by linearizing the symbol of \eqref{TBsilicene} about $\widetilde{\bK}_{\textrm{D}}(\bX)$ in the relative momentum and retaining the deformation contributions through order $\varepsilon$, reads
\begin{equation*}
\begin{aligned}
H_{\textrm{D}}(\bX,\nabla_{\bX})= &\cfrac{3{\tt i}a_{\textrm{cc}}T_0}{2}\Big((\sigma_y,\sigma_x)\cdot\big(\bL(\bX)\nabla_{XY}\\
&\qquad\qquad+ (\bI_2+\alpha(Z)\bM(\bx))\nabla_{\bx}h(\bx)\partial_Z\big]\Big)\otimes\bI_2\\
  &\qquad\qquad +\lambda_{\textrm{SO}}(\sigma_z\otimes\sigma_z)\Big(1-\cfrac{3}{4}\alpha^2(Z)|\nabla_{\bx}h(\bx)|^2 \\
  & \qquad\qquad +\cfrac{3{\tt i}a_{\textrm{cc}}}{2}\bq_{\textrm{SO}}(\bX)\cdot\nabla_{XY}\Big) \, ,
\end{aligned}
\end{equation*}
where
\begin{eqnarray*}
\bL(\bX)&=&\bI_2+(1+\mu(Z))\bepsilon(\bx)-2\gamma(Z)\bkappa(\bx)
+\alpha(Z)\bM(\bx)\\
&&+\alpha(Z)^2\big(\operatorname{tr}(\bkappa(\bx))\bI_2-\bkappa(\bx)\big),\\
\bq_{\textrm{SO}}(\bX)& =&a_{cc}(\bK_D(\bX)-\bK_0)+\cfrac{\alpha(Z)^2}{4}
\begin{pmatrix}
2\partial_x h(\bx)\partial_y h(\bx)\\
(\partial_x h(\bx))^2-(\partial_y h(\bx))^2
\end{pmatrix} \, .
\end{eqnarray*}
\end{theo}
\noindent{\bf Proof}. Using the hopping expansion and the expressions of $\boldsymbol q_1$ and $\boldsymbol q_2$ obtained in the proof of Prop. \ref{PDPsilicene}, we get, with the derivatives evaluated at $(\bX,\bK_{\textrm{D}}(\bX))$,
\begin{eqnarray*}
\cfrac{2}{3a_{\textrm{cc}}T_0}\partial_{\xi_1}h_{AB}&=&p_y-E_{xy}-\cfrac{1}{2}p_xp_y+{\tt i}\Big(1+p_x+E_{xx}-\cfrac{1}{2}p_y^2\Big)+O(\varepsilon^{3/2}),\\
\cfrac{2}{3a_{\textrm{cc}}T_0}\partial_{\xi_2}h_{AB}&=&-1+p_x-E_{yy}+\cfrac{1}{2}p_x^2+{\tt i}\Big(-p_y+E_{xy}+\cfrac{1}{2}p_xp_y\Big)+O(\varepsilon^{3/2}).
\end{eqnarray*}
Since the nearest-neighbor symbol vanishes at the chosen Dirac point with zero vertical component, the common phase $e^{-2{\tt i}\ell\zeta_Z}$ does not modify its linearization. The material momentum increment $\bxi$ is obtained from the relative ambient covariable $\bzeta$ by the same transformation as above. Writing the off-diagonal matrix as $\operatorname{Re}(h_{AB})\sigma_x-\operatorname{Im}(h_{AB})\sigma_y$, and using
\begin{eqnarray*}
\begin{pmatrix}p_x(\bX)&-p_y(\bX)\\-p_y&-p_x\end{pmatrix}&=&\alpha(Z)\bM(\bx),\\
\cfrac{1}{2}\begin{pmatrix}-p_y^2(\bX)&p_xp_y(\bX)\\p_x(\bX)p_y(\bX)&-p_x^2(\bX)\end{pmatrix}&=&\alpha(Z)^2(\operatorname{tr}(\bkappa(\bx))\bI_2-\bkappa(\bx)),
\end{eqnarray*}
we obtain the kinetic term in the theorem, retaining terms through order $\varepsilon$.

Next, we estimate the spin-orbit part of the symbol. Using $\nu_{m+3}=-\nu_m$ and $\bb_{m+3}=-\bb_m$, it reads $\lambda(\bxi)\sigma_z\otimes\sigma_z$, where
\begin{eqnarray*}
\lambda(\bxi)=-\cfrac{2\lambda_{\textrm{SO}}}{3\sqrt{3}}\sum_{m=1}^3\sin(\bb_m\cdot\bxi).
\end{eqnarray*}
At the pristine Dirac point, $\bb_m\cdot\bK_0=-2\pi/3$ modulo $2\pi$, so that
\begin{eqnarray*}
\lambda(\bK_0)=\lambda_{\textrm{SO}},\qquad \nabla_{\bxi}\lambda(\bK_0)=0,\qquad
\nabla^2_{\bxi}\lambda(\bK_0)=-\cfrac{3}{2}\lambda_{\textrm{SO}}a_{\textrm{cc}}^2\bI_2.
\end{eqnarray*}
Taylor expansion about $\bK_0$, evaluated at $\bK_{\textrm{D}}(\bX)$, gives
\begin{eqnarray*}
\lambda(\bK_{\textrm{D}}(\bX))&=&\lambda_{\textrm{SO}}\left(1-\cfrac{3}{4}|\boldsymbol p(\bX)|^2\right)+O(|\lambda_{\textrm{SO}}|\varepsilon^{3/2}),\\
\nabla_{\bxi}\lambda(\bK_{\textrm{D}}(\bX))
&=&-\cfrac{3}{2}\lambda_{\textrm{SO}}a_{\textrm{cc}}^2(\boldsymbol q_1+\boldsymbol q_2)\\
&&-\cfrac{\lambda_{\textrm{SO}}}{6\sqrt{3}}\sum_{m=1}^3\bb_m(\bb_m\cdot\boldsymbol q_1)^2
+O(|\lambda_{\textrm{SO}}|a_{\textrm{cc}}\varepsilon^{3/2})\\
&=&-\cfrac{3}{2}\lambda_{\textrm{SO}}a_{\textrm{cc}}\bq_{\textrm{SO}}(\bX)
+O(|\lambda_{\textrm{SO}}|a_{\textrm{cc}}\varepsilon^{3/2}) \, ,
\end{eqnarray*}
where $\bq_i$ are defined in \eqref{qi}. The leading vertical component of the ambient momentum gradient of $\lambda(\bxi(\bzeta))$

The leading vertical coefficient of the ambient gradient of $m$ is proportional to $\partial_xh(\bx)p_y-\partial_yh(\bx)p_x=0$, since $\boldsymbol p(\bX)$ is parallel to $\nabla_{\bx}h(\bx)$. Thus the vertical spin-orbit term is of higher order. Quantizing the first-order ambient symbol with $\zeta_J\mapsto-{\tt i}\partial_J$ for $J=X,Y,Z$ gives the stated expression. For $a_{\textrm{cc}}|\bzeta|\ll1$, the hopping expansion and Taylor's formula yield a remainder in the local symbol expansion about the exact center of order
\begin{eqnarray*}
O\left(|\lambda_{\textrm{SO}}|\varepsilon^{3/2}+(|T_0|+|\lambda_{\textrm{SO}}|)\big(a_{\textrm{cc}}\varepsilon^{3/2}|\bzeta|+a_{\textrm{cc}}^2|\bzeta|^2\big)\right).
\end{eqnarray*}
If the truncated center is used, an additional $O(|T_0|\varepsilon^{3/2})$ term is allowed.
This concludes the proof. $\Box$
\begin{rem}
Notice that in the formal limit $\ell=0$, as expected we have $T_0=t_0^\pi$, $\alpha(Z)=0$, and
\begin{eqnarray*}
  \left.
  \begin{array}{lcl}
  \bI_2+(1+\mu(Z))\bepsilon(\bx)-2\gamma(Z)\bkappa(\bx)& = & \bI_2+(1-\beta^\pi(Z))\bepsilon(\bx)\\
  & & +\Big(\beta^\pi(Z)-\cfrac{2(t_0^\sigma-t_0^\pi)}{t_0^\pi}\Big)\bkappa(\bx) \, .
  \end{array}
  \right.
\end{eqnarray*}
Hence the kinetic part reduces to Theo. \ref{theo3}, up to the choice of Pauli pair and the spin identity factor.
\end{rem}

The result is a local symbol expansion in the relative momentum. A position-dependent Dirac point cannot in general be removed by a global scalar unitary transformation.

\section{Conclusion}\label{sec:conclusion}
In this paper, we have presented microlocal methodologies for the derivation of low energy limits of shift operator-based models of 2-D hexagonal materials subjected to local in- and out-of-plane deformations, extending the approach proposed in \cite{jphysA2026} for local in-plane deformations. We first propose a general strategy applicable to any tight-binding model for locally deformed surfaces, which enables the formal derivation of Dirac-like operators. In the second part, in order to obtain explicit expressions for these Dirac operators, we adapt the methodology by approximating the symbols of the tight-binding operators, as functions of the deformation fields. The strength of the approach, which does not rely on the first or second quantization, is its simplicity and flexibility. As an illustration of this methodology, we have derived Dirac-like operators modeling graphene and silicene subjected to local out-of-plane deformations. In future work, we will propose a unified version of the method for 2-D and 3-D materials and will mathematically study the spectrum of the derived Dirac-like operators.

\section*{Author Declarations}
\subsection*{Conflict of Interest}
\textit{[Authors to confirm and insert their conflict-of-interest declaration.]}
\subsection*{Author Contributions}
\textit{[Authors to confirm individual CRediT contributions.]}
\section*{Data Availability}
\textit{[Authors to confirm the applicable data availability statement.]}
\appendix

\section{From Galerkin bond shifts to spatial pullbacks}
\label{app:galerkin_to_spatial_bond_operators}

We give the details of the passage from the discrete nearest-neighbour
Galerkin system to the spatial bond operators used in the main text. The goal
is to represent the discrete connectivity of the deformed lattice by local
pullback operators acting on reconstructed continuum fields. The tight-binding unknowns are the two sequences
\begin{eqnarray*}
c_A=(c_{A,n})_{n\in I_A},
\qquad
c_B=(c_{B,m})_{m\in I_B},
\end{eqnarray*}
where $I_A$ and $I_B$ denote the index sets of the two sublattices. Since
each site of the honeycomb lattice has three bonded nearest neighbours, we
introduce bond-label maps
\begin{eqnarray*}
\rho_i^A:I_A\longrightarrow I_B,
\qquad
\rho_i^B:I_B\longrightarrow I_A,
\qquad
i=1,2,3,
\end{eqnarray*}
According to the reference honeycomb lattice convention introduced in Subsec. \ref{subsec:honeycomb_deformation}, the neighbour maps are explicitly given by
\begin{equation*}
\begin{aligned}
\rho_1^A(n)&=n,\\
\rho_2^A(n)&=n-e_1,\\
\rho_3^A(n)&=n-e_2,
\end{aligned}
\qquad
\begin{aligned}
\rho_1^B(m)&=m,\\
\rho_2^B(m)&=m+e_1,\\
\rho_3^B(m)&=m+e_2 \, .
\end{aligned}
\end{equation*}
Consequently,
\begin{equation*}
\rho_i^B=(\rho_i^A)^{-1}, \qquad i=1,2,3 \, .
\end{equation*}
We denote
\begin{eqnarray*}
\mathcal N_A(n)=\big\{\rho_1^A(n),\rho_2^A(n),\rho_3^A(n)\},\,\,\, \mathcal N_B(m)=\{\rho_1^B(m),\rho_2^B(m),\rho_3^B(m)\big\} \, .
\end{eqnarray*}
Let $e_1=(1,0)$ and $e_2=(0,1)$ denote the canonical basis vectors of $\mathbb Z^2$. 
These maps remain unchanged under deformation since they act on the reference lattice indices rather than on the physical atomic positions. \\
Thus $\rho_i^A(n)$ is the index of the $B$-site connected to the
$A$-site $n$ by the $i$-th bond, while $\rho_i^B(m)$ is the index of
the $A$-site connected to the $B$-site $m$ by the $i$-th bond. We then define the bond-indexed hopping amplitudes by
\begin{eqnarray*}
t^A_{n i}
:=
t_{n,\rho_i^A(n)}, \,\,\,t^B_{m i}:=\overline{t}_{\rho_i^B(m),m} \, .
\end{eqnarray*}
To summarize, the nearest-neighbour Galerkin system can be written as
\begin{align}
	Ec_{A,n}
	&=
	\varepsilon^A_n c_{A,n}
	+
	\sum_{i=1}^3
	t^A_{n i} c_{B,\rho_i^A(n)},
	\qquad n\in I_A,
	\label{eq:bond_galerkin_A}
	\\
	Ec_{B,m}
	&=
	\varepsilon^B_m c_{B,m}
	+
	\sum_{i=1}^3
	t^B_{m i} c_{A,\rho_i^B(m)},
	\qquad m\in I_B.
	\label{eq:bond_galerkin_B}
\end{align}

For each bond label $i$, we define the discrete bond-shift operators
\begin{eqnarray*}
T_i^{A\to B}:\ell^2(X_B^{\mathcal F})\longrightarrow
\ell^2(X_A^{\mathcal F}),
\qquad
\left(T_i^{A\to B}c_B\right)_n
:=
c_{B,\rho_i^A(n)},
\end{eqnarray*}
and
\begin{eqnarray*}
T_i^{B\to A}:\ell^2(X_A^{\mathcal F})\longrightarrow
\ell^2(X_B^{\mathcal F}),
\qquad
\left(T_i^{B\to A}c_A\right)_m
:=
c_{A,\rho_i^B(m)}.
\end{eqnarray*}
Equivalently, their matrix elements are
\begin{eqnarray*}
\left(T_i^{A\to B}\right)_{nm}
=
\delta_{m,\rho_i^A(n)},
\qquad
n\in I_A,\quad m\in I_B,
\end{eqnarray*}
and
\begin{eqnarray*}
\left(T_i^{B\to A}\right)_{mn}
=
\delta_{n,\rho_i^B(m)},
\qquad
m\in I_B,\quad n\in I_A.
\end{eqnarray*}
The Galerkin system therefore becomes
\begin{align}
	Ec_{A,n}
	&=
	\varepsilon^A_n c_{A,n}
	+
	\sum_{i=1}^3
	t^A_{n i}
	\left(T_i^{A\to B}c_B\right)_n,
	\label{eq:discrete_shift_A}
	\\
	Ec_{B,m}
	&=
	\varepsilon^B_m c_{B,m}
	+
	\sum_{i=1}^3
	t^B_{m i}
	\left(T_i^{B\to A}c_A\right)_m.
	\label{eq:discrete_shift_B}
\end{align}
We now pass from lattice sequences to spatial fields on the deformed surface $\Gamma$
\begin{eqnarray*}
\Gamma=\mathcal F(\Omega)\subset\mathbb R^3.
\end{eqnarray*}
Let
\begin{eqnarray*}
R_A:c_A\longmapsto u_A,
\qquad
R_B:c_B\longmapsto u_B
\end{eqnarray*}
be reconstruction operators, where $u_A$ and $u_B$ are fields on $\Gamma$. The assumptions on $R_A$ and $R_B$ are stated in Appendix \ref{app:reconstruction_assumptions}. The discrete bond maps induce maps between neighbouring lattice points:
\begin{eqnarray*}
\Phi_i^{A\to B}(\bR_{A,n})=\bR_{B,\rho_i^A(n)} \, ,
\end{eqnarray*}
and
\begin{eqnarray*}
\Phi_i^{B\to A}(\bR_{B,m}) =\bR_{A,\rho_i^B(m)} \, .
\end{eqnarray*}
The associated spatial bond operators are the pullbacks
\begin{eqnarray*}
\tau_i^{A\to B}:\mathcal X_B(\Gamma)\longrightarrow
\mathcal X_A(\Gamma),
\qquad
\left(\tau_i^{A\to B}u_B\right)(\bX)
=
u_B\!\left(\Phi_i^{A\to B}(\bX)\right),
\end{eqnarray*}
and
\begin{eqnarray*}
\tau_i^{B\to A}:\mathcal X_A(\Gamma)\longrightarrow
\mathcal X_B(\Gamma),
\qquad
\left(\tau_i^{B\to A}u_A\right)(\bX)
=
u_A\!\left(\Phi_i^{B\to A}(\bX)\right),
\end{eqnarray*}
where $\mathcal{X}_{\alpha}(\Gamma)$ ($\alpha=A,B$) is some suitable functional space. 
For a deformed lattice, these operators should not be interpreted as global
translations. They are position-dependent pullbacks associated with the local
bond geometry.

The compatibility between the discrete bond shifts and the spatial pullbacks
is expressed by the estimates
\begin{eqnarray*}
\left\|
R_A T_i^{A\to B}c_B
-
\tau_i^{A\to B}R_B c_B
\right\|_{\mathcal X_A(\Gamma)}
\leq
C a_{\textrm{cc}}^p
\|c_B\|_{\ell_w^2(X_B^{\mathcal F})},
\end{eqnarray*}
and
\begin{eqnarray*}
\left\|
R_B T_i^{B\to A}c_A
-
\tau_i^{B\to A}R_A c_A
\right\|_{\mathcal X_B(\Gamma)}
\leq
C a_{\textrm{cc}}^p
\|c_A\|_{\ell_w^2(X_A^{\mathcal F})},
\end{eqnarray*}
for some order $p\geq1$. Equivalently,
\begin{eqnarray*}
R_A T_i^{A\to B}
=
\tau_i^{A\to B}R_B
+
\mathcal O(a_{\textrm{cc}}^p),
\end{eqnarray*}
and
\begin{eqnarray*}
R_B T_i^{B\to A}
=
\tau_i^{B\to A}R_A
+
\mathcal O(a_{\textrm{cc}}^p),
\end{eqnarray*}
in the corresponding continuum norms.

We also assume that the hopping amplitudes and on-site energies are sampled
from sufficiently regular fields on $\Gamma$:
\begin{eqnarray*}
t_i^A(\bR_{A,n})
=
t^A_{n i},
\qquad
t_i^B(\bR_{B,m})
=
t^B_{m i},
\end{eqnarray*}
and
\begin{eqnarray*}
\varepsilon_A(\bR_{A,n})
=
\varepsilon^A_n,
\qquad
\varepsilon_B(\bR_{B,m})
=
\varepsilon^B_m,
\end{eqnarray*}
up to the same reconstruction accuracy. The reconstructed coefficients are fields defined on the embedded surface $\Gamma$, represented using ambient-space coordinates $\bX \in \Gamma \subset \mathbb{R}^{3}$:
\begin{eqnarray*}
u_{A},u_{B}, t^{A}_{i}, t^{B}_{i}\; : \; \Gamma \longrightarrow \mathbb{C}.
\end{eqnarray*}
\section{Reconstruction of lattice amplitudes}
\label{app:reconstruction_assumptions}

We summarize the reconstruction assumptions used in Appendix \ref{app:galerkin_to_spatial_bond_operators}. These assumptions make precise the passage from lattice amplitudes to continuum fields on the deformed surface $\Gamma$. They are not meant to define a unique interpolation procedure. Rather, they specify the properties required of any admissible reconstruction. Let
\begin{eqnarray*}
c_A=(c_{A,n})_{n\in I_A},
\qquad
c_B=(c_{B,m})_{m\in I_B}
\end{eqnarray*}
be the tight-binding amplitudes. We introduce linear reconstruction operators
\begin{eqnarray*}
R_A:\ell^2_w(X_A^{\mathcal F}) \longrightarrow \mathcal X_A(\Gamma), \qquad R_B:\ell^2_w(X_B^{\mathcal F}) \longrightarrow \mathcal X_B(\Gamma),
\end{eqnarray*}
where $\mathcal X_A(\Gamma)$ and $\mathcal X_B(\Gamma)$ are suitable
function spaces on $\Gamma$, for instance subspaces of $L^2(\Gamma)$ or Sobolev spaces $H^s(\Gamma)$. We write
\begin{eqnarray*}
u_A=R_A c_A,
\qquad
u_B=R_B c_B.
\end{eqnarray*}

The weighted discrete norms are chosen to approximate the surface
$L^2$-norm. We set
\begin{eqnarray*}
\|c_A\|_{\ell^2_w(X_A^{\mathcal F})}^2
=
\sum_{n\in I_A} w_{A,n}|c_{A,n}|^2,
\qquad
\|c_B\|_{\ell^2_w(X_B^{\mathcal F})}^2
=
\sum_{m\in I_B} w_{B,m}|c_{B,m}|^2,
\end{eqnarray*}
where $w_{A,n}>0$ and $w_{B,m}>0$ are local surface-area weights. For a
nearly uniform lattice, these weights are of order $a_{\textrm{cc}}^2$. For a deformed
lattice, they include the local change of surface measure induced by the
deformation. One possible choice is to take $w_{\alpha,n}$ as the area of a
Voronoi cell, or dual cell, associated with the deformed site
$\bR_{\alpha,n}$.

We assume that the reconstructions are uniformly stable. Namely, there exists
a constant $C>0$, independent of the lattice spacing $a$, such that
\begin{eqnarray*}
\|R_A c_A\|_{\mathcal X_A(\Gamma)}
\leq
C\|c_A\|_{\ell^2_w(X_A^{\mathcal F})},
\qquad
\|R_B c_B\|_{\mathcal X_B(\Gamma)}
\leq
C\|c_B\|_{\ell^2_w(X_B^{\mathcal F})}.
\end{eqnarray*}
In particular, when $\mathcal X_\alpha(\Gamma)=L^2(\Gamma)$,
\begin{eqnarray*}
\|u\|_{L^2(\Gamma)}^2
=
\int_\Gamma |u(\bX)|^2\,dS(\bX),
\end{eqnarray*}
where $dS$ is the surface measure. Using the deformation map
\begin{eqnarray*}
\mathcal F:\Omega\subset\mathbb R^2
\longrightarrow
\Gamma\subset\mathbb R^3,
\end{eqnarray*}
one may equivalently pull back the reconstructed fields to the reference
domain:
\begin{eqnarray*}
u_\alpha^\Omega(\bx)
=
u_\alpha(\mathcal F(\bx)),
\qquad
\alpha=A,B.
\end{eqnarray*}
The surface norm then becomes
\begin{eqnarray*}
\|u_\alpha\|_{L^2(\Gamma)}^2
=
\int_\Omega
|u_\alpha^\Omega(\bx)|^2
\sqrt{\det g(\bx)}\,d\bx,
\end{eqnarray*}
where
\begin{eqnarray*}
g_{\mu\nu}(\bx)
=
\partial_\mu\mathcal F(\bx)\cdot
\partial_\nu\mathcal F(\bx)
\end{eqnarray*}
is the metric induced by the embedding. We also assume sampling consistency. Let
\begin{eqnarray*}
S_A:H^s(\Gamma)\longrightarrow \ell^2_w(X_A^{\mathcal F}),
\qquad
S_B:H^s(\Gamma)\longrightarrow \ell^2_w(X_B^{\mathcal F})
\end{eqnarray*}
be sampling operators
\begin{eqnarray*}
(S_A v)_n=v(\bR_{A,n}),
\qquad
(S_B v)_m=v(\bR_{B,m}).
\end{eqnarray*}
Since $\Gamma$ is a two-dimensional surface, we assume $s>1$ to ensure that pointwise evaluation is well defined under the assumed geometric regularity. For sufficiently smooth $v$, we assume that
\begin{eqnarray*}
\|R_A S_A v-v\|_{L^2(\Gamma)}\leq C a_{\textrm{cc}}^p \|v\|_{H^{p+1}(\Gamma)},
\end{eqnarray*}
and
\begin{eqnarray*}
\|R_B S_B v-v\|_{L^2(\Gamma)} \leq C a_{\textrm{cc}}^p \|v\|_{H^{p+1}(\Gamma)},
\end{eqnarray*}
for some $p\geq1$. When derivatives of reconstructed fields are used, we
also assume the corresponding tangential-gradient consistency estimate,
\begin{eqnarray*}
\|\nabla_\Gamma(R_A S_A v)-\nabla_\Gamma v\|_{L^2(\Gamma)}
\leq
C a_{\textrm{cc}}^p \|v\|_{H^{p+1}(\Gamma)},
\end{eqnarray*}
and similarly for $R_B S_B$. Here $\nabla_\Gamma$ denotes the
tangential gradient on $\Gamma$.


Finally, we assume that the reconstruction operators are compatible with the bond-shift operators. More precisely, for each discrete bond-shift operator, we assume that reconstruction and the corresponding continuum pullback commute up to an error of order $a_{\mathrm{cc}}^p$. In particular, for each bond-shift operator $T_i^{A\to B}$, the continuum pullback $\tau_i^{A\to B}$ satisfies
\begin{eqnarray*}
\left\| R_A T_i^{A\to B}c_B-\tau_i^{A\to B}R_B c_B \right\|_{\mathcal X_A(\Gamma)}
\leq C a_{\textrm{cc}}^p\|c_B\|_{\ell_w^2(X_B^{\mathcal F})},
\end{eqnarray*}
and similarly
\begin{eqnarray*} 
\left\|R_B T_i^{B\to A}c_A - \tau_i^{B\to A} R_A c_A\right\|_{\mathcal X_B(\Gamma)} \leq C a_{\textrm{cc}}^p \|c_A\|_{\ell_w^2(X_A^{\mathcal F})}.
\end{eqnarray*}
 We further assume that the reconstruction operators are compatible with multiplication by position-dependent coefficient fields. For a sufficiently regular function $f:\Gamma\longrightarrow\mathbb C$, we define the discrete multiplication operator $M_{\alpha,f}$ by
\begin{equation*}
(M_{\alpha,f}c_\alpha)_n:=f(\bR_{\alpha,n})c_{\alpha,n}.
\end{equation*}
We assume that
\begin{equation*}
\left\|R_\alpha M_{\alpha,f}c_\alpha-fR_\alpha c_\alpha\right\|_{L^2(\Gamma)} \leq C_f a_{\textrm{cc}}^p \|c_\alpha\|_{\ell_w^2(X_\alpha^{\mathcal F})},
\end{equation*}
for $\alpha\in\{A,B\}$, where $C_f>0$ is independent of the lattice spacing. This assumption is imposed for the on-site energies $\varepsilon_\alpha$ and the hopping functions $t_i^\alpha$, $i=1,2,3$.

\section{Proof of Theorem \ref{theo2}}\label{appC}
In the following, we denote by $\bzeta=(\zeta_X,\zeta_Y,\zeta_Z)$ the ambient covariable, subsequently used as the momentum increment relative to $\widetilde{\mathbf{K}}_D(\bX)$ in the Taylor expansion. Setting $g(\bX,\bzeta) = g_x(\bX,\bzeta) \sigma_x + g_y(\bX,\bzeta) \sigma_y = \sigma[H^{(\textrm{a})}_{\textrm{TB}}](\bX,\bzeta)$, where
      \begin{eqnarray*}
          g_x(\boldsymbol{X},\boldsymbol{\zeta}) = \sum_{i=1}^3t^{\pi}_i(\boldsymbol{X})\cos({\widetilde{\boldsymbol{a}}_i(\bx)\cdot\boldsymbol{\zeta}}), \,\,\, g_y(\boldsymbol{X},\boldsymbol{\zeta}) = -\sum_{i=1}^3t^{\pi}_i(\boldsymbol{X})\sin({\widetilde{\boldsymbol{a}}_i(\bx)\cdot\boldsymbol{\zeta}}) \, ,
      \end{eqnarray*}
we expand $g_{\nu}(\bX,\bzeta)$ about $\widetilde{\bK}_{\textrm{D}}(\bX)$, for $\nu=x,y$. In this goal, we set 
\begin{eqnarray*}
  k_{\nu}(\boldsymbol{X},\bzeta) = g_{\nu}(\boldsymbol{X},\widetilde{\boldsymbol{K}}_{\textrm{D}}(\boldsymbol{X})+\boldsymbol{\zeta}) \, .
  \end{eqnarray*}
      We then have
\begin{eqnarray*}
  \left.
  \begin{array}{lcl}
    k(\bX,\bzeta) & = &k_x(\boldsymbol{X},\boldsymbol{\zeta}) \sigma_x + k_y(\boldsymbol{X},\boldsymbol{\zeta}) \sigma_y \\
    & = & \nabla_{\bzeta} k_x(\boldsymbol{X},\boldsymbol{0})\cdot\bzeta \sigma_x + \nabla_{\bzeta}k_y(\boldsymbol{X},\boldsymbol{0})\cdot\bzeta  \sigma_y + O(\varepsilon^2;a_{\textrm{cc}}^2|\bzeta|^2) \\
    & = &
    \left(\begin{array}{cc}
   0  &  \nabla_{\bzeta} k_x(\boldsymbol{X},\boldsymbol{0})\cdot\bzeta -{\tt i}\nabla_{\bzeta}k_y(\boldsymbol{X},\boldsymbol{0})\cdot\bzeta \\
   \nabla_{\bzeta}k_x(\boldsymbol{X},\boldsymbol{0})\cdot\bzeta +{\tt i}\nabla_{\bzeta}k_y(\boldsymbol{X},\boldsymbol{0})\cdot\bzeta   & 0
    \end{array}\right)  \\
    & & + O(\varepsilon^2;a_{\textrm{cc}}^2|\bzeta|^2) \, .
  \end{array}
  \right.
\end{eqnarray*}
Hence 
\begin{eqnarray}\label{kxky}
    \left.
    \begin{array}{lcl}
  k_{x}(\boldsymbol{X},\bzeta)&=&-\sum_{i=1}^3t^{\pi}_i(\boldsymbol{X})\sin{(\widetilde{\boldsymbol{a}}_i(\boldsymbol{x})\cdot \widetilde{\boldsymbol{K}}_{\textrm{D}}(\boldsymbol{X})}){(\widetilde{\boldsymbol{a}}_i(\boldsymbol{x})\cdot\boldsymbol{\zeta})}+O(\varepsilon^2;a_{\textrm{cc}}^2|\bzeta|^2), \\
    k_{y}(\boldsymbol{X},\bzeta)&=&-\sum_{i=1}^3t^{\pi}_i(\boldsymbol{X})\cos{(\widetilde{\boldsymbol{a}}_i(\boldsymbol{x})\cdot \widetilde{\boldsymbol{K}}_{\textrm{D}}(\boldsymbol{X})}){(\widetilde{\boldsymbol{a}}_i(\boldsymbol{x})\cdot\boldsymbol{\zeta})}+O(\varepsilon^2;a_{\textrm{cc}}^2|\bzeta|^2) \, .
      \end{array}
    \right.
\end{eqnarray}%
From the previous determination of the Dirac points, we have
\begin{eqnarray*}
\widetilde{\ba}_i(\bx)\cdot\widetilde{\bK}_{\textrm{D}}(\bX)
&=&\ba_i\cdot\bK_0+\widetilde{\ba}_i\cdot
\widetilde{\bA}_{\textrm{hop}}(\bX)+O(\varepsilon^2) \, .
\end{eqnarray*}
We next set $\gamma_i(\boldsymbol{X})=\widetilde{\boldsymbol{a}}_i\cdot \widetilde{\boldsymbol{A}}_{\textrm{hop}}(\boldsymbol{X})$, and explicitly we have                    
\begin{eqnarray*}
    \left.                                                                      
  \begin{array}{lcl}                                                            
      \gamma_1(\boldsymbol{X})& = &-\beta^{\pi}(Z)\Big({\epsilon}_{xy}(\bx)+\cfrac{1}{2}\partial_xh(\bx)\partial_yh(\bx)\Big),   \\[0.15cm]                    
      \gamma_2(\boldsymbol{X})& = & \cfrac{\sqrt{3}}{4}\beta^{\pi}(Z)\big({\epsilon}_{yy}(\bx)-{\epsilon}_{xx}(\bx)\big)+\cfrac{\sqrt{3}}{8}\beta^{\pi}(Z)\big(\partial_yh(\bx)^2-\partial_xh(\bx)^2\big)\\
      &&+\beta^{\pi}(Z)\Big(\cfrac{1}{2}{\epsilon}_{xy}(\bx)+\cfrac{1}{4}\partial_xh(\bx)\partial_yh(\bx)\Big),  \\[0.15cm]           
      \gamma_3(\boldsymbol{X})& = & -\cfrac{\sqrt{3}}{4}\beta^{\pi}(Z)\big({\epsilon}_{yy}(\bx)-{\epsilon}_{xx}(\bx)\big) -\cfrac{\sqrt{3}}{8}\beta^{\pi}(Z)\big(\partial_yh(\bx)^2-\partial_xh(\bx)^2\big)\\                                                                      
      &&+\beta^{\pi}(Z)\Big(\cfrac{1}{2}{\epsilon}_{xy}(\bx)+\cfrac{1}{4}\partial_xh(\bx)\partial_yh(\bx)\Big) \, .                   
             \end{array}                                                        
    \right.                                                                     
\end{eqnarray*}%

In the following we define $\alpha_i=\cos({\boldsymbol{a}_i\cdot \boldsymbol{K}_0}), \,\,\, \beta_i=\sin({\boldsymbol{a}_i\cdot \boldsymbol{K}_0})$. Explicitly, we have
\begin{align*}
    \left.
    \begin{array}{l}
      \alpha_1 = 1, \,\, \beta_1  = 0 , \alpha_2  = -\cfrac{1}{2}, \,\, \beta_2  =  \cfrac{\sqrt{3}}{2},\,\,   \alpha_3  =  -\cfrac{1}{2}, \,\, \beta_3 =  -\cfrac{\sqrt{3}}{2} \, .
    \end{array}
    \right.
\end{align*}%

Since $\gamma_i(\bX)=O(\varepsilon)$, we get
\begin{eqnarray*}
\sin(\widetilde{\ba}_i(\bx)\cdot\widetilde{\bK}_{\textrm{D}}(\bX))
&=&\beta_i+\alpha_i\gamma_i(\bX)+O(\varepsilon^2),\\
\cos(\widetilde{\ba}_i(\bx)\cdot\widetilde{\bK}_{\textrm{D}}(\bX))
&=&\alpha_i-\beta_i\gamma_i(\bX)+O(\varepsilon^2) \, .
\end{eqnarray*}
Consequently,
\begin{eqnarray}\label{4.35}
k_x(\bX,\bzeta)&=&-\sum_{i=1}^3t_i^\pi(\bX)(\beta_i+\alpha_i\gamma_i(\bX))
\widetilde{\ba}_i(\bx)\cdot\bzeta
+O(\varepsilon^2;a_{\textrm{cc}}^2|\bzeta|^2),\\
k_y(\bX,\bzeta)&=&-\sum_{i=1}^3t_i^\pi(\bX)(\alpha_i-\beta_i\gamma_i(\bX))
\widetilde{\ba}_i(\bx)\cdot\bzeta
+O(\varepsilon^2;a_{\textrm{cc}}^2|\bzeta|^2) \, .
\end{eqnarray}
Let us now evaluate  $t^{\pi}_i(\boldsymbol{X})$. We get for $i=1,2,3$
\begin{eqnarray*}
                  \left.
    \begin{array}{lcl}
      t^{\pi}_1(\boldsymbol{X})& = & t^{\pi}_0\Big(1-\beta^{\pi}(Z)\epsilon_{xx}(\boldsymbol{x}) - \cfrac{\beta^{\pi}(Z)}{2}\partial_xh(\bx)^2\Big) + O(\varepsilon^2), \\[0.15cm]
      t^{\pi}_2(\boldsymbol{X})& = & t^{\pi}_0\Big(1-\cfrac{\beta^{\pi}(Z)}{4}\epsilon_{xx}(\boldsymbol{x}) +\cfrac{\sqrt{3}\beta^{\pi}(Z)}{2}\epsilon_{xy}(\boldsymbol{x}) -\cfrac{3\beta^{\pi}(Z)}{4}\epsilon_{yy}(\boldsymbol{x}) \\
      & & -\cfrac{\beta^{\pi}(Z)}{8}\Big(\partial_xh(\bx)^2-2\sqrt{3}\partial_xh(\bx)\partial_yh(\bx)+3\partial_yh(\bx)^2\Big)\Big) + O(\varepsilon^2), \\[0.15cm]
      t^{\pi}_3(\boldsymbol{X})& = & t^{\pi}_0\Big(1-\cfrac{\beta^{\pi}(Z)}{4}\epsilon_{xx}(\boldsymbol{x}) -\cfrac{\sqrt{3}\beta^{\pi}(Z)}{2}\epsilon_{xy}(\boldsymbol{x})-\cfrac{3\beta^{\pi}(Z)}{4}\epsilon_{yy}(\boldsymbol{x}) \\
      & & - \cfrac{\beta^{\pi}(Z)}{8}\Big(\partial_xh(\bx)^2+2\sqrt{3}\partial_xh(\bx)\partial_yh(\bx) +3\partial_yh(\bx)^2\Big)\Big) + O(\varepsilon^2) \, .
                           \end{array}
    \right.
\end{eqnarray*}%

In the following computations, we denote by $t_i(\bX)=t_i^\pi(\bX)/t_0^\pi$ the normalized hopping parameters.
Next we evaluate $\widetilde{\boldsymbol{a}}_i(\boldsymbol{x})\cdot\boldsymbol{\zeta}$. Next, for $i=1,2,3$ we get
\begin{eqnarray*}
                    \left.
    \begin{array}{lcl}
      \widetilde{\boldsymbol{a}}_1(\boldsymbol{x})\cdot\boldsymbol{\zeta}& = & (1+\epsilon_{xx}(\boldsymbol{x}))a_{\textrm{cc}}\zeta_X+\epsilon_{yx}(\bx)a_{\textrm{cc}}\zeta_Y  + \partial_xh(\bx)a_{\textrm{cc}} \zeta_Z , \\
      \widetilde{\boldsymbol{a}}_2(\boldsymbol{x})\cdot\boldsymbol{\zeta}& = & \Big(-\cfrac{a_{\textrm{cc}}}{2}(1+\epsilon_{xx}(\boldsymbol{x}))+\cfrac{\sqrt{3}}{2}a_{\textrm{cc}}\epsilon_{xy}(\boldsymbol{x})\Big)\zeta_X \\
      & & +\Big(-\cfrac{a_{\textrm{cc}}}{2}\epsilon_{yx}(\boldsymbol{x})+\cfrac{\sqrt{3}}{2}a_{\textrm{cc}}(1+\epsilon_{yy}(\boldsymbol{x}))\Big)\zeta_Y \\
      & & + \cfrac{a_{\textrm{cc}}}{2}\Big(-\partial_xh(\bx)+\sqrt{3}\partial_yh(\bx)\Big)\zeta_Z,\\
      \widetilde{\boldsymbol{a}}_3(\boldsymbol{x})\cdot\boldsymbol{\zeta}& = & \Big(-\cfrac{a_{\textrm{cc}}}{2}(1+\epsilon_{xx}(\boldsymbol{x}))-\cfrac{\sqrt{3}}{2}a_{\textrm{cc}}\epsilon_{xy}(\boldsymbol{x})\Big)\zeta_X \\
      & & +\Big(-\cfrac{a_{\textrm{cc}}}{2}\epsilon_{yx}(\boldsymbol{x})-\cfrac{\sqrt{3}}{2}a_{\textrm{cc}}(1+\epsilon_{yy}(\boldsymbol{x}))\Big)\zeta_Y \\
      & & -\cfrac{a_{\textrm{cc}}}{2}\Big(\partial_xh(\bx)+\sqrt{3}\partial_yh(\bx)\Big)\zeta_Z \, .
\end{array}
    \right.
\end{eqnarray*}%

Let us now evaluate explicitly $k_{\nu}(\boldsymbol{X},\boldsymbol{\zeta})$ for $\nu=x,y$
\begin{eqnarray*}
                      \left.
    \begin{array}{lcl}
      k_{x}(\boldsymbol{X},\bzeta)& =&-\sum_{i=1}^3t^{\pi}_i(\boldsymbol{X})(\beta_i+\alpha_i\gamma_i(\boldsymbol{X}))\widetilde{\boldsymbol{a}}_i(\boldsymbol{x})\cdot\boldsymbol{\zeta} + O(\varepsilon^2;a_{\textrm{cc}}^2|\bzeta|^2) \, .
      \end{array}
    \right.
\end{eqnarray*}
Setting $k^{(n)}_x(\bX) = t_n^\pi(\bX)(\beta_n+\alpha_n\gamma_n(\bX))\widetilde{\boldsymbol{a}}_n(\boldsymbol{x})\cdot\boldsymbol{\zeta}$, after long computations and recalling that $\|\nabla h\|_{\infty}=O(\varepsilon^{1/2})$, we have
\begin{eqnarray*}
                      \left.
                      \begin{array}{lcl}
                        (t^{\pi}_0a_{\textrm{cc}})^{-1}k_x^{(1)}(\bX) & = & \gamma_1(\bX)\zeta_X +O(\varepsilon^{3/2}|\bzeta|), \\
                        (t^{\pi}_0a_{\textrm{cc}})^{-1}k_x^{(2)}(\bX)  & = & \Big(-\cfrac{\sqrt{3}}{4}t_2(\bX) - \cfrac{\sqrt{3}}{4}(\epsilon_{xx}(\bx) - \sqrt{3}\epsilon_{xy}(\bx)) + \cfrac{1}{4}\gamma_2(\bX) \Big)\zeta_X  \\
                        & & + \Big(\cfrac{3}{4}t_2(\bX) -\cfrac{\sqrt{3}}{4}(\epsilon_{xy}(\bx) - \sqrt{3}\epsilon_{yy}(\bx)) - \cfrac{\sqrt{3}}{4}\gamma_2(\bX) \Big)\zeta_Y\\
                        & & -\cfrac{\sqrt{3}}{4}\big(\partial_xh(\bx) - \sqrt{3}\partial_yh(\bx)\big)\zeta_Z +O(\varepsilon^{3/2}|\bzeta|),  \\
                               (t^{\pi}_0a_{\textrm{cc}})^{-1}k_x^{(3)}(\bX)  & = & \Big(\cfrac{\sqrt{3}}{4}t_3(\bX)  + \cfrac{\sqrt{3}}{4}(\epsilon_{xx}(\bx) + \sqrt{3}\epsilon_{xy}(\bx)) + \cfrac{1}{4}\gamma_3(\bX) \Big)\zeta_X  \\
                        & & + \Big(\cfrac{3}{4}t_3(\bX) +\cfrac{\sqrt{3}}{4}(\epsilon_{xy}(\bx) + \sqrt{3}\epsilon_{yy}(\bx)) + \cfrac{\sqrt{3}}{4}\gamma_3(\bX) \Big)\zeta_Y \\
                        & & +\cfrac{\sqrt{3}}{4}\big(\partial_xh(\bx) + \sqrt{3}\partial_yh(\bx)\big)\zeta_Z   +O(\varepsilon^{3/2}|\bzeta|)                 \, .                        
       \end{array}
    \right.                       
\end{eqnarray*}
Then summing
\begin{eqnarray*}
\begin{adjustbox}{max width=0.97\linewidth} $\displaystyle
                      \left.
                      \begin{array}{lcl}
                        -(t^{\pi}_0a_{\textrm{cc}})^{-1}k_{x}(\boldsymbol{X},\bzeta) & = & \Big(\cfrac{3}{2}\epsilon_{xy}(\bx) + \cfrac{\sqrt{3}}{4}(t_3(\bX)-t_2(\bX))+ \cfrac{1}{4}(\gamma_2(\bX)+\gamma_3(\bX))+\gamma_1(\bX) \Big)\zeta_X \\
                        & & + \Big(\cfrac{3}{2}\epsilon_{yy}(\bx) + \cfrac{3}{4}(t_3(\bX)+t_2(\bX))+ \cfrac{\sqrt{3}}{4}(\gamma_3(\bX)-\gamma_2(\bX))\Big)\zeta_Y \\
                        & & + \cfrac{3}{2}\partial_yh(\bx)\zeta_Z +O(a_{\textrm{cc}}^{-1}\varepsilon^2;\varepsilon^{3/2}|\bzeta|;a_{\textrm{cc}}|\bzeta|^2) \, .
       \end{array}
    \right.                       
$\end{adjustbox}
\end{eqnarray*}
This leads to
\begin{eqnarray*}
\begin{adjustbox}{max width=0.97\linewidth} $\displaystyle
                        \left.
    \begin{array}{lcl}
      k_{x}(\bX,\bzeta) & = &-\cfrac{3}{2}t^{\pi}_0a_{\textrm{cc}}\Big( \Big(1+(1-\beta^{\pi}(Z))\epsilon_{yy}(\boldsymbol{x}) - \cfrac{1}{2}\beta^{\pi}(Z)\partial_yh(\bx)^2 \Big)\zeta_Y\\
       &  &+ \Big((1-\beta^{\pi}(Z))\epsilon_{xy}(\boldsymbol{x}) -\cfrac{1}{2}\beta^{\pi}(Z)\partial_xh(\bx)\partial_yh(\bx)\Big) \zeta_X  +\partial_yh(\bx)\zeta_Z  \Big)+O(\varepsilon^2+a_{\textrm{cc}}\varepsilon^{3/2}|\bzeta|;a_{\textrm{cc}}^2|\bzeta|^2) \, .
           \end{array}
    \right.
$\end{adjustbox}
\end{eqnarray*}%
Similarly, in order to evaluate $k_y$, we denote
\[
k^{(n)}_y(\bX) = t_n^\pi(\bX)(\alpha_n-\beta_n\gamma_n(\bX))
\widetilde{\boldsymbol{a}}_n(\boldsymbol{x})\cdot\boldsymbol{\zeta},
\]
we get

\begin{eqnarray*}
\begin{adjustbox}{max width=0.97\linewidth} $\displaystyle
                      \left.
    \begin{array}{lcl}
      (t^{\pi}_0a_{\textrm{cc}})^{-1}k_y^{(1)}(\bX) & = &  \Big( 1 + (1-\beta^{\pi}(Z))\epsilon_{xx}(\bx) - \cfrac{\beta^{\pi}(Z)}{2}\partial_xh(\bx)^2\Big)\zeta_X + \epsilon_{xy}(\bx)\zeta_Y + \partial_xh(\bx)\zeta_Z \\
      & & +O(\varepsilon^{3/2}|\bzeta|),\\
      (t^{\pi}_0a_{\textrm{cc}})^{-1}k_y^{(2)}(\bX) & = & \cfrac{1}{4}\Big(t_2(\bX) + \sqrt{3}\gamma_2(\bX)+(\epsilon_{xx}(\bx)-\sqrt{3}\epsilon_{xy}(\bx))\Big)\zeta_X \\
      & & + \cfrac{1}{4}\Big(-\sqrt{3}t_2(\bX) - 3\gamma_2(\bX) + (\epsilon_{xy}(\bx)-\sqrt{3}\epsilon_{yy}(\bx))\Big)\zeta_Y \\
      & & + \cfrac{1}{4}\big(\partial_xh(\bx) -\sqrt{3}\partial_yh(\bx)\big)\zeta_Z +O(\varepsilon^{3/2}|\bzeta|), \\
      (t^{\pi}_0a_{\textrm{cc}})^{-1}k_y^{(3)}(\bX) & = & \cfrac{1}{4}\Big(t_3(\bX) - \sqrt{3}\gamma_3(\bX)+(\epsilon_{xx}(\bx)+\sqrt{3}\epsilon_{xy}(\bx))\Big)\zeta_X \\
      & & + \cfrac{1}{4}\Big(\sqrt{3}t_3(\bX) - 3\gamma_3(\bX) + (\epsilon_{xy}(\bx)+\sqrt{3}\epsilon_{yy}(\bx))\Big)\zeta_Y \\
      & & + \cfrac{1}{4}\big(\partial_xh(\bx) +\sqrt{3}\partial_yh(\bx)\big)\zeta_Z  +O(\varepsilon^{3/2}|\bzeta|)\, .
      \end{array}
    \right.
$\end{adjustbox}
\end{eqnarray*}%

Then
\begin{eqnarray*}
                      \left.
                      \begin{array}{lcl}
                        -(t^{\pi}_0a_{\textrm{cc}})^{-1}k_{y}(\boldsymbol{X},\bzeta) & = & \Big(1 + \big(\cfrac{3}{2}-\beta^{\pi}(Z)\big)\epsilon_{xx}(\bx) - \cfrac{1}{2}\beta^{\pi}(Z)\partial_xh(\bx)^2 + \cfrac{1}{4}(t_2(\bX)+t_3(\bX)) \\
                        & & + \cfrac{\sqrt{3}}{4}(\gamma_2(\bX)-\gamma_3(\bX))\Big)\zeta_X \\
                        & & + \Big(\cfrac{3}{2}\epsilon_{xy}(\bx) +\cfrac{\sqrt{3}}{4}(t_3(\bX)-t_2(\bX)) -\cfrac{3}{4}(\gamma_2(\bX)+\gamma_3(\bX)) \Big)\zeta_Y \\
                        & & + \cfrac{3}{2}\partial_xh(\bx)\zeta_Z +O(a_{\textrm{cc}}^{-1}\varepsilon^2;\varepsilon^{3/2}|\bzeta|;a_{\textrm{cc}}|\bzeta|^2) \, .
       \end{array}
    \right.
\end{eqnarray*}

This leads to
\begin{eqnarray*}
\begin{adjustbox}{max width=0.97\linewidth} $\displaystyle
                        \left.
    \begin{array}{lcl}
      k_{y}(\bX,\bzeta) & = & -\cfrac{3}{2}t^{\pi}_0a_{\textrm{cc}}\Big( \Big(1+(1-\beta^{\pi}(Z))\epsilon_{xx}(\boldsymbol{x}) - \cfrac{1}{2}\beta^{\pi}(Z)\partial_xh(\bx)^2\Big)\zeta_X \\
      & & + \Big((1-\beta^{\pi}(Z))\epsilon_{xy}(\boldsymbol{x}) -\cfrac{1}{2}\beta^{\pi}(Z)\partial_xh(\bx)\partial_yh(\bx)\Big) \zeta_Y  +\partial_xh(\bx)\zeta_Z  \Big)+O(\varepsilon^2;a_{\textrm{cc}}\varepsilon^{3/2}|\bzeta|;a_{\textrm{cc}}^2|\bzeta|^2) \, .
           \end{array}
    \right.
$\end{adjustbox}
\end{eqnarray*}%
We deduce a symbol corresponding to a Dirac-like operator
\begin{eqnarray*}
\begin{adjustbox}{max width=0.97\linewidth} $\displaystyle
  \left.
  \begin{array}{lcl}
    \sigma[H^{(\textrm{a})}_{\textrm{TB}}](\bX,\widetilde{\bK}_{\textrm{D}}(\bX) + \boldsymbol{\zeta}) &=& k_{x}(\bX,\boldsymbol{\zeta})\sigma_{x} +  k_{y}(\bX,\boldsymbol{\zeta})\sigma_{y} \\
    & = & -\cfrac{3}{2}t^{\pi}_0a_{\textrm{cc}}\Big( \Big(1+(1-\beta^{\pi}(Z))\epsilon_{yy}(\boldsymbol{x}) - \cfrac{1}{2}\beta^{\pi}(Z)\partial_yh(\bx)^2 \Big)\zeta_Y\\
       &  &+ \Big((1-\beta^{\pi}(Z))\epsilon_{xy}(\boldsymbol{x}) -\cfrac{1}{2}\beta^{\pi}(Z)\partial_xh(\bx)\partial_yh(\bx)\Big) \zeta_X +\partial_yh(\bx)\zeta_Z  \Big)\sigma_x \\
    & & -\cfrac{3}{2}t^{\pi}_0a_{\textrm{cc}}\Big( \Big(1+(1-\beta^{\pi}(Z))\epsilon_{xx}(\boldsymbol{x}) - \cfrac{1}{2}\beta^{\pi}(Z)\partial_xh(\bx)^2\Big)\zeta_X \\
    & & + \Big((1-\beta^{\pi}(Z))\epsilon_{xy}(\boldsymbol{x}) -\cfrac{1}{2}\beta^{\pi}(Z)\partial_xh(\bx)\partial_yh(\bx)\Big) \zeta_Y  +\partial_xh(\bx)\zeta_Z  \Big)\sigma_y\\
     & & +O(\varepsilon^2;a_{\textrm{cc}}\varepsilon^{3/2}|\bzeta|;a_{\textrm{cc}}^2|\bzeta|^2)\, .
  \end{array}
  \right.
$\end{adjustbox}
\end{eqnarray*}%
In order to obtain a more convenient structure of the operator, we introduce $U\in SU(2)$ defined by
\begin{eqnarray}\label{SU2}
  U = -\cfrac{{\tt i}}{\sqrt{2}}(\sigma_x + \sigma_y) \, ,
\end{eqnarray}
and which satisfies $U\sigma_x U^{\dagger}=\sigma_y$ and $U\sigma_y U^{\dagger}=\sigma_x$. Quantizing the linearized relative-momentum symbol in the Kohn--Nirenberg convention, with $\zeta_J\mapsto- {\tt i}\partial_J$ for $J=X,Y,Z$, defines a first-order Dirac-like operator. Such a constant unitary transformation allows us to define a unitarily equivalent representation of this operator. By abuse of notation, we denote again $UH_{\textrm{D}} U^{\dagger}$ by $H_{\textrm{D}}$, then
\begin{eqnarray*}%
  \left.
  \begin{array}{lcl}
    H_{\textrm{D}} &=&{\tt i}\cfrac{3}{2}t^{\pi}_0a_{\textrm{cc}}\Big[\Big((1+(1-\beta^{\pi}(Z))\epsilon_{xx}(\boldsymbol{x}))\partial_X
    - \cfrac{1}{2}\beta^{\pi}(Z)\partial_xh(\bx)^2\partial_X\\
    & & +(1-\beta^{\pi}(Z))\epsilon_{xy}(\boldsymbol{x})\partial_Y
    - \cfrac{1}{2}\beta^{\pi}(Z)\partial_xh(\bx)\partial_yh(\bx)\partial_Y
    + \partial_xh(\bx)\partial_Z  \Big)\sigma_x \\
    & & +\Big((1+(1-\beta^{\pi}(Z))\epsilon_{yy}(\boldsymbol{x}))\partial_Y
    - \cfrac{1}{2}\beta^{\pi}(Z)\partial_yh(\bx)^2\partial_Y \\
    & & +(1-\beta^{\pi}(Z))\epsilon_{xy}(\boldsymbol{x})\partial_X
    - \cfrac{1}{2}\beta^{\pi}(Z)\partial_xh(\bx)\partial_yh(\bx)\partial_X
    + \partial_yh(\bx)\partial_Z \Big)\sigma_y\Big] \,\,\, + \textrm{H.O.T.} \, .
      \end{array}
  \right.
\end{eqnarray*}
This concludes the proof. $\Box$

\bibliographystyle{aipnum4-2}
\bibliography{refs}

@article{CMGoringe_1997,
  author  = {Goringe, C. M. and Bowler, D. R. and Hern{\'a}ndez, E.},
  title   = {Tight-binding modelling of materials},
  journal = {Reports on Progress in Physics},
  volume  = {60},
  number  = {12},
  pages   = {1447--1512},
  year    = {1997},
  doi     = {10.1088/0034-4885/60/12/001}
}

@article{novoselov2005two,
  author  = {Novoselov, K. S. and Geim, A. K. and Morozov, S. V. and Jiang, D. and Katsnelson, M. I. and Grigorieva, I. V. and Dubonos, S. V. and Firsov, A. A.},
  title   = {Two-dimensional gas of massless Dirac fermions in graphene},
  journal = {Nature},
  volume  = {438},
  number  = {7065},
  pages   = {197--200},
  year    = {2005},
  doi     = {10.1038/nature04233}
}

@article{fefferman2014wave,
  author  = {Fefferman, C. L. and Weinstein, M. I.},
  title   = {Wave packets in honeycomb structures and two-dimensional Dirac equations},
  journal = {Communications in Mathematical Physics},
  volume  = {326},
  number  = {1},
  pages   = {251--286},
  year    = {2014},
  doi     = {10.1007/s00220-013-1847-2}
}

@article{PhysRevB.74.155426,
  author  = {Huertas-Hernando, D. and Guinea, F. and Brataas, A.},
  title   = {Spin-orbit coupling in curved graphene, fullerenes, nanotubes, and nanotube caps},
  journal = {Physical Review B},
  volume  = {74}, 
  number  = {15},
  pages   = {155426},
  year    = {2006},
  doi     = {10.1103/PhysRevB.74.155426}
}

@article{PhysRevB.83.075406,
  author  = {L{\'o}pez-Sancho, M. P. and Mu{\~n}oz, M. C.},
  title   = {Intrinsic spin-orbit interactions in flat and curved graphene nanoribbons},
  journal = {Physical Review B},
  volume  = {83},
  number  = {7},
  pages   = {075406},
  year    = {2011},
  doi     = {10.1103/PhysRevB.83.075406}
}

@article{Bena2009remarks,
	doi = {10.1088/1367-2630/11/9/095003},
	url = {https://doi.org/10.1088%2F1367-2630%2F11%2F9%2F095003},
	year = 2009,
	month = {sep},
	publisher = {{IOP} Publishing},
	volume = {11},
	number = {9},
	pages = {095003},
	author = {C. Bena and G. Montambaux},
	title = {Remarks on the tight-binding model of graphene},
	journal = {New Journal of Physics}
}

@article{hop1,
  title={The Band Theory of Graphite},
  author={Wallace, P. R.},
  journal={Physical Review},
  volume={71},
  pages={622--634},
  year={1947}
}

@article{hop2,
  title={Physical Properties of Carbon Nanotubes},
  author={Saito, R. and Dresselhaus, G. and Dresselhaus, M. S.},
  journal={Imperial College Press},
  year={1998}
}

@article{Garrigue2026,
  title   = {Some effective operators for graphene monolayer superlattices, from variational perturbation theory},
  author  = {Garrigue, L.},
  journal = {arXiv preprint arXiv:2602.19185},
  year    = {2026},
  month   = feb,
  eprint  = {2602.19185},
  archivePrefix = {arXiv},
  primaryClass  = {math-ph},
  url     = {https://arxiv.org/abs/2602.19185}
}

@misc{LiWeinstein2026PseudoMagnetism,
  title        = {Pseudo-magnetism in a strained discrete honeycomb lattice},
  author       = {Li, X. and Weinstein, M. I.},
  year         = {2026},
  eprint       = {2603.27503},
  archivePrefix = {arXiv},
  primaryClass = {math-ph},
  url          = {https://arxiv.org/abs/2603.27503},
  note         = {arXiv preprint}
}

@article{bal2,
  title   = {Macroscopic approximation of tight-binding models near spectral degeneracies and validity for wave packet propagation},
  author  = {Bal, G. and Cazeaux, P. and Massatt, D. and Quinn, S.},
  journal = {arXiv preprint arXiv:2602.08073},
  year    = {2026},
  eprint  = {2602.08073},
  archivePrefix = {arXiv},
  primaryClass  = {cond-mat.mes-hall},
  url     = {https://arxiv.org/abs/2602.08073}
}

@article{sili1,
  title={Low-energy effective Hamiltonian involving spin-orbit coupling in silicene and two-dimensional germanium and tin},
  author={Liu, C.-C. and Jiang, H. and Yao, Y.},
  journal={Physical Review B},
  volume={84},
  number={19},
  pages={195430},
  year={2011},
  publisher={APS}
}

@article{sili2,
  title={Density-functional and tight-binding theory of silicene and silicane: prediction, synthesis, and application},
  author={Z\'olyomi, V. and Drummond, N. D. and Wallbank, J. R. and Fal'ko, V. I.},
  journal={2D Materials},
  volume={1},
  pages={011005},
  year={2014},
  publisher={IOP Publishing}
}

@article{hop3,
  title={Tight-binding description of graphene},
  author={Reich, S. and Maultzsch, J. and Thomsen, C. and Ordej\'on, P.},
  journal={Physical Review B},
  volume={66},
  pages={035412},
  year={2002},
  publisher={APS}
}

@article{sili3,
  title={Density-functional and tight-binding theory of silicene and silicane: prediction, synthesis, and application},
  author={Z\'olyomi, Viktor and Drummond, N. D. and Wallbank, J. R. and Fal'ko, Vladimir I.},
  journal={2D Materials},
  volume={1},
  pages={011005},
  year={2014},
  publisher={IOP Publishing}
}

@article{hop,
  title={Tight-binding description of graphene},
  author={Reich, S. and Maultzsch, J. and Thomsen, C. and Ordej\'on, P.},
  journal={Physical Review B},
  volume={66},
  pages={035412},
  year={2002},
  publisher={APS}
}

@book{treves1,
author = {Treves, F.},
title = {Introduction to Pseudodifferential and Fourier Integral Operators, Volume 1: Pseudodifferential Operators},
year = {1980},
publisher = {Plenum Press},
address = {New York},
series = {University Series in Mathematics},
isbn = {978-0306404030}
}

@book{treves2,
author = {Treves, F.},
title = {Introduction to Pseudodifferential and Fourier Integral Operators, Volume 2: Fourier Integral Operators},
year = {1981},
publisher = {Plenum Press},
address = {New York},
series = {University Series in Mathematics},
isbn = {978-0306404047}
}

@article{SlaterKoster1954,
  author  = {Slater, J. C. and Koster, G. F.},
  title   = {Simplified LCAO Method for the Periodic Potential Problem},
  journal = {Phys. Rev.},
  volume  = {94},
  pages   = {1498--1524},
  year    = {1954}
}

@Article{jphysA2026,
  author = 	 {Lorin, E and Tian, S. and Howl, N.},
  title = 	 {Simple and accurate microlocal derivation of low energy {D}irac operators for locally deformed graphene},
  journal = 	 {Accepted in J. Phys. A},
  year = 	 {2026},
  OPTkey = 	 {},
  OPTvolume = 	 {},
  OPTnumber = 	 {},
  OPTpages = 	 {},
  OPTmonth = 	 {},
  OPTnote = 	 {},
  OPTannote = 	 {}
}

@article{BotelloMendez2018TightBindingGraphene,
  author       = {Botello‐Mendez, A. R. and Obeso‐Jureidini, J. C. and Naumis, G. G.},
  title        = {Toward an Accurate Tight‐Binding Model of Graphene's Electronic Properties under Strain},
  journal      = {The Journal of Physical Chemistry C},
  volume       = {122},
  number       = {27},
  pages        = {15753--15760},
  year         = {2018},
  doi          = {10.1021/acs.jpcc.8b04502}
}

@book {bal,
    AUTHOR = {Bal, G.},
     TITLE = {Lecture Notes on Topological Insulators},
 PUBLISHER = {Universty of Chicago},
      YEAR = {2024},
}

@article{naumis,
	title = {Generalizing the Fermi velocity of strained graphene from uniform to nonuniform strain},
	journal = {Physics Letters A},
	volume = {379},
	number = {40},
	pages = {2645-2651},
	year = {2015},
	issn = {0375-9601},
	doi = {https://doi.org/10.1016/j.physleta.2015.05.039},
	url = {https://www.sciencedirect.com/science/article/pii/S0375960115005149},
	author = {M. Oliva-Leyva and Gerardo G. Naumis}
}

@article{strainstronics1,
	author ={Si, C. and Sun, Z. and Liu, F.},
	title  ={Strain engineering of graphene: a review},
	journal  ={Nanoscale},
	year  ={2016},
	volume  ={8},
	issue  ={6},
	pages  ={3207-3217},
	publisher  ={The Royal Society of Chemistry},
	doi  ={10.1039/C5NR07755A},
	url  ={http://dx.doi.org/10.1039/C5NR07755A}
}

@article{naumis2,
	title = {Understanding electron behavior in strained graphene as a reciprocal space distortion},
	author = {Oliva-Leyva, M. and Naumis, Gerardo G.},
	journal = {Phys. Rev. B},
	volume = {88},
	issue = {8},
	pages = {085430},
	numpages = {7},
	year = {2013},
	month = {Aug},
	publisher = {American Physical Society},
	doi = {10.1103/PhysRevB.88.085430},
	url = {https://link.aps.org/doi/10.1103/PhysRevB.88.085430}
}

@article{naumis3,
	doi = {10.1088/1361-6633/aa74ef},
	url = {https://doi.org/10.1088%2F1361-6633%2Faa74ef},
	year = 2017,
	month = {aug},
	publisher = {{IOP} Publishing},
	volume = {80},
	number = {9},
	pages = {096501},
	author = {G. G. Naumis and S. Barraza-Lopez and M. Oliva-Leyva and H. Terrones},
	title = {Electronic and optical properties of strained graphene and other strained 2D materials: a review},
	journal = {Reports on Progress in Physics}
}

@article{graphene2,
	title = {Space Dependent Fermi Velocity in Strained Graphene},
	author = {de Juan, F. and Sturla, M. and Vozmediano, M. A. H.},
	journal = {Phys. Rev. Lett.},
	volume = {108},
	issue = {22},
	pages = {227205},
	numpages = {5},
	year = {2012},
	month = {May},
	publisher = {American Physical Society},
	doi = {10.1103/PhysRevLett.108.227205},
	url = {https://link.aps.org/doi/10.1103/PhysRevLett.108.227205}
}

@article{graphene3,
	title = {The electronic properties of graphene},
	author = {Castro Neto, A. H. and Guinea, F. and Peres, N. M. R. and Novoselov, K. S. and Geim, A. K.},
	journal = {Rev. Mod. Phys.},
	volume = {81},
	issue = {1},
	pages = {109--162},
	numpages = {0},
	year = {2009},
	month = {Jan},
	publisher = {American Physical Society},
	doi = {10.1103/RevModPhys.81.109},
	url = {https://link.aps.org/doi/10.1103/RevModPhys.81.109}
}

@article{graphene4,
	title = {Generating quantizing pseudomagnetic fields by bending graphene ribbons},
	author = {Guinea, F. and Geim, A. K. and Katsnelson, M. I. and Novoselov, K. S.},
	journal = {Phys. Rev. B},
	volume = {81},
	issue = {3},
	pages = {035408},
	numpages = {5},
	year = {2010},
	month = {Jan},
	publisher = {American Physical Society},
	doi = {10.1103/PhysRevB.81.035408},
	url = {https://link.aps.org/doi/10.1103/PhysRevB.81.035408}
}

@book {nir,
    AUTHOR = {Nirenberg, L.},
     TITLE = {Lectures on Linear Partial Differential Equations},
 PUBLISHER = {American Mathematical Society},
   ADDRESS = {Providence, R.I.},
      YEAR = {1973},
  MRNUMBER = {0450755 (56 \#9048)},
MRREVIEWER = {Ju. V. Egorov},
}

@book {hor1,
    AUTHOR = {H{\"o}rmander, L.},
     TITLE = {Linear Partial Differential Operators},
 PUBLISHER = {Springer Verlag},
   ADDRESS = {Berlin},
      YEAR = {1976},
     PAGES = {vii+285},
   MRCLASS = {35-XX (46FXX)},
  MRNUMBER = {0404822 (53 \#8622)},
}

@book {gerard,
    AUTHOR = {Alinhac, S. and G{\'e}rard, P.},
     TITLE = {Pseudo-differential operators and the {N}ash-{M}oser theorem},
    SERIES = {Graduate Studies in Mathematics},
    VOLUME = {82},
      NOTE = {Translated from the 1991 French original by Stephen S. Wilson},
 PUBLISHER = {American Mathematical Society},
   ADDRESS = {Providence, RI},
      YEAR = {2007},
     PAGES = {viii+168},
      ISBN = {978-0-8218-3454-1},
   MRCLASS = {35-01 (35S05 58J40)},
  MRNUMBER = {2304160 (2007m:35001)},
}

@book {hor2,
    AUTHOR = {H{\"o}rmander, L.},
     TITLE = {The Analysis of Linear Partial Differential Operators. {III}},
    SERIES = {Classics in Mathematics},
      NOTE = {Pseudo-differential operators},
 PUBLISHER = {Springer},
   ADDRESS = {Berlin},
      YEAR = {2007},
     PAGES = {viii+525},
      ISBN = {978-3-540-49937-4},
   MRCLASS = {35-02 (35Sxx 47F05 47G30 58J40)},
  MRNUMBER = {2304165 (2007k:35006)},
}

@article{graphene5,
	title = {Strain Engineering of Graphene's Electronic Structure},
	author = {Pereira, V. M. and Castro N., A. H.},
	journal = {Phys. Rev. Lett.},
	volume = {103},
	issue = {4},
	pages = {046801},
	numpages = {4},
	year = {2009},
	month = {Jul},
	publisher = {American Physical Society},
	doi = {10.1103/PhysRevLett.103.046801},
	url = {https://link.aps.org/doi/10.1103/PhysRevLett.103.046801}
}

@article{pre,
	title = {Numerical quasiconformal transformations for electron dynamics on strained graphene surfaces},
	author = {Fillion-Gourdeau, F. and Lorin, E. and MacLean, S.},
	journal = {Phys. Rev. E},
	volume = {103},
	issue = {1},
	pages = {013312},
	numpages = {17},
	year = {2021},
	month = {Jan},
	publisher = {American Physical Society},
	doi = {10.1103/PhysRevE.103.013312},
	url = {https://link.aps.org/doi/10.1103/PhysRevE.103.013312}
}

@article{geim2007rise,
	title={The rise of graphene},
	author={Geim, A. K. and Novoselov, K. S.},
	journal={Nature materials},
	volume={6},
	number={3},
	pages={183--191},
	year={2007},
	publisher={Nature Publishing Group UK London},
	doi={https://doi.org/10.1038/nmat1849}
}

@article{KATSNELSON20073,
	title = {Graphene: New bridge between condensed matter physics and quantum electrodynamics},
	journal = {Solid State Communications},
	volume = {143},
	number = {1},
	pages = {3-13},
	year = {2007},
	note = {Exploring graphene},
	issn = {0038-1098},
	doi = {https://doi.org/10.1016/j.ssc.2007.02.043},
	url = {https://www.sciencedirect.com/science/article/pii/S0038109807003043},
	author = {M.I. Katsnelson and K.S. Novoselov}
}

\end{document}